\documentclass[aps,prx,twocolumn,longbibliography,superscriptaddress,showpacs]{revtex4-1}
\usepackage{graphicx}
\usepackage{latexsym}
\usepackage{amssymb}
\usepackage{amsmath}
\usepackage{amsfonts}
\usepackage[mathscr]{eucal}
\usepackage{mathrsfs}
\usepackage{mathtools}
\usepackage{dsfont}
\usepackage{bbm}
\usepackage{bm}
\usepackage{multirow}
\usepackage{color}
\usepackage{tikz}
\usepackage{comment}
\usepackage{footmisc} 
\usepackage{xcolor}

\usepackage[colorlinks=true, citecolor={blue!80!black}, urlcolor={blue!50!black}, linkcolor = {blue!80!black}]{hyperref}
\allowdisplaybreaks[1]
\usepackage[percent]{overpic}
 \usepackage[utf8]{inputenc}

\DeclareMathAlphabet{\mathbbold}{U}{bbold}{m}{n}

\definecolor{forestgreen}{rgb}{0.13, 0.55, 0.13}
\definecolor{gr}{rgb}{0,0.82,0.18}
\definecolor{DarkerRed}{rgb}{0.9,0.05,0.25}

\begin{document}
\title{{Irreversibility of Learning: Monotonicity Theorems for Universal Quantities under Measurement-Induced RG flow}}
\author{Rushikesh A. Patil}
\author{Andreas W. W. Ludwig}
\affiliation{Department of Physics, University of California, Santa Barbara, CA 93106, USA}

\date{\today}

\begin{abstract}
\noindent  {Very general and well-known non-perturbative monotonicity theorems exist for translationally invariant systems, identifying {\it universal} quantities that decrease upon renormalization group (RG) flow, which impose fundamental constraints on global phase diagrams: These include Zamolodchikov's ``$c$-theorem'' in $2D$, the ``$F$-theorem'' in $3D$, Cardy's ``$a$-theorem'' in $4D$, and the Affleck-Ludwig ``$g$-theorem'' for boundaries.
No theorems of this type had been  identified in systems where translational symmetry is broken by {any kind of static (quenched)}
randomness, to which the above-mentioned theorems don't apply. 
Very recently, the present authors identified 
{two}
{analogous}
monotonicity theorems in systems where translational invariance is broken by the 
randomness of {\it measurement outcomes} {characterized by {the} Born (quantum)/Bayes (classical) rule}.
Here, we 
{obtain}
{a most general form}
of these recently proven 
$c$-effective  {($c_{\text{eff}}$)} and $g$-effective {($g_{\text{eff}}$)} theorems
for  
$(2+0)D$ classical Bayesian inference problems and $(1+1)D$ quantum critical ground states under measurements.
In particular, we 
show 
{non-perturbatively}
that {the universal quantities}
{$c_{\text{eff}}$} and 
{$g_{\text{eff}}$}
{\textit{always decrease} in these setups}
{along} 
\textit{any relevant}
{RG}
flow induced by a change in the measurement strength, 
{\it without} the restriction 
to
RG flows 
{starting at unmeasured critical points.}}
{Furthermore, we present an {\it additional}
monotonicity theorem for measurements performed on $(2+1)D$ quantum critical ground states,}
the ``$b$-effective'' theorem, where we 
{prove non-perturbatively}
that 
{the universal} effective ``$b$-anomaly''
{($b_{\text{eff}}$)}
{always decreases} {upon}
measurement-induced RG {flow.}
In all 
{three} theorems, the universal quantity that decreases 
{upon}
{RG flow}
characterizes the finite-size scaling of the Shannon entropy of the measurement record.
{In particular, the decrease of {the} universal quantities 
{established}
by our theorems 
{demonstrates}
the \textit{irreversibility} of 
{these}
RG flows 
{which capture the change of our} 
{{long-length-scale}}
knowledge of the many-body system upon measurement, i.e. {upon}
\textit{learning}.}
\end{abstract}
\maketitle
\section{Introduction\label{SecIntro}}
{The framework of 
{the} renormalization group (RG), RG flows, and fixed points of RG 
{flows,} is central to our understanding of 
{phases, phase transitions, and phase diagrams} in many-body systems.
However, making 
{\textit{non-perturbative}} statements about
{\textit{global} properties of} RG 
{flows,} and the fate 
{of a}
system upon RG flow
{beyond any perturbatively controlled regime,}
is a highly non-trivial task. 
{For \textit{translationally invariant} systems there}
exist very general and well-known non-perturbative monotonicity theorems 
that provide
{(rare) answers}
to this
{type of difficult questions} {by demonstrating the decrease of certain \textit{universal} (i.e. detail-independent) quantities upon {RG flow.}}
These include Zamolodchikov's $c$-theorem
in $2D$~\cite{Zamolodchikovctheorem}, the ``F-theorem'' in $3D$~\cite{Klebanov2011,Jafferis2011,CasiniHuerta21D},
Cardy’s $a$-theorem in $4D$~\cite{CARDY1988749,KomargodskiSchwimmer}
and the Affleck-Ludwig $g$-theorem for boundary RG flows in $2D$~\cite{AffleckLudwig1991PRL,FriedanKonechny}~\footnote{{Also see Ref.~\cite{ChenGrover2026} for a recent theorem for 
non-equilibrium systems.}}.
However, \textit{none} of these {historical} theorems apply 
{to theories in which  translational invariance is absent.}
Indeed, despite the vast amount of literature on 
{critical behavior} and
{rich patterns of} 
RG flows in systems where translation invariance 
is broken by {(spatially uncorrelated)
{quenched, i.e. static}}
impurity-type disorder, 
{similar non-perturbative
{theorems}
could never be established for this type of systems.}}\\
{Recently, due to the advent of 
{Noisy Intermediate-Scale Quantum (NISQ)}
devices, investigating effects of an extensive number of quantum measurements with a local operator on quantum many-body states has received significant attention from the community (see e.g.~\cite{PhysRevB.98.205136,PhysRevB.100.134306,skinner2019measurement,chan2019unitary,potter2022entanglement,fisher2023random,choi2020quantum,PhysRevX.10.041020,BaoChoiAltman2019,JianYouVasseurLudwig2019,ZabaloGullansPixleyEtAlPRB2020,NahumSkinnerDiffusionAnnihilationPRR2020,LiChenLudwigFisher,LiVasseurFisherLudwig,VasseurPotterYouLudwig,cao2019entanglement,jian2022criticalityentanglementnonunitaryquantum,ZabaloGullansWilsonVasseurLudwigGopalakrishnanHusePixley,KumarKemalChakrabortyLudwigGopalakrishnanPixleyVasseur,PhysRevX.12.041002,li2023cross,JianShapourianBauerLudwig,FavaPiroliSwannBernardNahum,MirlinFreeFermionsPRX2023,NahumWiese,AgrawalEtAlLearnabilityPRX2024,GarrattAltmanPRXQ2023,IppolitiKhemani,wang2025decoherenceselfdual,putz2025flownishimori,MaVasseur2026,ZhiHanVasseurLudwigTrebstZhu}).
The problem 
{involves studying an}
{ensemble of post-measurement 
states~\footnote{{exponentially large in the system size}}}, 
where each state is conditioned on 
{a 
{collection}
of}
random measurement outcomes 
{whose probability is}
given by the Born rule. 
There {is also a classical counterpart of this problem:}
classical Bayesian inference problems where a classical statistical 
{mechanics} system is subjected to
{local, imprecise~\footnote{{specified, e.g., by a Gaussian with some width}}
classical} measurements with probabilities in the post-measurement ensemble determined by Bayes' rule~\cite{Sourlas_1994,Iba_1999,NishimoriBook}, {{which have 
been 
{the} subject of very recent research activity}~\cite{PutzGarrattNishimoriTrebstZhu,NahumJacobsen,KimKeyserlingkLamacraft,gopalakrishnan2025monitoredfluctuatinghydrodynamics,PatilPutzTrebstZhuLudwig,WieseDasNahum,PatilPutzMukherjeeZhuTrebstLudwig,MukherjeeTrebst,gerbino2026bayesianmonitoringdiffusiveparticle,mcculloch2026bayesiantrackingdiffusingtarget,sun2026phasetransitionsmismatchedbayesian}}.
{The phase diagrams for these classical Bayesian inference problems are equivalent to 
{those} of the 
{``Rokhsar-Kivelson (RK) wavefunction''}~\cite{CLHenley_2004,ArdonneFedleyFradkin,IsakovFendleyLudwigTrebstTroyer} 
of the statistical mechanics {(``stat-mech'')} model subjected to quantum Born-rule measurements with the corresponding operator~\footnote{See Ref.~\cite{PutzGarrattNishimoriTrebstZhu} and App. C of Ref.~\cite{PatilLudwig20251}}~\footnote{{{It should be noted that these two setups are clearly {physically very} distinct,}
because classical measurements only change our knowledge of the system, while quantum measurements also include a back-action on the system, i.e. the collapse of the wavefunction (see the discussion in Ref.~\cite{NahumJacobsen})}.}.}
{{All} 
measurement problems (quantum or classical) can be studied, in analogy with  the traditional uncorrelated quenched impurity-type disordered systems, using 
{the replica trick}~\footnote{{which was also a key tool in Giorgio Parisi's Nobel Prize work~\cite{ParisiNobelLectureRMP}}}
with 
{a number $R$ of interacting replica copies. However,}}
in contrast to the established replica $R\to 0$ limit for the latter problems,
{it is essential to employ the {\it different}}
replica limit 
{relevant} for
measurement 
{problems, which} is $R\to1$~\cite{JianYouVasseurLudwig2019,BaoChoiAltman2019}. This difference in replica limits is precisely introduced by the correlated nature of measurement outcomes that depend on the unmeasured system through Born/Bayes rule.
Since translational invariance is broken by the randomness in measurement outcomes,
just like 
{in} systems with quenched impurity-type disorder, none of the 
above-mentioned
{previously known}
RG monotonicity theorems apply for 
{measured, i.e. ``monitored'' systems.}}

{{Recently,}
the present authors obtained two new non-perturbative theorems~\cite{PatilLudwig20251} that
{establish monotonicity of two universal quantities along RG flows in systems where translational symmetry is broken by {\it measurements}.
In particular, we demonstrated}
the monotonic decrease of
{a universal quantity referred to as the}
Casimir effective central charge ``$c_{\text{eff}}$''~\cite{NahumJacobsen,ZabaloGullansWilsonVasseurLudwigGopalakrishnanHusePixley} along a relevant RG flow induced by weakly monitoring 
{an \textit{unmeasured} $2D$ classical critical point.}
{{We also established}
the monotonic decrease of
{a}
universal quantity referred to as}
the effective Affleck-Ludwig boundary entropy
``$s_{\text{eff}}=\ln g_{\text{eff}}$''
~\cite{PatilLudwig2024} along {a}
relevant RG flow induced by performing weak Born-rule measurement on an unmeasured $(1+1)D$ quantum critical ground state. 
We referred to these theorems as the $c$-effective theorem and the $g$-effective theorem, respectively, 
and they
provided 
surprising non-perturbative insight into the
{global properties}
of RG flows in the presence of measurement-induced randomness.
However, it should be 
{emphasized} that
the scope of 
these 
theorems was limited 
{to}
relevant RG flows starting
at 
\textit{unmeasured}
critical points,
{and that}
was an important ingredient of
the statement 
{(as well as the proof)}
of both of the theorems in Ref.~\cite{PatilLudwig20251}.}
\par
{
In
{the present} work, we will present a 
generalization
of the previously obtained $c$-effective
and $g$-effective theorems~\cite{PatilLudwig20251}
{to}
a \textit{most general} setting.
In particular, we will show that $c_{\text{eff}}$
{\textit{always} decreases} 
{along}
\textit{any} relevant RG flow triggered by a change
{in}
the measurement strength {in 
a $2D$ classical Bayesian inference problem} (or equivalently in
a $(2+0)D$ RK wavefunction under {Born-rule} measurements).
{This} result is general and the relevant RG flow and its direction could be between {\textit{any pair}} of  
({\textit{unmeasured or measurement-dominated}}) critical 
{fixed}
points in the phase diagram.~\footnote{We will follow 
{the}
proof of 
{a}
closely related extension {in Ref.}~\cite{PatilPutzTrebstZhuLudwig} for the case of a 
RG flow 
{from a measurement-dominated to an unmeasured}
critical point, 
{presented there} for the specific case of the flow from the higher Nishimori critical point to the {unmeasured} Ising critical point.}
{We will {also} present 
{an}
analogous generalization 
{of} the $g$-effective theorem
{to a most general setting,} demonstrating the monotonic 
decrease of 
$s_{\text{eff}}=\ln g_{\text{eff}}$ along any relevant RG flow triggered by a change in the measurement strength in a phase diagram of 
the
$(1+1)D$ quantum critical ground state under measurements.}
{
{These} generalizations
{permit the application of these}
theorems 
to 
a {most general set of RG flows triggered by a change in measurement strength.}}
{See the discussion section, Sec.~\ref{SecDisc}, for many examples and applications.}
\\
{Furthermore, we}
will 
discuss an {\textit{additional}} theorem, which we call the {\it $b$-effective theorem}, for phase diagrams of $(2+1)D$ quantum critical ground states under measurements, where we will show that 
{a corresponding universal quantity referred to as the}
effective $b$-anomaly 
{``$b_{\text{eff}}$''}
[Eq.~\eqref{EqShannonE2Ddefect}]
must decrease upon a
relevant RG flow triggered by
a change in the measurement strength.}\par
\vskip 0.2cm
{{We note that in}
all of the above three theorems, the quantity that decreases upon RG flow characterizes the universal finite-size scaling of the 
{\textit{Shannon entropy of {the} measurement record}} at critical points in the corresponding monitored problems. {Below,}
we will list 
the finite-size scaling form of 
{this quantity} at critical points
{{in the phase diagrams}
of the three monitored problems}
that we consider in this paper.} 
The Shannon entropy of the measurement record
\begin{equation}
    S_{\mathrm{Shannon}} = -\sum_{\vec{m}} p(\vec{m})\ln p(\vec{m}),
\end{equation}
{where $p(\vec{m})$ is the Born rule (quantum)/ Bayes rule (classical) probability of {obtaining} 
{a collection of}
local 
measurement outcomes $\vec{m}=\{m(\vec{x})\}$,}
plays the role of free energy in monitored systems~\cite{ZabaloGullansWilsonVasseurLudwigGopalakrishnanHusePixley}. 
Just like
{the} free energy at translationally-invariant critical points, 
{the Shannon entropy of 
{the} measurement record}
{contains the following} subleading terms that are universal
{characteristics} of the critical {fixed} points of the monitored system where translational invariance is broken by the randomness in measurement
{outcomes:}
\begin{itemize}
    \item \textbf{Bayesian Inference for $2D$ Classical Systems and $(2+0)D$
    {Rokhsar-Kivelson (RK)}  Wavefunctions Under Measurements
    :} The Shannon entropy of the measurement record for a
    $2D$ 
    classical 
    {statistical mechanics (stat-mech)}
    system on a long cylinder of length $d$ and circumference $L$ ($d>>L$) subjected to classical Bayesian measurements with a local observable~\cite{Sourlas_1994,Iba_1999,NahumJacobsen,PutzGarrattNishimoriTrebstZhu,KimKeyserlingkLamacraft} has the following finite-size scaling form at the critical points in the monitored phase diagram~\cite{NahumJacobsen,ZabaloGullansWilsonVasseurLudwigGopalakrishnanHusePixley}~\footnote{{The scaling form in Eq.~\eqref{EqShannonE2Dbulk} 
    {is readily} derived by using Eq.~\eqref{EqShannonEntropyExpression} in our App.~\ref{App2DDefectShannonEntropyScalingForm}, and the finite-size scaling form of the free energy of a 
    {Conformal Field Theory (CFT)}
    on a cylinder~\cite{Affleck1986,BloteCardyNightingale}, where $c_{\text{eff}}$ {is defined as} $\frac{dc(R)}{dR}|_{R=1}$ with $c(R)$ being the central charge of the replica theory.}}:
    \begin{equation}
        \frac{S_{Shannon}}{L\times d}=f-\frac{\pi}{6L^2}({c_{\text{eff}}}-c)+\mathcal{O}(\frac{1}{L^3}),\label{EqShannonE2Dbulk}
    \end{equation}
    where $f$ is {the coefficient of} an extensive non-universal piece and $c$ is the central charge of the unmeasured system
    {(vanishing} for a non-critical system). The universal quantity $c_{\text{eff}}$ is the  {so-called} Casimir effective central charge.
    {As mentioned above, the}
    phase diagram and universal properties of the classical Bayesian inference problem are exactly equivalent to those of the corresponding $(2+0)D$ Rokhsar-Kivelson wavefunction for the classical stat-mech system subjected to Born-rule quantum measurements with the corresponding local quantum operator~\cite{Note4}.
So the above form of the Shannon entropy (and the $c-$effective theorem below) equivalently governs the critical points in 
{both of} those problems. 
We note that the value 
{of $(c_{\text{eff}}-c)$ vanishes at zero measurement}
strength~\footnote{The Shannon entropy is trivial at zero measurement strength.}.
    \item \textbf{{$(1+1)D$}
    Quantum Critical Ground States Under Measurements:} The Shannon entropy of the measurement record for a one-dimensional quantum critical ground 
    {state~\footnote{{such as, e.g., the ground state of the critical one-dimensional quantum Ising or 3-state Potts Hamiltonian}}}
    of length $L$ with periodic boundary conditions subjected to 
    {quantum Born-rule}
    measurements with a local operator is given by the following finite-size scaling expression~\cite{PatilLudwig2024}
    \begin{equation}
    S_{Shannon}{(L)}=\tilde{f} L-{s_{\text{eff}}}+\mathcal{O}(\frac{1}{L}),
    \label{EqShannonE1Ddefect}
\end{equation}
where $\tilde{f}$ is {the coefficient of} an extensive non-universal piece and $s_{\text{eff}}$ is the universal effective Affleck-Ludwig boundary entropy.
In analogy with the Affleck-Ludwig boundary entropy for standard {(translationally invariant)} $2D$ boundary critical phenomena~\cite{AffleckLudwig1991PRL},
we can define {the universal number} 
$g_{\text{eff}}$,
 {which carries}
{the same information, via}
\begin{equation}
    g_{\text{eff}}\equiv e^{s_{\text{eff}}}\;\;\Leftrightarrow s_{\text{eff}}\equiv \ln g_{\text{eff}},\label{EqDefofGeff}
\end{equation}
and we will obtain the $g$-effective theorem for $s_{\text{eff}}=\ln g_{\text{eff}}$.
Note that
$s_{\text{eff}}$ 
trivially 
{vanishes} for zero measurement strength.
    \item \textbf{{$(2+1)D$}
    Quantum Critical Ground States Under Measurements:} 
    {As we will show in the present paper,} 
    the Shannon entropy of the measurement record for a $(2+1)D$ quantum critical ground state on a two-dimensional sphere of radius $L$ subjected to {quantum Born-rule}
    measurements with a local operator, 
    {admits the following finite-size scaling form}
    \begin{equation}
    S_{Shannon}=\mathfrak{f} \  (4\pi L^2)- \frac{b_{\text{eff}}}{3}\ln ({L})+\mathcal{O}(1),\label{EqShannonE2Ddefect}
    \end{equation}
    where $\mathfrak{f}$ 
    is
    {the coefficient of}
    an extensive non-universal piece and $b_{\text{eff}}$ is the universal \textit{effective} b-anomaly. We derive this scaling form in App.~\ref{App2DDefectShannonEntropyScalingForm} and the universal quantity $b_{\text{eff}}$ is the subject of our $b$-effective theorem. 
    Note that
    {$b_{\text{eff}}$}
    {vanishes} for 
    {zero measurement strength.}
\end{itemize}
{In all of the 
{problems discussed above,}
the phase diagram as a function of the measurement strength could 
{exhibit} {several} interesting RG flows 
{between} different 
measurement-dominated/altered critical fixed points~\cite{PutzGarrattNishimoriTrebstZhu,NahumJacobsen,KimKeyserlingkLamacraft,PatilPutzTrebstZhuLudwig,WieseDasNahum,PatilPutzMukherjeeZhuTrebstLudwig}~\cite{GarrattWeinsteinAltman2022,LeeJianXu,WeinsteinSajithAltmanGaratt,MurcianoSalaYueMongAlicea,YangMaoJian,sun2023newcriticalstatesinduced,PatilLudwig2024,ChenGrover2025,KhannaVasseur2025,KumarPatilLudwigVasseur,KhannaMurcianoVasseur20261,KhannaMurcianoVasseur20262,Rajabpour2026}~\cite{BawejaLuitzGarratt}, 
{at which corresponding} 
\textit{effective} 
universal quantities 
{$c_{\text{eff}}$, $s_{\text{eff}}=\ln g_{\text{eff}}$, or $b_{\text{eff}}$}
form universal 
{characteristics}.}
{We will now prove the non-perturbative $c$-effective, $g$-effective, and $b$-effective theorems 
that demonstrate the decrease of the respective universal quantities upon 
{\textit{any}} relevant RG flow that is triggered by a change in the measurement strength in the respective phase diagrams.}
\par
\par
{To prove the above theorems,  we will make the following fairly standard assumptions, apart from the usual assumptions about 
translational
{invariance}, rotational (Lorentz) {invariance}, (global) conformal invariance, and (unbroken) replica permutation symmetry of the 
{corresponding replica Conformal Field Theories (CFTs) that we will discuss:}}
\\
\\*
\centerline{\bf Assumptions}
\begin{enumerate}
    \item \textit{Validity of the Replica Trick:} The {normalization constants}
    {(``amplitudes'')}
    and the scaling dimensions of the discussed
    correlation functions 
    {in the replicated theory}
    are analytic functions of the number of replicas $R$
    {in the vicinity of} the number 
    {$R=1$} of replicas 
    of interest, and the scaling limit of the lattice
    {replicated} theory and the $R\rightarrow1$ replica limit commute with each other.
    \item \textit{One-Parameter
    Scaling of 
    Measurement Strength:} 
    The relevant RG flow introduced by the change in the measurement strength is
    {described} by perturbing the corresponding replica CFT by a single relevant operator with subleading corrections from irrelevant operators.
\end{enumerate}
\section{\texorpdfstring{$c$}{Lg}-effective theorem: Bayesian Inference for \texorpdfstring{$2D$}{Lg} Classical Systems and 
\texorpdfstring{$(2+0)D$}{Lg} RK Wavefunctions under Measurements\label{SecBayesian}\label{Sec2DClassicalCrit}}
The setup of classical Bayesian inference on a stat-mech system 
{starts} with a Boltzmann distribution at inverse temperature $\beta$ with a classical Hamiltonian $H$. Then one considers performing 
{an}
extensive number of local measurements with a lattice observable $\varphi(\vec{x})$ that 
{is locally supported on a few sites,}
which subsequently 
{update, using Bayes' rule~\cite{NishimoriBook,NahumJacobsen,PutzGarrattNishimoriTrebstZhu,KimKeyserlingkLamacraft},}
our knowledge of the stat-mech system
{which was originally given, before the measurements were made,
by the Boltzmann distribution.}
The phase diagram for this classical problem as a function of the measurement strength is equivalent to that {for the setup} of Born-rule measurements with the operator $\hat{\varphi}$ corresponding to the classical local observable $\varphi$ on the
Rokhsar-Kivelson (RK) wavefunction~\cite{CLHenley_2004} 
{corresponding to}
the classical stat-mech
{system,}
\begin{eqnarray}
\label{LabelEqNormalizedRKstateLatt}
|\Psi\rangle=
\sum_{\{s_{\vec{x}}\}}
\frac{1}{\sqrt{Z}}
\exp\left ( - \frac{1}{2} {H}[\{s_x\}]\right ) \ |\{s_x\}\rangle,
\end{eqnarray}
where $s_{\vec{x}}$ 
{denote}
the underlying degrees of freedom in the (unmeasured) stat-mech system
{at lattice site $\vec{x}$.}
$Z$ is its partition function. {(See e.g. App. C of Ref.~\cite{PatilLudwig20251}.)}\par
The 
phase
{diagram of a most  general Bayesian inference problem, as described above,}
and equivalently
{that of the corresponding monitored RK wave function,}
can be 
{studied using}
the following
{replicated classical stat-mech Hamiltonian}
in the $R\rightarrow1$ replica limit,
\begin{align}
    -\mathcal{H}_R=-\beta\sum_{a=1}^RH^{(a)}+\sum_{\vec{x}}{\Delta}\sum_{\substack{a\neq b\\a,b=1}}^R\varphi^{(a)}(\vec{x})\varphi^{(b)}(\vec{x}),
    \label{EqReplicaTheory}
\end{align}
where $H$ is the classical 
Hamiltonian~\footnote{{$H^{(a)}$ are identical replica copies of the Hamiltonian $H$}} of the unmeasured system, 
$\varphi(\vec{x})$ is the local measurement observable,
and $\Delta$ is the measurement strength.
The above expression for the 
replica Hamiltonian is exact for a Gaussian measurement protocol, but is
{also} expected to capture
{exactly the \textit{universal}}
physics of 
{\textit{any generic}} measurement 
protocol~\footnote{{owing to irrelevance of higher cumulants}}.
We will show that in two-dimensions the
Casimir effective central charge, which characterizes the universal contribution in the measurement averaged free energy 
{or, equivalently,} the Shannon entropy {of the measurement record} [Eq.~\eqref{EqShannonE2Dbulk}], 
{decreases} 
monotonically under a relevant RG flow that
is triggered by changing the measurement strength: $\Delta$ to $\Delta+\delta \Delta$.
\par
\subsection{Field Theory Formulation\label{SubSecFieldTheory}}
{Let us consider a} 
critical point in the 
phase diagram {of the monitored system {described by \eqref{EqReplicaTheory}}, 
which}
{occurrs at}
(${\beta}_0$, $\Delta_0$).
The simplest example of such a critical point is
the 
critical point of the unmeasured system
{at which} ${\beta}_0=\beta_c$ and 
{the measurement strength}
{vanishes,}
$\Delta=0$. 
{However,}
we will consider a more general scenario, where the
critical point, {which will be the starting point} of 
{the considered}
RG flow, can exist at a 
{non-vanishing}
measurement strength $\Delta$ and
{at which} ${\beta}_0$ need not
be a
critical 
{(inverse)-temperature of}
the unmeasured system.
The properties of this critical point can be understood by studying the corresponding critical point in the replicated theory that occurs at
{a}
location $(\beta(R),\Delta(R))$, whose long distance properties are captured by a 
{replica}
CFT 
{with action} $\mathcal{S}^*_{R}$,
\begin{align}
    -\mathcal{H}^*_{R}=-&\beta(R)\sum_{a=1}^RH^{(a)}+\sum_{\vec{x}}{\Delta(R)}\sum_{\substack{a\neq b\\a,b=1}}^R\varphi^{(a)}(\vec{x})\varphi^{(b)}(\vec{x})\nonumber\\
    &\xrightarrow[\text{long-distances}]{} \mathcal{S}^*_{R},\label{EqCriticalReplicaTheory}
\end{align}
where 
$(\beta_0, \Delta_0)=\lim\limits_{R\to1}(\beta(R),\Delta(R))=(\beta(1),\Delta(1))$.~\footnote{{
{This follows from analyticity}
in
{the} replica index for the replica theory for a small interval {around} $R=1${, which is the first assumption in the list at the end of Sec.~\ref{SecIntro}}.}} 
We want to consider changing the measurement strength at this critical point in the monitored phase diagram. So, naively, we have to perturb the critical point {in the replicated theory} by the following operator
\begin{equation}
    O_{R}(\vec{x})=\sum_{\substack{a\neq b\\a,b=1}}^R\varphi^{(a)}(\vec{x})\varphi^{(b)}(\vec{x}),\label{EqNaiveOperator}
\end{equation}
{that couples to the}
change in measurement strength $\delta \Delta$.
However, we want to track the RG flow emanating from this critical point, not only at $R=1$, but also for values of $R$ 
{in the vicinity of}
$R=1$.
To account for 
{a possible} 
mixing {of the operator in Eq.~\eqref{EqNaiveOperator} with other operators away from $R=1$ (which might be required to define the scaling direction in the vicinity of $R=1$)}~\footnote{{The operator in Eq.~\eqref{EqNaiveOperator} 
that triggers the RG flow in the phase diagram of the 
monitored
system governed by the $R\to1$ limit, 
{could possibly mix} with other operators in the replica theory away from $R=1$,
{such as for example} the local 
{Hamiltonian}
density of the classical Hamiltonian $H$ that could lead to mixing between $\Delta$ and $\beta$ away from $R=1$.}}, we will consider perturbing the critical lattice replica theory $\mathcal{H}^*_{R}$ in Eq.~\eqref{EqCriticalReplicaTheory} by an operator of the following form
\begin{equation}
    O_R(\vec{x})=\sum_{\vec{x}}\sum_{\substack{a\neq b\\a,b=1}}^R\varphi^{(a)}(\vec{x})\varphi^{(b)}(\vec{x})+\alpha(R){\Psi}(\vec{x}),
\label{EqPerturbingOperator}
\end{equation}
where $\Psi(\vec{x})$ is a general
{replica symmetric}
lattice operator that could mix with the perturbation Eq.~\eqref{EqNaiveOperator} away from $R=1$,
{where}
{the assumption of}
analyticity in {the} replica index $R$ around $R=1$ {implies the following form for}
$\alpha(R)$ 
\begin{equation}
    \alpha(R)=\mathcal{O}(R-1).\label{EqAlpha}
\end{equation}
The lattice operator in Eq.~\eqref{EqPerturbingOperator} at the 
$R$-replica critical point in Eq.~\eqref{EqCriticalReplicaTheory}
can be written 
as a
superposition of scaling fields of the fixed point $2D$ {replica} CFT {with action} $\mathcal{S}^*_{R}$
that governs
the $R$-replica critical point 
(see, e.g.,~\cite{CardyLesHouches2008,LUKYANOVTERRAS}), 
\begin{align}
    O_{R}(\vec{x})\sim
    &\text{(expectation value)}\mathbb{I}+\nonumber\epsilon^{\mathcal{X}(R)}A_0(R)\tilde{O}_{R}(x)+\\&\qquad\qquad\;\;\;\;\;+\sum_{\mathfrak{p}\neq 0} \epsilon^{\mathcal{X}_\mathfrak{p}(R)}A_\mathfrak{p}(R)(\tilde{O}_\mathfrak{p})_R(x),\label{EqContinuumFieldExpansionofO}
\end{align}
where $\epsilon$ is the lattice spacing, {$\mathbb{I}$ is the identity operator},
{$\tilde{O}_R(x)$ and}
$(\tilde{O}_\mathfrak{p})_{R}(x)$ are scaling fields with scaling dimensions $\mathcal{X}(R)$ and $\mathcal{X}_\mathfrak{p}(R)${, respectively,} 
{{from the 2D replica CFT} and {$A_0(R)$ and} $A_\mathfrak{p}(R)$ are non-universal constants.}
We also expect that in the expansion 
{of}
Eq.~\eqref{EqContinuumFieldExpansionofO} only the leading scaling field $\tilde{O}_{R}(x)$ is relevant in the RG sense, i.e.\ $\mathcal{X}(R)<2$, and all the other fields $(\tilde{O}_\mathfrak{p})_{R}(x)$ with $\mathfrak{p}\neq 0$ are irrelevant corrections, i.e.\ $\mathcal{X}_\mathfrak{p}(R)>2$ for $\mathfrak{p}\neq 0$.~\footnote{{This is the second assumption in the list at the end of Sec.~\ref{SecIntro}.}}
One can now consider taking the continuum limit of the lattice replica theory obtained by perturbing the critical replica theory in Eq.~\eqref{EqCriticalReplicaTheory} by 
the operator $O_{R}(\vec{x})$ in Eq.~\eqref{EqPerturbingOperator}:
\begin{equation}
    \mathcal{H}^*_{R}+\delta \Delta \sum_{\vec{x}}O_{R}(\vec{x}).\label{EqPerturbedLatticeReplicaTheory}
\end{equation}
We will send the lattice spacing $\epsilon\rightarrow0$ and the perturbation strength $\delta\Delta\rightarrow0$ while holding the `renormalized coupling' $g=(\delta \Delta) \epsilon^{\mathcal{X}(R)-2}$ 
{at}
a fixed value:
\begin{align}\label{EqScalingLimit}
&\text{Scaling Limit}: \epsilon\rightarrow0\;\;\;\delta\Delta\rightarrow0\nonumber
\\
&(\delta \Delta) \epsilon^{\mathcal{X}(R)-2}=g=\text{constant}. 
\end{align}
In this scaling limit, the perturbed replica theory on the lattice in Eq.~\eqref{EqPerturbedLatticeReplicaTheory} 
is described by the following {(renormalized)}
continuum action
\begin{equation}
    \mathcal{S}=\mathcal{S}^*_{R}
    +
    g\,A_0(R)\int d^2\vec{x} \;\; \tilde{O}_{R}(\vec{x}),\label{EqPerturbedFieldTheory}
\end{equation}
{where $S^*_R$}
is the
$2D$ CFT action for 
the $R$-replica 
{ultraviolet}
{(UV)}
critical 
{fixed}
{point, Eq.~\eqref{EqCriticalReplicaTheory},}
and $\tilde{O}_{R}$ is the leading relevant scaling field
{appearing in the expansion, Eq.~\eqref{EqContinuumFieldExpansionofO}, 
of the perturbing lattice operator $O_{R}({\vec{x}})$ in terms of continuum scaling fields}
~\footnote{Note that in the scaling 
{limit, Eq.~\eqref{EqScalingLimit},}
all the irrelevant scaling fields $(\tilde{O}_\mathfrak{p})_{R}(\vec{x})$ ($\mathfrak{p}\neq 0$) in Eq.~\eqref{EqContinuumFieldExpansionofO} drop out of Eq.~\eqref{EqPerturbedFieldTheory}.}.

\subsection{Zamolodchikov's Differential Equation, A Positivity Condition and The Result}
Then we can 
{apply, in complete analogy with 
 the proof of {the} $c$-effective theorem
 {presented} in Ref.~\cite{PatilLudwig20251},
 the differential equation from Zamolodchikov's
 $c$-theorem~\cite{Zamolodchikovctheorem,Cardy1988}} to the replica field theory in Eq.~\eqref{EqPerturbedFieldTheory}~\footnote{ Zamolodchikov's differential equation
has been {previously} applied to replica field theories 
in the literature, see e.g. \cite{cardy2001stresstensorquenchedrandom}, \cite{CabraHoneckerMussardoPujol}.}.
This gives~\footnote{Here we are using the following relation for the trace of the energy-momentum tensor $\Theta_R(x)$ for the renormalized field theory~\cite{ZamolodchikovIntegrable,CardyLesHouche,PatilLudwig20251} in Eq.~\eqref{EqPerturbedFieldTheory} $$\Theta_R(\vec{x})=-2\pi(2-X(R)) A_0(R)g\tilde{O}_R(\vec{x}).$$}
\begin{align}
    &\frac{dC_R(r)}{dr}
   =-\frac{3}{2}(2\pi(2-\mathcal{X}(R)))^2r^3 (gA_0(R))^2 \langle \tilde{O}_{R}(r)\tilde{O}_{R}(0) \rangle_c.\label{EqSumRule}
\end{align}

{Here:} (i) The \textit{connected} correlation function $\langle \tilde{O}_{R}(r)\tilde{O}_{R}(0) \rangle_c$ is calculated with the field theory action in Eq.~\eqref{EqPerturbedFieldTheory},
{and}
(ii) $C_R(r)$ is the 
{``$C$-function''~\cite{Zamolodchikovctheorem,Cardy1988} }
that interpolates between $c_{\text{UV}}(R)$ and $c_{\text{IR}}(R)$
\begin{equation}
    C_{R}(r=0)=c_{\text{UV}}(R),\qquad\text{and}\qquad C_R(r=\infty)=c_{\text{IR}}(R),
\end{equation}
where
$c_{\text{UV}}(R)$ is the replica central charge of the unperturbed critical replica theory in Eq.~\eqref{EqCriticalReplicaTheory}, and $c_{\text{IR}}(R)$ is the replica central charge of the 
{infrared (IR)}
critical fixed point ({or a gapped theory})
{to which the RG flow} takes us upon perturbing with the
{relevant}
operator in Eq.~\eqref{EqPerturbingOperator}. 
We are interested in the
{corresponding}
Casimir effective central charges 
{defined by} the $R\rightarrow1$ replica 
{limits}
\begin{subequations}
\begin{align} (c_{\text{eff}})_{\text{IR}}=\frac{dc_{\text{IR}}(R)}{dR}\big|_{R=1}=\frac{dC_{R}(\infty)}{dR}\bigg|_{R=1},\\\qquad(c_{\text{eff}})_{\text{UV}}=\frac{dc_{\text{UV}}(R)}{dR}\big|_{R=1}=\frac{dC_{R}(0)}{dR}\bigg|_{R=1}.
\end{align}\label{EqUVandIREffectiveCentralCharges}
\end{subequations}
{As noted in Eq.~\eqref{EqShannonE2Dbulk}, the}
Casimir effective central charges $(c_{\text{eff}})_{\text{UV}}$ {and $(c_{\text{eff}})_{\text{IR}}$}
characterize the universal finite-size scaling of the 
{Shannon entropy of 
{the} measurement record}
at the 
{UV and IR critical fixed points, respectively.}
To this end, let us take the derivative with respect to the replica index at $R=1$ of both sides of Eq.~\eqref{EqSumRule}. 
Thus, we obtain
\begin{align}
    &\frac{d}{dr}\bigg(\frac{dC_{R}(r)}{dR}\bigg|_{R=1}\bigg)=\nonumber\\
   &-\frac{3}{2}(2\pi(2-\mathcal{X}(1)))^2r^3 (g)^2\Big[\lim_{R\rightarrow1}\frac{(A_0(R))^2\langle \tilde{O}_{R}(r)\tilde{O}_{R}(0) \rangle_c}{R-1}\Big],\label{EqSumRuleSimplifiedForREqualTo1ReplicaLimit}
\end{align}
where we have used the assumption that 
{
$\mathcal{X}(R)<2$ 
in the vicinity of} $R=1$, 
and that $\mathcal{X}(R)$ is 
{there} an analytic function of $R$. 
\par
As shown in App.~\ref{AppPositivityCondition} [Eq.~\eqref{EqFinalCorrelatorExpressionInTermsOfMeasurementAvgSquareApp}], using analyticity in the number of replicas and {the} symmetry under permutation of 
replicas, one can show that the expression inside the square brackets of Eq.~\eqref{EqSumRuleSimplifiedForREqualTo1ReplicaLimit} is given by the scaling limit of the {following} lattice correlation function
\begin{align}
\overline{\big(\langle \varphi(\vec{x})\varphi(\vec{y})\rangle_{\vec{m}}-\langle \varphi(\vec{x})\rangle_{\vec{m}} \langle\varphi(\vec{y})\rangle_{\vec{m}}\big)^2}.\label{EqFinalCorrelatorExpressionInTermsOfMeasurementAvgSquare}
\end{align}
{The overbar denotes the 
average over measurement outcomes ${\vec m}$ {using Bayes' rule (or, equivalently, Born's rule in the quantum RK formulation)}.}
Since the above correlation function is manifestly non-negative this implies that the expression inside the square brackets on the RHS of Eq.~\eqref{EqSumRuleSimplifiedForREqualTo1ReplicaLimit} is also non-negative. Thus, due to the overall negative sign on the RHS of Eq.~\eqref{EqSumRuleSimplifiedForREqualTo1ReplicaLimit}, we obtain that
\begin{equation}
     \;\;\;\;\;\;\;\qquad\qquad\frac{dC_{\text{eff}}(r)}{dr}\leq 0,\;\;\text{where}\;\;C_{\text{eff}}(r)\equiv\frac{dC_{R}(r)}{dR}\bigg|_{R=1}\label{EqCeffTheoremLastStep}
\end{equation}
and using Eq.~\eqref{EqUVandIREffectiveCentralCharges},
\begin{equation}
   \boxed{(c_{\text{eff}})_{\text{IR}}\leq (c_{\text{eff}})_{\text{UV}}}.\label{EqCEffIsGreaterinUVthanIR}
\end{equation}
Therefore, the Casimir effective central charge $c_{\text{eff}}$, which characterizes the universal {finite-size} scaling of the Shannon entropy of the measurement record [Eq.~\eqref{EqShannonE2Dbulk}], must 
decrease {monotonically} along any relevant RG flow 
{triggered by a change in}
the measurement strength.
\section{\texorpdfstring{$g$}{Lg}-effective theorem: \texorpdfstring{$(1+1)D$}{Lg} Quantum Critical Ground States Under Measurements\label{Sec1dQuantumGroundState}}
{The ground state of a  critical one-dimensional quantum Hamiltonian  describing a standard CFT (such e.g. a quantum Ising, Tricritical Ising, 3-state Potts Hamiltonian)
with periodic boundary conditions 
can be generated in the familiar fashion
by imaginary-time ($\tau$) evolution with the critical Hamiltonian from $\tau=\pm \infty$ to the $\tau=0$ time-slice, and formulated as a path integral in space-(imaginary)time on an infinite cylinder. Measurements performed on the 
ground state then act solely on the
$\tau=0$ {(imaginary)} time-slice,  a circle of length $L$ in space-time~\cite{GarrattWeinsteinAltman2022,LeeJianXu,PatilLudwig2024}, which represents a {random} defect line 
on the cylinder with randomness arising from Born's rule.}
More
{specifically,} the properties of the monitored ground state can be obtained by 
{studying}
the following 
{replicated classical 2D stat-mech Hamiltonian on the cylinder}
in the replica limit $R\rightarrow1$,
\begin{align}
     -\mathcal{H}_R&=-\sum_{a=1}^RH_c^{(a)}+{\Delta}\sum_{\vec{x}}\delta(\tau)\sum_{\substack{a\neq b\\a,b=1}}^R\varphi^{(a)}(\vec{x})\varphi^{(b)}(\vec{x})\nonumber\\
     &=-\sum_{a=1}^RH_c^{(a)}+{\Delta}\sum_{{x}}\sum_{\substack{a\neq b\\a,b=1}}^R\varphi^{(a)}({x},\tau=0)\varphi^{(b)}({x},\tau=0)
    \label{EqReplicaTheoryDefect}
\end{align}
where $H_c$ is the 
critical {classical Hamiltonian on the cylinder,} 
$\varphi({x}, \tau=0)$ is the classical stat-mech observable corresponding to the (mutually commuting) local quantum measurement operator $\hat{\varphi}(x)$ {on the defect},
where both have support only on a few sites, 
and $\Delta$ is the
{measurement}
strength.
{In analogy with the setup in}
Eq.~\eqref{EqReplicaTheory}, the above expression for the replica Hamiltonian is exact for a Gaussian measurement protocol, but is expected to capture universal physics of 
{\textit{any}}
generic measurement protocol
{\textit{exactly}}~\footnote{{
owing to irrelevance of higher cumulants.}}.
Note that in contrast to Eq.~\eqref{EqReplicaTheory}, the replica interaction in the above replica theory is localized on the imaginary time $\tau=0$ slice. This is because in contrast to the $2D$ Bayesian inference/monitored {RK wavefunction} problems from Sec.~\ref{SecBayesian}, here measurements are performed, {as already mentioned,} only on one-dimensional (quantum) degrees of freedom, which in turn correspond to a (random) defect line in the $2D$ stat-mech description.\par
We will again consider 
{a particular} critical fixed point in the monitored phase diagram of the ground state and study a relevant RG flow induced by changing the measurement strength. A simple example of such a critical point is, of course,
{one at which}
{the}
measurement strength is zero. 
{Here, in contrast,}
we will 
consider a 
{most}
general scenario where the critical
{fixed}
point can occur at a non-zero strength of measurements,
{including also, amongst others,  
 weak-measurement measurement-dominated fixed
 points in Ref.~\cite{PatilLudwig2024,KumarPatilLudwigVasseur}, and the projective limit ($\Delta=\infty$) fixed points~\cite{KumarPatilLudwigVasseur,KhannaMurcianoVasseur20261} 
{that can be}
obtained by 
projectively measuring the critical ground state.}

We 
{want to}
investigate a \textit{relevant} RG flow induced by changing the measurement strength $\Delta_c\to \Delta_c+\delta\Delta$ at such a critical fixed point. 
Following the steps in Sec.~\ref{SubSecFieldTheory}, one 
{readily verifies} that the system at measurement strength
$\Delta_c+\delta\Delta$
should be described by the following $(1+1)D$ 
{(renormalized)}
defect replica field theory perturbed on a one-dimensional defect line {with the action given by}
\begin{equation}
    \mathcal{S}_R=\mathcal{S}^*_{R}
    +
    g\,A_0(R)\int_0^L d{x} \;\; \tilde{O}_{R}({x}, \tau=0),\label{EqPerturbedDefectFieldTheory}
\end{equation}
where $\mathcal{S}^*_{R}$ is the action of the \textit{defect} replica CFT for 
the 
{UV}
critical {fixed} point, and $\tilde{O}_{R}(x,0)$ is the relevant field with scaling dimension $\mathcal{X}(R)<2$ in this CFT that couples to the change in measurement strength on the lattice.  [See the {analogous} discussion in Sec.~\ref{SecBayesian}, and Eqs.~\eqref{EqPerturbingOperator} and~\eqref{EqContinuumFieldExpansionofO}.]
\par
By folding along the defect line $\tau=0$~\cite{LeclairLudwig}, we can study the defect replica field theory in Eq.~\eqref{EqPerturbedDefectFieldTheory} as a boundary replica field theory.
To study the RG flows for this $(1+1)D$ boundary replica field theory, we can use the gradient formula~\cite{FriedanKonechny,FriedanKonechny2006} due to Friedan and Konechny~\footnote{Here we are using the following relation for the trace of the boundary energy-momentum tensor $\theta_R(x)$~\cite{FriedanKonechny,GhoshalZamolodchikov,PatilLudwig20251} for the renormalized {boundary/defect}
field theory in Eq.~\eqref{EqPerturbedDefectFieldTheory}  $$\theta_R({x})=-2\pi(1-X(R)) A_0(R)g\tilde{O}_R(\vec{x}, \tau=0).$$}, which is the boundary analogue of Zamolodchikov's differential equation for {2D}  bulk RG flows,
\begin{align}
    &\frac{d\mathfrak{s}_R(L)}{d \ln L}
    =
    -4\pi^2 (A_0(R)g)^2(1-\mathcal{X}({R}))^2\frac{1}{2L}\times \nonumber\\&\;\;\;\;\times\int_{0}^{L}dx \Big(\frac{L}{\pi}\sin\big(\frac{\pi x}{L}\big)\Big)^2\bigg(\langle \tilde{O}_{R}({x}, \tau=0)\tilde{O}_{R}({0}, \tau=0)\rangle_c\bigg).
    \nonumber\\ \label{EqFriedanKonechnyGFAppliedToThReplicaTheory}
\end{align}
{Here,} the correlation function on the RHS is calculated on the boundary of the half-cylindrical geometry obtained by folding 
{the cylinder}
along the defect
{at $\tau=0$. The quantity
$\mathfrak{s}_R(L)$ is defined by}
\begin{equation}
    \mathfrak{s}_R(L):=\Big(1-L\frac{\partial}{\partial L}\Big)\ln z_R(L),\label{EqDefSRL}
\end{equation}
where $\ln z_R(L)$ is the boundary/defect free energy of the defect{/boundary} replica theory in Eq.~\eqref{EqReplicaTheoryDefect} {in the scaling regime}.
Taking the derivative of Eq.~\eqref{EqFriedanKonechnyGFAppliedToThReplicaTheory} 
{ with respective to the number
{$R$} of replicas}
at $R=1$ {yields}
\begin{align}
    &\frac{d}{d \ln L}\Big(\frac{d\mathfrak{s}_R(L)}{dR}\bigg|_{R=1}\Big)\nonumber
    =\\&
    -4\pi^2 g^2(1-\mathcal{X}({1}))^2\frac{1}{2L}\int_{0}^{L}dx \Big(\frac{L}{\pi}\sin\big(\frac{\pi x}{L}\big)\Big)^2 \times \nonumber\\&\;\;\;\;\;\;\;\;\;\;\;\;\;\;\;\;\times\bigg[\lim_{R\to1}\frac{(A_0(R))^2\langle \tilde{O}_{R}({x}, \tau=0)\tilde{O}_{R}({0}, \tau=0)\rangle_c}{R-1}\bigg].
    \label{EqIntermediateStepGeffTheorem}
\end{align}
{In analogy with}
the proof of the $c$-effective theorem,
{Sec.~\ref{Sec2DClassicalCrit},}
using the permutation symmetry of replicas and analyticity in replica index, it can be shown
[see App.~\ref{AppPositivityCondition}, Eq.~\eqref{EqFinalCorrelatorExpressionInTermsOfMeasurementAvgSquare1dDefectApp}] 
{that}
the quantity inside the square brackets of the above equation is given by the scaling limit of
\begin{align}
\overline{\big(\langle \hat{\varphi}(\vec{x})\hat{\varphi}(\vec{y})\rangle_{\vec{m}}-\langle \hat{\varphi}(\vec{x})\rangle_{\vec{m}} \langle\hat{\varphi}(\vec{y})\rangle_{\vec{m}}\big)^2},\label{EqFinalCorrelatorExpressionInTermsOfMeasurementAvgSquareQuantum1D}
\end{align}
which is a 
{Born-rule}
averaged quantity calculated in the post-measurement ensemble of the quantum ground state, and due to its manifest non-negativity we obtain that
\begin{equation}
     \qquad\qquad\frac{d\mathfrak{s}_{\text{eff}}(L)}{d\ln L}\leq 0,\;\;\text{where}\;\;\mathfrak{s}_{\text{eff}}(L)=\frac{d\mathfrak{s}_{R}(L)}{dR}\bigg|_{R=1}.\label{EqseffTheoremLastStep}
\end{equation}
In particular, then
\begin{equation}
   \boxed{(s_{\text{eff}})_{\text{IR}}\leq (s_{\text{eff}})_{\text{UV}}},\label{EqSEffTheorem}
\end{equation}
where 
\begin{align}
    &(s_{\text{eff}})_{\text{IR}}=\frac{d\mathfrak{s}_{R}(L=\infty)}{dR}\bigg|_{R=1},\\&(s_{\text{eff}})_{\text{UV}}=\frac{d\mathfrak{s}_{R}(L=0)}{dR}\bigg|_{R=1}.\label{EqUVandIREffectiveSeff}
\end{align}
Thus, Eq.~\eqref{EqseffTheoremLastStep} and Eq.~\eqref{EqSEffTheorem} establish the monotonic decrease of 
{$s_{\text{eff}}=\ln g_{\text{eff}}$ [Eq.~\eqref{EqDefofGeff}],}
which characterizes the universal 
{finite-size} scaling of the Shannon entropy of the measurement record [Eq.~\eqref{EqShannonE1Ddefect}], under any \textit{relevant} RG flow induced by a change in the measurement strength.
Moreover, using Eq.~\eqref{EqDefSRL} and the fact that {the} Shannon entropy is the derivative of the replicated defect free energy $\ln z_R(L)$ at $R=1$~\footnote{$S_{Shannon}(L)=-\frac{d\ln z_R(L)}{dR}\Big|_{R=1}$, where $\ln z_R(L)$ is the defect free energy of the defect replica theory [Eq.~\eqref{EqReplicaTheoryDefect}].}, Eq.~\eqref{EqseffTheoremLastStep} translates into the following concavity condition for the Shannon entropy of the measurement record in the scaling regime,
\begin{equation}
   \boxed{\frac{d^2S_{Shannon}(L)}{dL^2}\leq0}.\label{EqInequalityOnShannon}
\end{equation}
\section{\texorpdfstring{$b$}{Lg}-effective theorem: \texorpdfstring{$(2+1)D$}{Lg} Quantum Critical Ground States Under Measurements\label{Sec2DQuantumCrit}}
{If we now}
consider performing
{quantum Born-rule}
measurements with a local
operator $\hat{\varphi}(\vec{x})$ on a $(2+1)D$ quantum critical ground 
state~\footnote{{I.e., the vector ${\vec x}$ labels positions in 2D position space of (2+1)D Euclidean space-time.}}, the replica $R\to 1$ theory is given by
\begin{align}
    \mathcal{H}_R&=-\sum_{a=1}^RH_c^{(a)}+{\Delta}\sum_{\vec{x}}\sum_{\substack{a\neq b\\a,b=1}}^R\varphi^{(a)}(\vec{x},\tau=0)\varphi^{(b)}(\vec{x},\tau=0),
    \label{EqReplicaTheory2DDefect}
\end{align}
where $H_c$ is 
the
classical
critical {3D stat-mech} Hamiltonian corresponding to the $(2+1)D$ quantum critical ground state and 
$\varphi({\vec x}, \tau=0)$
is the classical stat-mech observable corresponding to the
(mutually commuting) local quantum measurement operator, and $\Delta$ is the measurement strength. Then, to study a \textit{relevant} RG flow induced by the change in measurement strength $\Delta$, analogous to Sec.~\ref{Sec1dQuantumGroundState}, we will study the following 
{(renormalized)}
$(2+1)D$ defect replica field theory~\footnote{in Euclidean flat space} with a two-dimensional defect plane at $\tau=0$
\begin{equation}
    \mathcal{S}_R=\mathcal{S}^*_{R}
    +
    g\,A_0(R)\int d^2{\vec{x}} \;\tilde{O}_{R}(\vec{x}, \tau=0),\label{EqPerturbed2DDefectFieldTheory}
\end{equation}
where $\mathcal{S}_R^{*}$ is the action of the defect replica CFT 
{of}
the UV
defect 
fixed point, and $\tilde{O}_R(\vec{x},0)$ is the relevant field in this CFT that couples to the
change in the measurement strength.
\par
As discussed in Sec.~\ref{SecIntro}, the universal quantity 
{that we want}
to track along the RG flow is the effective $b$-anomaly $b_{\text{eff}}$ [Eq.~\eqref{EqShannonE2Ddefect}].
For a two-dimensional defect in a $(2+1)D$ CFT, the difference between the value of the $b$-anomaly in
{the IR and the UV} can be obtained {by} using a sum-rule due to Jensen and O'Bannon~\cite{OBannonJensen}. In particular, as we discuss in App.~\ref{AppBAnomalySumRule},
{using} the Jensen and O'Bannon sum rule applied to the defect replica field theory in Eq.~\eqref{EqPerturbed2DDefectFieldTheory}, we obtain
\begin{align}
    &b_{\mathrm{IR}}(R) - b_{\mathrm{UV}}(R)\nonumber
    = -6\pi^2\,(A_0(R) g)^2(2-\mathcal{X}(R))^2\times \\&\qquad\qquad\times\int_0^\infty dr\, r^3\, \langle \tilde{O}_R(r,{\tau=0})\,\tilde{O}_R(0,{\tau=0})\rangle_c
    \label{EqOJSumRule}.
\end{align}
{Taking}
the derivative
of the above sum-rule
{with respect to the number of replicas $R$} at $R=1$ gives
\begin{align}
    &\frac{db_{\mathrm{IR}}(R)}{dR}\big|_{R=1} - \frac{db_{\mathrm{UV}}(R)}{dR}\big|_{R=1}=-6\pi^2\,g^2(2-X(1))^2\times\nonumber
    \\& \;\times\int_0^\infty dr\, r^3\, \Big[\lim_{R\rightarrow1}\frac{(A_0(R))^2\langle \tilde{O}_{R}(r,{\tau=0})\tilde{O}_{R}(0,{\tau=0}) \rangle_c}{R-1}\Big].\label{EqBAnomalySumRuleAppliedToReplicaFieldTheorySimplified}
\end{align}
Then, analogous to Eq.~\eqref{EqFinalCorrelatorExpressionInTermsOfMeasurementAvgSquare} and~\eqref{EqFinalCorrelatorExpressionInTermsOfMeasurementAvgSquareQuantum1D}, the quantity in the square brackets is given by the scaling limit of the following lattice correlation function [see App.~\ref{AppPositivityCondition}, Eq.~\eqref{EqFinalCorrelatorExpressionInTermsOfMeasurementAvgSquare2dDefectApp}]
\begin{align}
\overline{\big(\langle \hat{\varphi}(\vec{x})\hat{\varphi}(\vec{y})\rangle_{\vec{m}}-\langle \hat{\varphi}(\vec{x})\rangle_{\vec{m}} \langle\hat{\varphi}(\vec{y})\rangle_{\vec{m}}\big)^2}.
\end{align}
Since this lattice correlation function is manifestly non-negative, this implies that the \textit{effecive} $b$-anomaly must decrease
{upon}
the relevant RG flow introduced by a change in the measurement strength,
\begin{equation}
    \boxed{(b_{\text{eff}})_{\text{IR}}\leq (b_{\text{eff}})_{\text{UV}}},\label{EqBeffectivetheorem}
\end{equation}
where 
\begin{align}
    (b_{\text{eff}})_{\text{IR}}=\frac{db_{\text{IR}}(R)}{dR}\big|_{R=1}, \;\text{and} \;(b_{\text{eff}})_{\text{UV}}=\frac{db_{\text{UV}}(R)}{dR}\big|_{R=1}.\label{EqUVandIREffectiveBAnomaly}
\end{align}
Therefore, Eq.~\eqref{EqBeffectivetheorem} establishes that the effective $b$-anomaly, that characterizes the universal 
{finite-size}
scaling of the Shannon entropy of the measurement record at a {given} critical point {[Eq.~\eqref{EqShannonE2Ddefect}]} must be greater than
{that same quantity at} 
{other}
critical points
{which} 
can be reached by a relevant RG flow triggered by a change in the measurement strength.~\footnote{Note that,
{in exact analogy with the unitary situations~\cite{OBannonJensen},}
the statement of the $b$-effective theorem is weaker than the $c$-effective or the $g$-effective theorem in the sense that, unlike the latter theorems, we have \textit{not} identified a universal scaling function that \textit{monotonically} decreases {\textit{all along}} the RG flow, and 
{the}
theorem is only an inequality between the UV and the IR value of the effective $b$-anomaly. {(This, of course, is the quantity of key physical interest.)}
In contrast, both the $c$-effective and the $g$-effective theorem identify a monotonically decreasing function [Eqs.~\eqref{EqCeffTheoremLastStep} and~\eqref{EqseffTheoremLastStep}] {\textit{all along}} the RG flow, but even then the statement about the monotonic decrease translates into a statement about the Shannon entropy, the physical quantity of interest, only for the case of the $g$-effective theorem [Eq.~\eqref{EqInequalityOnShannon}].}

\section{Discussion\label{SecDisc}}
Several examples of the $c$-effective and 
{the}
$g$-effective 
{theorems}
have been discussed in
{the}
recent literature.
For example, in the 
{phase diagram}
for the {Bayesian inference problem of a} $2D$ classical Ising model under bond energy measurements~\cite{PutzGarrattNishimoriTrebstZhu,NahumJacobsen}, {exactly dual to that of a 2D deformed toric code wavefunction~\cite{CastelnovoChamon,PapanikolaouRamanFradkin,IsakovFendleyLudwigTrebstTroyer} under Pauli$-Z$ measurements,} there is a RG flow from the 
{measurement-dominated}
tricritical point
to the unmeasured Ising critical point, which is induced by reducing the measurement strength. 
The latter tricritical point was identified
as
a 
`\textit{higher}' Nishimori critical point
{in ~\cite{PatilPutzTrebstZhuLudwig,WieseDasNahum}}, with 
{a higher}
replica symmetry compared to the `ordinary' Nishimori critical point {familiar from}
the random-bond Ising model (RBIM).
The numerically observed value for the Casimir effective central charge at 
{this}
higher Nishimori critical point is $0.522(1)$~\cite{PatilPutzTrebstZhuLudwig}, which is larger than
{the}
central charge $=1/2$ of the
{unmeasured} Ising critical point, in agreement with the monotonic decrease following from the $c$-effective theorem. 
{Analogous observations have been made in the Bayesian inference phase diagram of the 2D classical $q$-state ($2 < q < 4$) Potts models under bond-energy measurements in Ref.~\cite{PatilPutzMukherjeeZhuTrebstLudwig}, for the RG flow from the higher Nishimori
{Potts}
critical point to an attractive fixed point, and also for the RG flow from the unmeasured Potts critical point to the same attractive fixed point. (Also see the earlier
{perturbative} observation regarding the latter flow made using an epsilon expansion in~\cite{NahumJacobsen}.)}
A straightforward implication of the theorem is also that the ordinary Nishimori critical points should have a positive Casimir effective central charge, which is numerically known to be true {for over 20 years~\cite{PiccoPujolHonecher2006,HoneckerPiccoPujol2001}, but an explanation of which only emerges now in the context of our 
{theorem:}
}
This is because ordinary Nishimori critical points are realized as unstable critical points in the Bayesian inference problem for an infinite temperature stat-mech model~\cite{Iba_1999,NahumJacobsen,PutzGarrattNishimoriTrebstZhu} and changing the measurement strength drives {the} RG flow to a gapped state {whose effective central charge vanishes by definition}.
The same ordinary Nishimori critical points, of course, 
also 
appear 
{in a variety of 
other
physical problems~\cite{Nishimori_1980,Iba_1999,DennisKitaevLandahlPreskill,LessaStrongToWeak},}
and this 
obvious 
implication of the $c$-effective theorem serves as a 
non-trivial
{universal}
result relevant for 
ordinary Nishimori critical points appearing in Bayesian inference phase diagrams~\cite{Iba_1999}, optimal decoding problems~\cite{DennisKitaevLandahlPreskill},
strong-to-weak spontaneous symmetry breaking transitions~\cite{LessaStrongToWeak}, and random-bond stat-mech 
{models}~\cite{Nishimori_1980}.
\par
For the $g$-effective theorem, the numerically obtained values of $s_{\text{eff}}=\ln g_{\text{eff}}$ in Ref.~\cite{KumarPatilLudwigVasseur} for the post-measurement ensemble of the tricritical Ising ground state under energy measurements and the Ising ground state under spin measurements~\cite{PatilLudwig2024}
are seen to monotonically decrease in the finite-size crossover analysis and the infrared values are negative, in agreement with the $g$-effective theorem. 
The measurements are RG relevant at the unmeasured critical ground state in both of 
{the above-mentioned setups}
and the value of $s_{\text{eff}}$ can also be calculated using an epsilon expansion~\cite{PatilLudwig2024,JengLudwig},
which also gives a negative value. 
Recently, a perturbative analytic 
calculation of $s_{\text{eff}}$ {using tools from boundary CFT was done}
for the Ising critical ground state under spin measurements
in Ref.~\cite{KhannaMurcianoVasseur20262} {(also see Ref.~\cite{Rajabpour2026} for a related result)}.
{For} 
the Ising critical ground state 
subjected to energy measurements, the measurements are RG irrelevant at the unmeasured ground state, and there is a RG flow from the projective limit back to the unmeasured critical point~\cite{WeinsteinSajithAltmanGaratt,YangMaoJian}. 
{In the latter case, the}
value of $s_{\text{eff}}$ is positive at the projective limit~\cite{Pasquier}, 
{and hence the RG flow is again}
consistent with the theorem. 
{In fact,}
{at}
the projective limit, the post-measurement ensemble 
{for}
the Ising critical ground state under 
spin measurements {is exactly Kramers-Wannier dual to that for the Ising critical ground state under energy measurements,}
and the value of 
$s_{\text{eff}}$ {for the two ensembles} differs by a factor of $\ln 2$ (encoded in the two-to-one mapping of the duality), {which makes $s_{\text{eff}}$ negative for the former ensemble but positive for the latter~\cite{Pasquier}.}
Interestingly, as {we} discussed above, the RG flow {between the unmeasured and the projective limit} is 
{indeed}
opposite in the two scenarios~\cite{KumarPatilLudwigVasseur,WeinsteinSajithAltmanGaratt}, and the
decrease 
of $s_{\text{eff}}=\ln g_{\text{eff}}$ 
{upon RG flow}
predicted by the $g$-effective theorem is consistent in both cases (!).\par
An application of the $b$-effective theorem 
{occurs}
for the $(2+1)D$ quantum Ising critical ground state subjected to spin or bond-energy measurements. In particular, the setup with bond-energy measurements is exactly dual to the setup of the $2D$ toric code in a transverse-field at its critical point~\cite{FradkinShenker,TupitsynKitaevProkofevStamp} and subjected to 
{Pauli $X$-}measurements on
qubits. If we trace over the measurement record in the latter problem, we get the problem of a decohered critical toric code in a transverse-field that was recently studied in Ref.~\cite{WeinsteinGarratt}. Ref.~\cite{WeinsteinGarratt} found an unstable finite-decoherence{-strength} critical point in this phase diagram, 
{and an analogous {unstable} finite-measurement-strength critical point}
is also expected to exist in the corresponding monitored phase diagram~\footnote{{Since the scaling dimension of the energy field is $X_\mathcal{E}=1.41262528(29)$~\cite{Chang2025,PhysRevD.86.025022} in the $3D$ Ising CFT, measurements are RG irrelevant with the RG eigenvalue $y_\Delta=2-2X_{\mathcal{E}}{<0}$ at the unmeasured critical ground state governed by the $3D$ Ising CFT.}} where we 
have 
access to 
the measurement record. 
{Then} reducing the measurement strength at the finite-measurement-strength point is a relevant perturbation that drives {a RG} flow to the unmeasured critical ground state, {and} the $b$-effective theorem implies that the value of $b_{\text{eff}}$ at the latter finite-measurement-strength critical point in the monitored problem should be positive, i.e. greater than the trivially 
{vanishing value of} $b_{\text{eff}}$ 
{at} the unmeasured ground state.~\footnote{{Also, {without another intermediate fixed point,}
increasing the measurement strength at the finite-measurement-strength critical point 
{should}
drive a RG flow to the projective limit critical fixed point, {and} the value of $b_{\text{eff}}$ at the projective limit should be less than that at the finite-measurement-strength fixed point.}}
\par
Since there is \textit{no} RG flow with exactly $R=0$ or $R=1$ replica {copies}~\footnote{This is because there are no replicas at $R=0$, and at $R=1$ there is only one replica copy but no other replica to interact with it.}, assuming a non-zero change 
in 
{a}
universal 
{quantity upon a}
RG flow 
{with}
{an} 
intermediate number of replicas $0<R<1$, the
{\textit{decrease}}
following from any of the above theorems in the $R\rightarrow1$ replica limit implies the
\textit{increase} 
of the 
corresponding 
{effective}
universal 
{quantity}
upon 
{the corresponding}
RG flow~\footnote{{It is expected that as we tune the replica limit of a $R$-replica theory from $R\to1$ to $R\to0$, the critical points and RG flows on the line given by the critical point of the unmeasured system in the monitored phase diagram should typically deform into critical points and RG flows on a curve in the phase diagram for the corresponding uncorrelated quenched disorder problem.} {The replica $R\to0$ `cousins' of the critical points 
for a replica theory in the $R\to1$ limit 
can {then} be 
straightforwardly inferred by
comparing the phase diagrams of the uncorrelated quenched disorder problem with that of the corresponding monitored problem. [See, e.g., the discussion in Ref.~\cite{PatilPutzTrebstZhuLudwig,PatilPutzMukherjeeZhuTrebstLudwig}.]}
} 
of 
the 
replica 
{theory in the replica $R\to0$ limit.~\footnote{{This, of course, assumes analytic dependence of the universal quantity on the number of replicas $R$ in the entire interval $R\in [0,1]$.}}}
The 
details of 
this 
argument can be found in Sec.~IV of Ref.~\cite{PatilLudwig20251}.
In particular, the above mentioned argument gives 
modest insight into the critical physics of $2D$ classical quenched-disordered 
{systems}
{with spatially uncorrelated randomness}
{that are described by replica theories in the $R\to0$ replica limit, and}
where various examples of the RG flows and Casimir effective central charges have been studied in the literature {over several decades}.
For example, 
{upon}
the RG flow from the (ordinary) Nishimori critical point to the Ising critical point in the random-bond Ising model (RBIM),
the Casimir effective central charge is known 
{(from numerical results)} to increase~\cite{PiccoPujolHonecher2006,HoneckerPiccoPujol2001}, which is consistent with the above argument~\cite{PatilPutzTrebstZhuLudwig}. 
{A similar discussion in the phase diagram of {the two-dimensional  random-bond $q$-state Potts models ($2 < q < 4$)} was presented in Ref.~\cite{PatilPutzMukherjeeZhuTrebstLudwig}, where the Casimir effective central charge increases upon the RG flow from the (ordinary) Nishimori critical point~\cite{JacobsenPicco} to the attractive ferromagnetic fixed point~\cite{Ludwig-Potts-OPE-RG-NPB285-1987-97,LUDWIGCardy}, and the RG flow from the clean Potts critical point to the {same} attractive ferromagnetic fixed point.}
{The above argument also applies to the analogous increase of the Casimir effective central charge observed in the phase diagram of the disordered $O(n)$ ($n_*<n<1$, for $n_*\sim0.5$) model~\cite{ShimadaJacobsenKamiya} upon RG flow from the clean critical point to an attractive random critical fixed point~\cite{SHIMADA2009707}, and also upon RG flow from a multicritical random fixed point to the latter attractive random fixed point~\cite{ShimadaJacobsenKamiya}.}
{{The above discussion}
should be, of course, compared with the discussion in the monitored phase diagrams at the
{beginning} of this section.}
\par
{{In conclusion,} 
standard {non-perturbative} RG monotonicity theorems for translationally invariant quantum field theories~\cite{Zamolodchikovctheorem,CARDY1988749,KomargodskiSchwimmer,AffleckLudwig1991PRL,FriedanKonechny,Klebanov2011,Jafferis2011,CasiniHuerta21D} 
{don't apply to}
problems where translational symmetry is broken by {quenched impurity-type disorder or measurement-induced randomness}.}
{Our non-perturbative {monotonicity} theorems 
thus 
identify key universal principles for critical phenomena and RG flows in monitored classical and quantum matter, where the randomness in measurement outcomes breaks translational invariance.
{Moreover, our theorems also
{provide
indirect insight}
that explains several known RG flows in the presence of (uncorrelated) impurity-type disorder.}}
\begin{acknowledgments}
{We thank Zohar Komargodski for pointing us to Ref.~\cite{OBannonJensen}. We also thank Abhishek Kumar, Rohit Mukherjee, Malte P\"utz, Simon Trebst, Romain Vasseur and Guo-Yi Zhu for collaborations on related projects and helpful discussions.}
\end{acknowledgments}

\appendix
\section{The Shannon entropy of the measurement record for \texorpdfstring{$(2+1)D$}{Lg}
quantum critical ground state under measurements\label{App2DDefectShannonEntropyScalingForm}}

{In this appendix, we will derive the universal finite-size scaling form in Eq.~\eqref{EqShannonE2Ddefect} for the Shannon entropy of the measurement record for a $(2+1)D$ quantum critical ground state under measurements.}\par
The Shannon entropy of the measurement record $S_{\text{Shannon}}$
\begin{equation}
    S_{\mathrm{Shannon}} = -\sum_{\vec{m}} p(\vec{m})\ln p(\vec{m}),
\end{equation}
using the replica trick, 
can be written as
\begin{equation}
    S_{\mathrm{Shannon}} = -\frac{d}{dR}\bigg|_{R=1} \ln\big(\sum_{\vec{m}} p(\vec{m})^R\big).\label{EqReplicaTrick}
\end{equation}
The function $\sum_{\vec{m}} p(\vec{m})^R$ is given by the ratio of the partition function  of the replica theory and the $R^{\text{th}}$ power of the partition function of the unmeasured critical theory $S_*$. For example, for the $(2+1)D$ quantum critical ground state under measurements,
\begin{equation}
    \sum_{\vec{m}} p(\vec{m})^R = \frac{Z_R}{Z^R}\label{EqRatioOfReplicaPartFun}
\end{equation}
where 
\begin{align}
    &Z_R=\sum_{\{\sigma_i^{(a)}\}} e^{-\mathcal{H}_{R}}\label{EqReplicaPartitionFunction}, \\&Z=\sum_{\{\sigma_i\}} e^{-H_c}
\end{align}
where $\sigma_i$ is a placeholder for degrees of freedom that define the partition function, $\mathcal{H}_{R}$ is the replica theory defined in Eq.~\eqref{EqReplicaTheory2DDefect},
and $H_c$ is the $3D$ classical critical Hamiltonian (or action in field theory language) corresponding to the {unmeasured} $ (2+1)D$ quantum critical ground state {governed by a $3D$ CFT}.
Then from Eq.~\eqref{EqReplicaTrick} and~\eqref{EqRatioOfReplicaPartFun}
\begin{equation}
    S_{\mathrm{Shannon}} = \frac{d}{dR}\bigg|_{R=1}
    \Bigl(-\ln Z_R + R \ln Z\Bigr).\label{EqShannonEntropyExpression}
\end{equation}
\vskip 0.4cm
 For a $(2+1)D$ quantum critical ground state on a two-dimensional sphere of radius $L$, the replicated partition function $Z_R$ in Eq.~\eqref{EqReplicaPartitionFunction} is defined on the space-(imaginary)-time geometry $S^2 \times \mathbb{R}$, with $\mathbb{R}$ corresponding to
 the imaginary time direction 
 {$\tau\in (-\infty,+\infty)$,}
and the defect perturbation in Eq.~\eqref{EqReplicaTheory2DDefect}
 is localized at $\tau=0$.
 To obtain the universal contribution in the Shannon entropy, we need the universal contribution in the free energy of the replicated 
 {theory,} $-\ln Z_R$ [Eq.~\eqref{EqShannonEntropyExpression}]. To this end, note that
 {in general the variation of the free energy of a field theory in curved space under a change of metric $g_{\mu \nu}$ defines the 
 energy-momentum tensor of the theory. 
 When applied to {the 
 defect CFT fixed point governing}
 the replicated 
 {lattice}
 theory in Eq.~\eqref{EqReplicaTheory2DDefect} with partition function $Z_R$, this reads}
\begin{equation}
    \delta (-\ln Z_R) =- \frac{1}{2}\int d^2xd\tau\,\sqrt{g}\;\delta g_{\mu\nu}\langle {(T^{\mu\nu})_R} \rangle,\label{EqChangeInFreeEnergy}
\end{equation}
{where $(T^{\mu\nu})_R$ is the energy-momentum tensor of the {critical fixed point of the}
replicated theory.}
Since {in the situation of current interest,}
the replica copies of the classical critical Hamiltonian $H_{c}$ are
{interacting}
only on the $\tau=0$ defect surface [Eq.~\eqref{EqReplicaTheory2DDefect}], the expectation value
{of} the 
{\textit{trace}}
of the energy-momentum tensor $ \langle (T_{\mu}^{\mu})_R(\vec{x},\tau)\rangle$ can be separated into a bulk piece and a defect piece which is localized at $\tau=0$.
Since the
{conformally invariant} bulk is unperturbed and there is no bulk Weyl anomaly in $(2+1)D=3D$, the bulk part of the {trace of the} energy-momentum tensor vanishes identically, and
\begin{equation}
  \langle (T_{\mu}^{\mu})_R(x,\tau) \rangle=\delta(\tau) \theta_R(\vec{x}),\label{EqExpOfTraceOfStressEnergyTensor}
\end{equation}
where $\theta_{R}(\vec{x})$ characterizes the expectation value of the trace of the energy-momentum tensor on the defect surface
at $\tau=0$.
If we uniformly scale the radius of the sphere and the (imaginary) time direction by $(1+\epsilon)$, the change in the metric tensor is given by
\begin{equation}
    \delta g_{\mu\nu} =2\epsilon g_{\mu \nu}.\label{EqChangeInMetricTensor}
\end{equation}
Then using Eq.~\eqref{EqChangeInFreeEnergy} and Eq.~\eqref{EqChangeInMetricTensor},
\begin{align}
    \delta (-\ln Z_R)
    &= -\epsilon \int d^2xd\tau\,\sqrt{g}\;\langle{(T_{\mu}^{\mu})_R}\rangle.\label{EqChangeInReplicaFreeEnergy}
\end{align}
and using Eq.~\eqref{EqExpOfTraceOfStressEnergyTensor}
\begin{align}
    \delta (-\ln Z_R)
    &= -\epsilon \int d^2x\,\sqrt{{g}}\,\theta_R(\vec{x}).\label{EqTopologicalIntegral}
\end{align}
\par
At the
{critical}
fixed point of the {replicated} theory, 
the trace of the energy-momentum tensor 
on the defect 
{contains {a} contribution}
proportional to the Ricci scalar ($\hat{\mathcal{R}}$) of {the}  defect surface~\cite{HenningsonSkenderis,SchwimmerTheisen,GrahamWitten},
\begin{equation}
    \theta_R(\vec{x})= \frac{1}{24\pi}\,b_R\,\hat{\mathcal{R}},
\end{equation}
where 
{$b_R$}
is the universal  `\textit{defect anomaly}' that characterizes the 
{critical}
fixed
{point} {of the replicated theory.}
{{Since} we are in three space-(imaginary)-time dimensions and the defect-surface has no 
extrinsic curvature~\footnote{{This is simply because the defect surface is a constant imaginary-time slice in the ($2D$ space)$\times$(imaginary-time) geometry.}}, 
{the {above} $b$-anomaly}
is the only {universal} contribution to the trace of the energy-momentum tensor}.
Then from Eq.~\eqref{EqTopologicalIntegral} and the Gauss--Bonnet theorem,
\begin{equation}
   \delta (-\ln Z_R) = -\epsilon\frac{b_R}{24\pi}\,(8\pi)=-\frac{b_R}{3}\epsilon.\label{Eqb_Rln ZR}
\end{equation}
Since $\epsilon=\delta L/L$ in Eq.~\eqref{EqChangeInMetricTensor} characterizes the change in radius $L$, the above result can be integrated to obtain that
\begin{equation}
    -\ln Z_R ={-}\frac{b_R}{3}\ln({L})+ R \,\mathfrak{f}^{bulk}4\pi L^2\beta+\mathfrak{f}^{surf}_R 4\pi L^2+\mathcal{O}(1)
\end{equation}
{where}
we have included the non-universal bulk free energy density $\mathfrak{f}^{bulk}$ and also the non-universal defect free energy density $\mathfrak{f}^{surf}$ pieces.
{Here}
$\beta$ is the length in the imaginary time direction, and since the CFT is perturbed only on the defect, the bulk contribution in $-\ln Z_{R}$ gets canceled with that from the $R$-copies of the unmeasured CFT partition function in Eq.~\eqref{EqShannonEntropyExpression}
\begin{equation}
    -\ln Z_{R}+R\ln Z=\mathfrak{f}^{surf}_R 4\pi L^2- \frac{b_R}{3}\ln({L})+\mathcal{O}(1).
\end{equation}
Consequently, the Shannon entropy of the measurement record [Eq.~\eqref{EqShannonEntropyExpression}]
{takes the following finite-size scaling} form
\begin{equation}
    S_{Shannon}=\mathfrak{f} (4\pi L^2)- \frac{b_{\text{eff}}}{3}\ln ({L})+\mathcal{O}(1),
\end{equation}
where we have defined
\begin{align}
    &\mathfrak{f}=\frac{d}{dR}\Big|_{R=1}(\mathfrak{f}_{R}^{\text{surf}}),\\
    &b_{\text{eff}}=\frac{d}{dR}\Big|_{R=1}b_R.
\end{align}
Thus, we see that an effective
{$b$-anomaly}
`$b_{\text{eff}}$' characterizes the universal information content in the Shannon entropy of the measurement record as shown in Eq.~\eqref{EqShannonE2Ddefect}.
\section{A positivity condition\label{AppPositivityCondition}}
{In this appendix, we will derive a key relation that gives us the positivity condition, which subsequently establishes the decrease upon RG flow of the respective universal quantities in all three of our theorems. (Sec.~\ref{Sec2DClassicalCrit},~\ref{Sec1dQuantumGroundState}~and~\ref{Sec2DQuantumCrit}.)}\par
{Let's start with Eq.~\eqref{EqPerturbedFieldTheory} in the proof of the $c$-effective theorem in Sec.~\ref{Sec2DClassicalCrit}.}
The correlation function $\langle \tilde{O}_{R}(r)\tilde{O}_{R}(0) \rangle_c$ in the field theory in Eq.~\eqref{EqPerturbedFieldTheory} is precisely given by the scaling limit [Eq.~\eqref{EqScalingLimit}] of the correlation function of the 
lattice {perturbation} operator $O_{R}(\vec{x})$ [Eq.~\eqref{EqPerturbingOperator}] in the perturbed lattice replica theory in Eq.~\eqref{EqPerturbedLatticeReplicaTheory}.
In particular, from Eq.~\eqref{EqContinuumFieldExpansionofO},
\begin{align}
    &(A_0(R))^2\langle \tilde{O}_{R}(r)\tilde{O}_{R}(0) \rangle_c\nonumber\\&=\lim_{\substack{\epsilon,\delta \Delta \rightarrow0\\(\delta \Delta)\epsilon^{\mathcal{X}(R)-2}=g}}\epsilon^{-2\mathcal{X}(R)} \langle O_{R}(\vec{x})O_{R}(\vec{y})\rangle_{c},\label{EqLatticeToContinuumCorrelationFunction}
\end{align}
where we have set the origin of the continuum space at the lattice site $\vec{y}$ 
{of}
the lattice model and
the lattice distance of {the site}
$\vec{x}$ from 
{$\vec{y}$}
is given by $r/\epsilon$, where $r$ is the continuum
distance from the origin and $\epsilon$ is the lattice spacing.
{As mentioned above, in}
Eq.~\eqref{EqLatticeToContinuumCorrelationFunction}, the correlation function $\langle \tilde{O}_{R}(r)\tilde{O}_{R}(0) \rangle_c$ is evaluated in the field theory in Eq.~\eqref{EqPerturbedFieldTheory} and $\langle O_{R}(\vec{x})O_{R}(\vec{y})\rangle_{c}$ is evaluated on the lattice using the lattice $R$-replica theory in Eq.~\eqref{EqPerturbedLatticeReplicaTheory}. 
Using the replica permutation symmetry of the replica theory in Eq.~\eqref{EqPerturbedLatticeReplicaTheory}, one can easily verify that
\begin{align}
   \big(\langle O_{R}(\vec{x})\rangle\big)^2=&\,R^2(R-1)^2(\langle\varphi^{(1)}(\vec{x})\varphi^{(2)}(\vec{x})\rangle_{R})^2\nonumber\\&+\mathcal{O}((R-1)^2)\label{EqTraceSquare},
\end{align}
where we have used Eq.~\eqref{EqAlpha} for $\alpha(R)$ 
{which is of} $\mathcal{O}(R-1)$.
On the other hand, the
correlation function
$\langle O_{R}(\vec{x})O_{R}(\vec{y})\rangle$ can {also} be  
{simplified using the permutation symmetry of}
replicas, {and we obtain} 
\begin{align}
    &\langle O_R(\vec{x})O_R(\vec{y})\rangle=2R(R-1)\times\nonumber\\
    &\times\bigg(\langle \varphi^{(1)}(\vec{x})\varphi^{(1)}(\vec{y})\varphi^{(2)}(\vec{x})\varphi^{(2)}(\vec{y})\rangle_R+\nonumber
    \\&\;\;\;\;\;\;\;\;+\frac{(R-2)(R-3)}{2}\langle\varphi^{(1)}(\vec{x})\varphi^{(2)}(\vec{x})\varphi^{(3)}(\vec{y})\varphi^{(4)}(\vec{y})\rangle_R\nonumber\\&\;\;\;\;\;\;\;\;+2(R-2)\langle \varphi^{(1)}(\vec{x})\varphi^{(1)}(\vec{y})\varphi^{(2)}(\vec{x})\varphi^{(3)}(\vec{y})\rangle_R\bigg)\nonumber\\
    &\qquad\qquad\qquad\qquad\qquad\qquad\qquad+\mathcal{O}((R-1)^2),
    \label{EqCorrelatorSimplified1}
\end{align}
where we have again used Eq.~\eqref{EqAlpha} for $\alpha(R)$.
Therefore, the connected correlation function
$$\langle O_{R}({\vec{x}})O_{R}({\vec{y}})\rangle_c=\langle O_{R}({\vec{x}})O_{R}({\vec{y}})\rangle-\langle O_{R}({\vec{x}})\rangle^2$$
is given by
\begin{align}
    &\langle O_{R}({\vec{x}})O_{R}({\vec{y}})\rangle_c=\nonumber\\
    &2(R-1)\bigg(\langle \varphi^{(1)}({\vec{x}})\varphi^{(1)}({\vec{y}})\varphi^{(2)}({\vec{x}})\varphi^{(2)}({\vec{y}})\rangle_{R=1}\nonumber\\
    &\;\;\;\;\;\;\;\;\;\;\;\;\;\;\;\;\;\;\;+\langle\varphi^{(1)}({\vec{x}})\varphi^{(2)}({\vec{x}})\varphi^{(3)}({\vec{y}})\varphi^{(4)}({\vec{y}})\rangle_{R=1}\nonumber\\&\;\;\;\;\;\;\;\;\;\;\;\;\;\;\;\;\;\;\;-2\langle \varphi^{(1)}({\vec{x}})\varphi^{(1)}({\vec{y}})\varphi^{(2)}({\vec{x}})\varphi^{(3)}({\vec{y}})\rangle_{R=1}\bigg)\nonumber\\& \;\;\;\;\;\;\;\;\;\;\;\;\;\;\;\;\;\;\;\;\;\;\;\;\;\;\;\;\;\;\;\;\;\;\;\;\;\;+\mathcal{O}((R-1)^2).\label{EqSimplifiedOOCorrelationFunction}
\end{align}
The correlation functions 
{in}
the above equation are calculated with the lattice replica theory in Eq.~\eqref{EqPerturbedLatticeReplicaTheory} in the replica $R\rightarrow1$ limit. 
Since the lattice replica theory in Eq.~\eqref{EqPerturbedLatticeReplicaTheory} in the replica $R\rightarrow1$ limit governs the properties of the {monitored system,}
the correlation functions in the above equation can be written 
{in terms of the}
measurement-averaged moments of correlation functions 
of 
the measurement operator $\varphi(\vec{x})$
\begin{align}
    &\langle O_{R}({\vec{x}})O_{R}({\vec{y}})\rangle_c=\nonumber\\&\;\;\;\;\;=
    2(R-1)\overline{\big(\langle \varphi(\vec{x})\varphi(\vec{y})\rangle_{\vec{m}}-\langle \varphi(\vec{x})\rangle_{\vec{m}} \langle\varphi(\vec{y})\rangle_{\vec{m}}\big)^2}\nonumber\\&\qquad\qquad\qquad
   \qquad\qquad\qquad\qquad + \mathcal{O}((R-1)^2)\label{EqFinalOOCorrelationFunction},
\end{align}
where the correlation function $\langle \cdots \rangle_{\vec{m}}$ is calculated in a given measurement trajectory $\vec{m}=\{m({\vec{x})}\}$ and the overbar `$\overline{(\cdots)}$' denotes the average over the measurement outcomes.
Then,
\begin{align}
    &\frac{\epsilon^{-2\mathcal{X}(R)}\langle O_{R}({\vec{x}})O_{R}({\vec{y}})\rangle_c}{R-1}=\nonumber\\
    & =2\epsilon^{-2\mathcal{X}(R)}\overline{\big(\langle \varphi(\vec{x})\varphi(\vec{y})\rangle_{\vec{m}}-\langle \varphi(\vec{x})\rangle_{\vec{m}} \langle\varphi(\vec{y})\rangle_{\vec{m}}\big)^2}\nonumber\\&\qquad\qquad\qquad\qquad\qquad
    + \epsilon^{-2\mathcal{X}(R)} \mathcal{O}((R-1))\label{EqFinalOOCorrelationFunctionModified},
\end{align}
and
assuming the commutativity of the replica and the scaling limits~\footnote{This is the first assumption in the list at the
end of Sec.~\ref{SecIntro}.}, we obtain
\begin{align}
    &\lim_{R\rightarrow1}\bigg[\lim_{\substack{\epsilon,\delta \Delta \rightarrow0\\(\delta \Delta)\epsilon^{\mathcal{X}(R)-2}=g}}\frac{\epsilon^{-2\mathcal{X}(R)}\langle O_{R}({\vec{x}})O_{R}({\vec{y}})\rangle_c}{2(R-1)}\bigg]=\nonumber\\
    &\lim_{\substack{\epsilon,\delta \Delta \rightarrow0\\(\delta \Delta)\epsilon^{\mathcal{X}(R=1)-2}=g}}\epsilon^{-2\mathcal{X}(1)}\overline{\big(\langle \varphi(\vec{x})\varphi(\vec{y})\rangle_{\vec{m}}-\langle \varphi(\vec{x})\rangle_{\vec{m}} \langle\varphi(\vec{y})\rangle_{\vec{m}}\big)^2}.\label{EqIntermediateStepCeffThm}
\end{align}
Then, using Eq.~\eqref{EqLatticeToContinuumCorrelationFunction} and
{Eq.~\eqref{EqIntermediateStepCeffThm}}, we obtain
that
\begin{align}
    &\lim_{R\rightarrow1}\frac{(A_0(R))^2\langle \tilde{O}_{R}(r)\tilde{O}_{R}(0) \rangle_c}{2(R-1)}=\nonumber\\&\lim_{\substack{\epsilon,\delta \Delta \rightarrow0\\(\delta \Delta)\epsilon^{\mathcal{X}(1)-2}=g}}\epsilon^{-2\mathcal{X}(R=1)} \overline{\big(\langle \varphi(\vec{x})\varphi(\vec{y})\rangle_{\vec{m}}-\langle \varphi(\vec{x})\rangle_{\vec{m}} \langle\varphi(\vec{y})\rangle_{\vec{m}}\big)^2}.\label{EqFinalCorrelatorExpressionInTermsOfMeasurementAvgSquareApp}
\end{align}
Note that {we only used} replica permutation symmetry and analyticity in the number of replicas in the derivation of the above equation. 
In particular,
following the exact same steps, for the $(1+1)D$ defect replica field theory with a one-dimensional defect in Eq.~\eqref{EqPerturbedDefectFieldTheory}, one can also obtain the following relation for the correlation function appearing inside square brackets on the RHS of Eq.~\eqref{EqIntermediateStepGeffTheorem}:
\begin{align}
    &\lim_{R\to1}\frac{(A_0(R))^2\langle \tilde{O}_{R}({x}, \tau=0)\tilde{O}_{R}({0}, \tau=0)\rangle_c}{R-1}=\nonumber\\
    &\lim_{\substack{\epsilon,\delta \Delta \rightarrow0\\(\delta \Delta)\epsilon^{\mathcal{X}(1)-2}=g}}\epsilon^{-2\mathcal{X}(R=1)} \overline{\big(\langle \hat{\varphi}({x})\hat{\varphi}({y})\rangle_{\vec{m}}-\langle \hat{\varphi}({x})\rangle_{\vec{m}} \langle\hat{\varphi}({y})\rangle_{\vec{m}}\big)^2},\label{EqFinalCorrelatorExpressionInTermsOfMeasurementAvgSquare1dDefectApp}
\end{align}
where the average on the RHS is performed over quantum measurement outcomes with
{Born-rule probabilities.}
Analogously, for the $(2+1)$ defect replica field theory with a two-dimensional defect in Eq.~\eqref{EqPerturbed2DDefectFieldTheory}, the expression on the RHS of Eq.~\eqref{EqBAnomalySumRuleAppliedToReplicaFieldTheorySimplified} {is given by}
\begin{align}
    &\lim_{R\rightarrow1}\frac{(A_0(R))^2\langle \tilde{O}_{R}(r,{\tau=0})\tilde{O}_{R}(0,{\tau=0}) \rangle_c}{R-1}=\nonumber\\&\lim_{\substack{\epsilon,\delta \Delta \rightarrow0\\(\delta \Delta)\epsilon^{\mathcal{X}(1)-2}=g}}\epsilon^{-2\mathcal{X}(R=1)} \overline{\big(\langle \hat{\varphi}(\vec{x})\hat{\varphi}(\vec{y})\rangle_{\vec{m}}-\langle \hat{\varphi}(\vec{x})\rangle_{\vec{m}} \langle\hat{\varphi}(\vec{y})\rangle_{\vec{m}}\big)^2}.\label{EqFinalCorrelatorExpressionInTermsOfMeasurementAvgSquare2dDefectApp}
\end{align}

\section{The \texorpdfstring{$b$}{Lg}-anomaly sum rule\label{AppBAnomalySumRule}}
The change in the $b$-anomaly from UV to IR for a $2D$ defect in a $(2+1)D$ CFT satisfies the following sum-rule due to 
Jensen and O'Bannon~\cite{OBannonJensen}
\begin{equation}
    b_{\mathrm{IR}} - b_{\mathrm{UV}} = -6\pi^2  \int_0^{\infty} dr\, r^3\, \langle{\mathcal{T}(r)\, \mathcal{T}(0)}\rangle,\label{EqBSumRuleFirstStep}
\end{equation}
where $b_{\mathrm{UV}}$ and $b_{IR}$ are the UV and IR values for the $b$-anomaly and 
\begin{equation}
    \langle{\mathcal{T}(r)\, \mathcal{T}(0)}\rangle = -\frac{\delta W}{\delta\tau(r)\,\delta\tau(0)}\Big|_{\tau=0},\label{EqTauTauCorrelator}
    \qquad 
\end{equation}
where
\begin{align}
    &W = -\ln Z[\{\lambda, \tau(\vec{x})\}],\\
    &Z[\lambda, \tau(\vec{x})\}] = \int D\phi\; e^{-S_* - \lambda \int d^2\vec{x}\, e^{-(2-X)\tau(\vec{x})}\, \mathcal{O}(\vec{x},\tau=0)},\label{EqBtheoremSumRuleFinal}
\end{align}
{and}
$X$ is the scaling dimension of the perturbing operator $\mathcal{O}$ 
{at}
the UV defect CFT with 
action $S_*$.  Without additive operator renormalizations, 
{by taking two derivatives of $W$ with respect to $\tau(x)$, 
{one}
obtains}
that
\begin{align}
   \langle{\mathcal{T}(r)\, \mathcal{T}(0)}\rangle
    &= \lambda^2(2-X)^2\,\langle{\mathcal{O}(r,{\tau=0})\,\mathcal{O}(0,{\tau=0})}\rangle_c,
\end{align}
where the \textit{connected} correlator on the RHS is calculated with the following action (in Euclidean flat space)
\begin{equation}
    S=S_*+\lambda \int d^2\vec{x}\;\mathcal{O}(\vec{x}
    ,\tau=0).
\end{equation}
Then the Jensen and O'Bannon sum-rule of Eq.~\eqref{EqBSumRuleFirstStep} can be written as
\begin{equation}
    b_{\mathrm{IR}} - b_{\mathrm{UV}} = -6\pi^2\lambda^2(2-X)^2  \int_0^{\infty} dr\, r^3\, \langle{\mathcal{O}(r,{\tau=0})\,\mathcal{O}(0,{\tau=0})}\rangle_c.
\end{equation}
{The above}
sum-rule applied to the renormalized defect replica field theory in Eq.~\eqref{EqPerturbed2DDefectFieldTheory} {then} yields Eq.~\eqref{EqOJSumRule}.


\bibliography{ref.bib}

\begin{thebibliography}{140}%
\makeatletter
\providecommand \@ifxundefined [1]{%
 \@ifx{#1\undefined}
}%
\providecommand \@ifnum [1]{%
 \ifnum #1\expandafter \@firstoftwo
 \else \expandafter \@secondoftwo
 \fi
}%
\providecommand \@ifx [1]{%
 \ifx #1\expandafter \@firstoftwo
 \else \expandafter \@secondoftwo
 \fi
}%
\providecommand \natexlab [1]{#1}%
\providecommand \enquote  [1]{``#1''}%
\providecommand \bibnamefont  [1]{#1}%
\providecommand \bibfnamefont [1]{#1}%
\providecommand \citenamefont [1]{#1}%
\providecommand \href@noop [0]{\@secondoftwo}%
\providecommand \href [0]{\begingroup \@sanitize@url \@href}%
\providecommand \@href[1]{\@@startlink{#1}\@@href}%
\providecommand \@@href[1]{\endgroup#1\@@endlink}%
\providecommand \@sanitize@url [0]{\catcode `\\12\catcode `\$12\catcode `\&12\catcode `\#12\catcode `\^12\catcode `\_12\catcode `\%12\relax}%
\providecommand \@@startlink[1]{}%
\providecommand \@@endlink[0]{}%
\providecommand \url  [0]{\begingroup\@sanitize@url \@url }%
\providecommand \@url [1]{\endgroup\@href {#1}{\urlprefix }}%
\providecommand \urlprefix  [0]{URL }%
\providecommand \Eprint [0]{\href }%
\providecommand \doibase [0]{http://dx.doi.org/}%
\providecommand \selectlanguage [0]{\@gobble}%
\providecommand \bibinfo  [0]{\@secondoftwo}%
\providecommand \bibfield  [0]{\@secondoftwo}%
\providecommand \translation [1]{[#1]}%
\providecommand \BibitemOpen [0]{}%
\providecommand \bibitemStop [0]{}%
\providecommand \bibitemNoStop [0]{.\EOS\space}%
\providecommand \EOS [0]{\spacefactor3000\relax}%
\providecommand \BibitemShut  [1]{\csname bibitem#1\endcsname}%
\let\auto@bib@innerbib\@empty
\bibitem [{\citenamefont {{Zamolodchikov}}(1986)}]{Zamolodchikovctheorem}%
  \BibitemOpen
  \bibfield  {author} {\bibinfo {author} {\bibfnamefont {A.~B.}\ \bibnamefont {{Zamolodchikov}}},\ }\bibfield  {title} {\enquote {\bibinfo {title} {{``Irreversibility'' of the flux of the renormalization group in a 2D field theory}},}\ }\href@noop {} {\bibfield  {journal} {\bibinfo  {journal} {Soviet Journal of Experimental and Theoretical Physics Letters}\ }\textbf {\bibinfo {volume} {43}},\ \bibinfo {pages} {730} (\bibinfo {year} {1986})}\BibitemShut {NoStop}%
\bibitem [{\citenamefont {Klebanov}\ \emph {et~al.}(2011)\citenamefont {Klebanov}, \citenamefont {Pufu},\ and\ \citenamefont {Safdi}}]{Klebanov2011}%
  \BibitemOpen
  \bibfield  {author} {\bibinfo {author} {\bibfnamefont {Igor~R.}\ \bibnamefont {Klebanov}}, \bibinfo {author} {\bibfnamefont {Silviu~S.}\ \bibnamefont {Pufu}}, \ and\ \bibinfo {author} {\bibfnamefont {Benjamin~R.}\ \bibnamefont {Safdi}},\ }\bibfield  {title} {\enquote {\bibinfo {title} {F-theorem without supersymmetry},}\ }\href {\doibase 10.1007/JHEP10(2011)038} {\bibfield  {journal} {\bibinfo  {journal} {Journal of High Energy Physics}\ }\textbf {\bibinfo {volume} {2011}},\ \bibinfo {pages} {38} (\bibinfo {year} {2011})}\BibitemShut {NoStop}%
\bibitem [{\citenamefont {Jafferis}\ \emph {et~al.}(2011)\citenamefont {Jafferis}, \citenamefont {Klebanov}, \citenamefont {Pufu},\ and\ \citenamefont {Safdi}}]{Jafferis2011}%
  \BibitemOpen
  \bibfield  {author} {\bibinfo {author} {\bibfnamefont {Daniel~L.}\ \bibnamefont {Jafferis}}, \bibinfo {author} {\bibfnamefont {Igor~R.}\ \bibnamefont {Klebanov}}, \bibinfo {author} {\bibfnamefont {Silviu~S.}\ \bibnamefont {Pufu}}, \ and\ \bibinfo {author} {\bibfnamefont {Benjamin~R.}\ \bibnamefont {Safdi}},\ }\bibfield  {title} {\enquote {\bibinfo {title} {Towards the f-theorem: $\mathcal{N}=2$ field theories on the three-sphere},}\ }\href {\doibase 10.1007/JHEP06(2011)102} {\bibfield  {journal} {\bibinfo  {journal} {Journal of High Energy Physics}\ }\textbf {\bibinfo {volume} {2011}},\ \bibinfo {pages} {102} (\bibinfo {year} {2011})}\BibitemShut {NoStop}%
\bibitem [{\citenamefont {Casini}\ and\ \citenamefont {Huerta}(2012)}]{CasiniHuerta21D}%
  \BibitemOpen
  \bibfield  {author} {\bibinfo {author} {\bibfnamefont {H.}~\bibnamefont {Casini}}\ and\ \bibinfo {author} {\bibfnamefont {M.}~\bibnamefont {Huerta}},\ }\bibfield  {title} {\enquote {\bibinfo {title} {Renormalization group running of the entanglement entropy of a circle},}\ }\href {\doibase 10.1103/PhysRevD.85.125016} {\bibfield  {journal} {\bibinfo  {journal} {Phys. Rev. D}\ }\textbf {\bibinfo {volume} {85}},\ \bibinfo {pages} {125016} (\bibinfo {year} {2012})}\BibitemShut {NoStop}%
\bibitem [{\citenamefont {Cardy}(1988{\natexlab{a}})}]{CARDY1988749}%
  \BibitemOpen
  \bibfield  {author} {\bibinfo {author} {\bibfnamefont {John~L.}\ \bibnamefont {Cardy}},\ }\bibfield  {title} {\enquote {\bibinfo {title} {Is there a c-theorem in four dimensions?}}\ }\href {\doibase https://doi.org/10.1016/0370-2693(88)90054-8} {\bibfield  {journal} {\bibinfo  {journal} {Physics Letters B}\ }\textbf {\bibinfo {volume} {215}},\ \bibinfo {pages} {749--752} (\bibinfo {year} {1988}{\natexlab{a}})}\BibitemShut {NoStop}%
\bibitem [{\citenamefont {Komargodski}\ and\ \citenamefont {Schwimmer}(2011)}]{KomargodskiSchwimmer}%
  \BibitemOpen
  \bibfield  {author} {\bibinfo {author} {\bibfnamefont {Zohar}\ \bibnamefont {Komargodski}}\ and\ \bibinfo {author} {\bibfnamefont {Adam}\ \bibnamefont {Schwimmer}},\ }\bibfield  {title} {\enquote {\bibinfo {title} {On renormalization group flows in four dimensions},}\ }\href {\doibase 10.1007/JHEP12(2011)099} {\bibfield  {journal} {\bibinfo  {journal} {Journal of High Energy Physics}\ }\textbf {\bibinfo {volume} {2011}},\ \bibinfo {pages} {99} (\bibinfo {year} {2011})}\BibitemShut {NoStop}%
\bibitem [{\citenamefont {Affleck}\ and\ \citenamefont {Ludwig}(1991)}]{AffleckLudwig1991PRL}%
  \BibitemOpen
  \bibfield  {author} {\bibinfo {author} {\bibfnamefont {Ian}\ \bibnamefont {Affleck}}\ and\ \bibinfo {author} {\bibfnamefont {Andreas W.~W.}\ \bibnamefont {Ludwig}},\ }\bibfield  {title} {\enquote {\bibinfo {title} {Universal noninteger ``ground-state degeneracy'' in critical quantum systems},}\ }\href {\doibase 10.1103/PhysRevLett.67.161} {\bibfield  {journal} {\bibinfo  {journal} {Phys. Rev. Lett.}\ }\textbf {\bibinfo {volume} {67}},\ \bibinfo {pages} {161--164} (\bibinfo {year} {1991})}\BibitemShut {NoStop}%
\bibitem [{\citenamefont {Friedan}\ and\ \citenamefont {Konechny}(2004)}]{FriedanKonechny}%
  \BibitemOpen
  \bibfield  {author} {\bibinfo {author} {\bibfnamefont {Daniel}\ \bibnamefont {Friedan}}\ and\ \bibinfo {author} {\bibfnamefont {Anatoly}\ \bibnamefont {Konechny}},\ }\bibfield  {title} {\enquote {\bibinfo {title} {Boundary entropy of one-dimensional quantum systems at low temperature},}\ }\href {\doibase 10.1103/PhysRevLett.93.030402} {\bibfield  {journal} {\bibinfo  {journal} {Phys. Rev. Lett.}\ }\textbf {\bibinfo {volume} {93}},\ \bibinfo {pages} {030402} (\bibinfo {year} {2004})}\BibitemShut {NoStop}%
\bibitem [{Note1()}]{Note1}%
  \BibitemOpen
  \bibinfo {note} {{Also see Ref.~\cite {ChenGrover2026} for a recent theorem for non-equilibrium systems.}}\BibitemShut {Stop}%
\bibitem [{\citenamefont {Li}\ \emph {et~al.}(2018)\citenamefont {Li}, \citenamefont {Chen},\ and\ \citenamefont {Fisher}}]{PhysRevB.98.205136}%
  \BibitemOpen
  \bibfield  {author} {\bibinfo {author} {\bibfnamefont {Yaodong}\ \bibnamefont {Li}}, \bibinfo {author} {\bibfnamefont {Xiao}\ \bibnamefont {Chen}}, \ and\ \bibinfo {author} {\bibfnamefont {Matthew P.~A.}\ \bibnamefont {Fisher}},\ }\bibfield  {title} {\enquote {\bibinfo {title} {Quantum zeno effect and the many-body entanglement transition},}\ }\href {\doibase 10.1103/PhysRevB.98.205136} {\bibfield  {journal} {\bibinfo  {journal} {Phys. Rev. B}\ }\textbf {\bibinfo {volume} {98}},\ \bibinfo {pages} {205136} (\bibinfo {year} {2018})}\BibitemShut {NoStop}%
\bibitem [{\citenamefont {Li}\ \emph {et~al.}(2019)\citenamefont {Li}, \citenamefont {Chen},\ and\ \citenamefont {Fisher}}]{PhysRevB.100.134306}%
  \BibitemOpen
  \bibfield  {author} {\bibinfo {author} {\bibfnamefont {Yaodong}\ \bibnamefont {Li}}, \bibinfo {author} {\bibfnamefont {Xiao}\ \bibnamefont {Chen}}, \ and\ \bibinfo {author} {\bibfnamefont {Matthew P.~A.}\ \bibnamefont {Fisher}},\ }\bibfield  {title} {\enquote {\bibinfo {title} {Measurement-driven entanglement transition in hybrid quantum circuits},}\ }\href {\doibase 10.1103/PhysRevB.100.134306} {\bibfield  {journal} {\bibinfo  {journal} {Phys. Rev. B}\ }\textbf {\bibinfo {volume} {100}},\ \bibinfo {pages} {134306} (\bibinfo {year} {2019})}\BibitemShut {NoStop}%
\bibitem [{\citenamefont {Skinner}\ \emph {et~al.}(2019)\citenamefont {Skinner}, \citenamefont {Ruhman},\ and\ \citenamefont {Nahum}}]{skinner2019measurement}%
  \BibitemOpen
  \bibfield  {author} {\bibinfo {author} {\bibfnamefont {Brian}\ \bibnamefont {Skinner}}, \bibinfo {author} {\bibfnamefont {Jonathan}\ \bibnamefont {Ruhman}}, \ and\ \bibinfo {author} {\bibfnamefont {Adam}\ \bibnamefont {Nahum}},\ }\bibfield  {title} {\enquote {\bibinfo {title} {Measurement-induced phase transitions in the dynamics of entanglement},}\ }\href@noop {} {\bibfield  {journal} {\bibinfo  {journal} {Physical Review X}\ }\textbf {\bibinfo {volume} {9}},\ \bibinfo {pages} {031009} (\bibinfo {year} {2019})}\BibitemShut {NoStop}%
\bibitem [{\citenamefont {Chan}\ \emph {et~al.}(2019)\citenamefont {Chan}, \citenamefont {Nandkishore}, \citenamefont {Pretko},\ and\ \citenamefont {Smith}}]{chan2019unitary}%
  \BibitemOpen
  \bibfield  {author} {\bibinfo {author} {\bibfnamefont {Amos}\ \bibnamefont {Chan}}, \bibinfo {author} {\bibfnamefont {Rahul~M}\ \bibnamefont {Nandkishore}}, \bibinfo {author} {\bibfnamefont {Michael}\ \bibnamefont {Pretko}}, \ and\ \bibinfo {author} {\bibfnamefont {Graeme}\ \bibnamefont {Smith}},\ }\bibfield  {title} {\enquote {\bibinfo {title} {Unitary-projective entanglement dynamics},}\ }\href@noop {} {\bibfield  {journal} {\bibinfo  {journal} {Physical Review B}\ }\textbf {\bibinfo {volume} {99}},\ \bibinfo {pages} {224307} (\bibinfo {year} {2019})}\BibitemShut {NoStop}%
\bibitem [{\citenamefont {Potter}\ and\ \citenamefont {Vasseur}(2022)}]{potter2022entanglement}%
  \BibitemOpen
  \bibfield  {author} {\bibinfo {author} {\bibfnamefont {Andrew~C}\ \bibnamefont {Potter}}\ and\ \bibinfo {author} {\bibfnamefont {Romain}\ \bibnamefont {Vasseur}},\ }\bibfield  {title} {\enquote {\bibinfo {title} {Entanglement dynamics in hybrid quantum circuits},}\ }in\ \href@noop {} {\emph {\bibinfo {booktitle} {Entanglement in Spin Chains: From Theory to Quantum Technology Applications}}}\ (\bibinfo  {publisher} {Springer},\ \bibinfo {year} {2022})\ pp.\ \bibinfo {pages} {211--249}\BibitemShut {NoStop}%
\bibitem [{\citenamefont {Fisher}\ \emph {et~al.}(2023)\citenamefont {Fisher}, \citenamefont {Khemani}, \citenamefont {Nahum},\ and\ \citenamefont {Vijay}}]{fisher2023random}%
  \BibitemOpen
  \bibfield  {author} {\bibinfo {author} {\bibfnamefont {Matthew P~A}\ \bibnamefont {Fisher}}, \bibinfo {author} {\bibfnamefont {Vedika}\ \bibnamefont {Khemani}}, \bibinfo {author} {\bibfnamefont {Adam}\ \bibnamefont {Nahum}}, \ and\ \bibinfo {author} {\bibfnamefont {Sagar}\ \bibnamefont {Vijay}},\ }\bibfield  {title} {\enquote {\bibinfo {title} {Random quantum circuits},}\ }\href@noop {} {\bibfield  {journal} {\bibinfo  {journal} {Annual Review of Condensed Matter Physics}\ }\textbf {\bibinfo {volume} {14}},\ \bibinfo {pages} {335--379} (\bibinfo {year} {2023})}\BibitemShut {NoStop}%
\bibitem [{\citenamefont {Choi}\ \emph {et~al.}(2020)\citenamefont {Choi}, \citenamefont {Bao}, \citenamefont {Qi},\ and\ \citenamefont {Altman}}]{choi2020quantum}%
  \BibitemOpen
  \bibfield  {author} {\bibinfo {author} {\bibfnamefont {Soonwon}\ \bibnamefont {Choi}}, \bibinfo {author} {\bibfnamefont {Yimu}\ \bibnamefont {Bao}}, \bibinfo {author} {\bibfnamefont {Xiao-Liang}\ \bibnamefont {Qi}}, \ and\ \bibinfo {author} {\bibfnamefont {Ehud}\ \bibnamefont {Altman}},\ }\bibfield  {title} {\enquote {\bibinfo {title} {Quantum error correction in scrambling dynamics and measurement-induced phase transition},}\ }\href@noop {} {\bibfield  {journal} {\bibinfo  {journal} {Physical Review Letters}\ }\textbf {\bibinfo {volume} {125}},\ \bibinfo {pages} {030505} (\bibinfo {year} {2020})}\BibitemShut {NoStop}%
\bibitem [{\citenamefont {Gullans}\ and\ \citenamefont {Huse}(2020)}]{PhysRevX.10.041020}%
  \BibitemOpen
  \bibfield  {author} {\bibinfo {author} {\bibfnamefont {Michael~J.}\ \bibnamefont {Gullans}}\ and\ \bibinfo {author} {\bibfnamefont {David~A.}\ \bibnamefont {Huse}},\ }\bibfield  {title} {\enquote {\bibinfo {title} {Dynamical purification phase transition induced by quantum measurements},}\ }\href {\doibase 10.1103/PhysRevX.10.041020} {\bibfield  {journal} {\bibinfo  {journal} {Phys. Rev. X}\ }\textbf {\bibinfo {volume} {10}},\ \bibinfo {pages} {041020} (\bibinfo {year} {2020})}\BibitemShut {NoStop}%
\bibitem [{\citenamefont {Bao}\ \emph {et~al.}(2020)\citenamefont {Bao}, \citenamefont {Choi},\ and\ \citenamefont {Altman}}]{BaoChoiAltman2019}%
  \BibitemOpen
  \bibfield  {author} {\bibinfo {author} {\bibfnamefont {Yimu}\ \bibnamefont {Bao}}, \bibinfo {author} {\bibfnamefont {Soonwon}\ \bibnamefont {Choi}}, \ and\ \bibinfo {author} {\bibfnamefont {Ehud}\ \bibnamefont {Altman}},\ }\bibfield  {title} {\enquote {\bibinfo {title} {Theory of the phase transition in random unitary circuits with measurements},}\ }\href {\doibase 10.1103/PhysRevB.101.104301} {\bibfield  {journal} {\bibinfo  {journal} {Phys. Rev. B}\ }\textbf {\bibinfo {volume} {101}},\ \bibinfo {pages} {104301} (\bibinfo {year} {2020})}\BibitemShut {NoStop}%
\bibitem [{\citenamefont {Jian}\ \emph {et~al.}(2020)\citenamefont {Jian}, \citenamefont {You}, \citenamefont {Vasseur},\ and\ \citenamefont {Ludwig}}]{JianYouVasseurLudwig2019}%
  \BibitemOpen
  \bibfield  {author} {\bibinfo {author} {\bibfnamefont {Chao-Ming}\ \bibnamefont {Jian}}, \bibinfo {author} {\bibfnamefont {Yi-Zhuang}\ \bibnamefont {You}}, \bibinfo {author} {\bibfnamefont {Romain}\ \bibnamefont {Vasseur}}, \ and\ \bibinfo {author} {\bibfnamefont {Andreas W.~W.}\ \bibnamefont {Ludwig}},\ }\bibfield  {title} {\enquote {\bibinfo {title} {{Measurement-induced criticality in random quantum circuits}},}\ }\href {\doibase 10.1103/PhysRevB.101.104302} {\bibfield  {journal} {\bibinfo  {journal} {Phys. Rev. B}\ }\textbf {\bibinfo {volume} {101}},\ \bibinfo {pages} {104302} (\bibinfo {year} {2020})},\ \Eprint {http://arxiv.org/abs/1908.08051} {arXiv:1908.08051 [cond-mat.stat-mech]} \BibitemShut {NoStop}%
\bibitem [{\citenamefont {Zabalo}\ \emph {et~al.}(2020)\citenamefont {Zabalo}, \citenamefont {Gullans}, \citenamefont {Wilson}, \citenamefont {Gopalakrishnan}, \citenamefont {Huse},\ and\ \citenamefont {Pixley}}]{ZabaloGullansPixleyEtAlPRB2020}%
  \BibitemOpen
  \bibfield  {author} {\bibinfo {author} {\bibfnamefont {Aidan}\ \bibnamefont {Zabalo}}, \bibinfo {author} {\bibfnamefont {Michael~J.}\ \bibnamefont {Gullans}}, \bibinfo {author} {\bibfnamefont {Justin~H.}\ \bibnamefont {Wilson}}, \bibinfo {author} {\bibfnamefont {Sarang}\ \bibnamefont {Gopalakrishnan}}, \bibinfo {author} {\bibfnamefont {David~A.}\ \bibnamefont {Huse}}, \ and\ \bibinfo {author} {\bibfnamefont {J.~H.}\ \bibnamefont {Pixley}},\ }\bibfield  {title} {\enquote {\bibinfo {title} {Critical properties of the measurement-induced transition in random quantum circuits},}\ }\href {\doibase 10.1103/PhysRevB.101.060301} {\bibfield  {journal} {\bibinfo  {journal} {Phys. Rev. B}\ }\textbf {\bibinfo {volume} {101}},\ \bibinfo {pages} {060301} (\bibinfo {year} {2020})}\BibitemShut {NoStop}%
\bibitem [{\citenamefont {Nahum}\ and\ \citenamefont {Skinner}(2020)}]{NahumSkinnerDiffusionAnnihilationPRR2020}%
  \BibitemOpen
  \bibfield  {author} {\bibinfo {author} {\bibfnamefont {Adam}\ \bibnamefont {Nahum}}\ and\ \bibinfo {author} {\bibfnamefont {Brian}\ \bibnamefont {Skinner}},\ }\bibfield  {title} {\enquote {\bibinfo {title} {Entanglement and dynamics of diffusion-annihilation processes with majorana defects},}\ }\href {\doibase 10.1103/PhysRevResearch.2.023288} {\bibfield  {journal} {\bibinfo  {journal} {Phys. Rev. Res.}\ }\textbf {\bibinfo {volume} {2}},\ \bibinfo {pages} {023288} (\bibinfo {year} {2020})}\BibitemShut {NoStop}%
\bibitem [{\citenamefont {Li}\ \emph {et~al.}(2021)\citenamefont {Li}, \citenamefont {Chen}, \citenamefont {Ludwig},\ and\ \citenamefont {Fisher}}]{LiChenLudwigFisher}%
  \BibitemOpen
  \bibfield  {author} {\bibinfo {author} {\bibfnamefont {Yaodong}\ \bibnamefont {Li}}, \bibinfo {author} {\bibfnamefont {Xiao}\ \bibnamefont {Chen}}, \bibinfo {author} {\bibfnamefont {Andreas W.~W.}\ \bibnamefont {Ludwig}}, \ and\ \bibinfo {author} {\bibfnamefont {Matthew P.~A.}\ \bibnamefont {Fisher}},\ }\bibfield  {title} {\enquote {\bibinfo {title} {Conformal invariance and quantum nonlocality in critical hybrid circuits},}\ }\href {\doibase 10.1103/PhysRevB.104.104305} {\bibfield  {journal} {\bibinfo  {journal} {Phys. Rev. B}\ }\textbf {\bibinfo {volume} {104}},\ \bibinfo {pages} {104305} (\bibinfo {year} {2021})}\BibitemShut {NoStop}%
\bibitem [{\citenamefont {Li}\ \emph {et~al.}(2024)\citenamefont {Li}, \citenamefont {Vasseur}, \citenamefont {Fisher},\ and\ \citenamefont {Ludwig}}]{LiVasseurFisherLudwig}%
  \BibitemOpen
  \bibfield  {author} {\bibinfo {author} {\bibfnamefont {Yaodong}\ \bibnamefont {Li}}, \bibinfo {author} {\bibfnamefont {Romain}\ \bibnamefont {Vasseur}}, \bibinfo {author} {\bibfnamefont {Matthew P.~A.}\ \bibnamefont {Fisher}}, \ and\ \bibinfo {author} {\bibfnamefont {Andreas W.~W.}\ \bibnamefont {Ludwig}},\ }\bibfield  {title} {\enquote {\bibinfo {title} {Statistical mechanics model for clifford random tensor networks and monitored quantum circuits},}\ }\href {\doibase 10.1103/PhysRevB.109.174307} {\bibfield  {journal} {\bibinfo  {journal} {Phys. Rev. B}\ }\textbf {\bibinfo {volume} {109}},\ \bibinfo {pages} {174307} (\bibinfo {year} {2024})}\BibitemShut {NoStop}%
\bibitem [{\citenamefont {Vasseur}\ \emph {et~al.}(2019)\citenamefont {Vasseur}, \citenamefont {Potter}, \citenamefont {You},\ and\ \citenamefont {Ludwig}}]{VasseurPotterYouLudwig}%
  \BibitemOpen
  \bibfield  {author} {\bibinfo {author} {\bibfnamefont {Romain}\ \bibnamefont {Vasseur}}, \bibinfo {author} {\bibfnamefont {Andrew~C.}\ \bibnamefont {Potter}}, \bibinfo {author} {\bibfnamefont {Yi-Zhuang}\ \bibnamefont {You}}, \ and\ \bibinfo {author} {\bibfnamefont {Andreas W.~W.}\ \bibnamefont {Ludwig}},\ }\bibfield  {title} {\enquote {\bibinfo {title} {Entanglement transitions from holographic random tensor networks},}\ }\href {\doibase 10.1103/PhysRevB.100.134203} {\bibfield  {journal} {\bibinfo  {journal} {Phys. Rev. B}\ }\textbf {\bibinfo {volume} {100}},\ \bibinfo {pages} {134203} (\bibinfo {year} {2019})}\BibitemShut {NoStop}%
\bibitem [{\citenamefont {Cao}\ \emph {et~al.}(2019)\citenamefont {Cao}, \citenamefont {Tilloy},\ and\ \citenamefont {De~Luca}}]{cao2019entanglement}%
  \BibitemOpen
  \bibfield  {author} {\bibinfo {author} {\bibfnamefont {Xiangyu}\ \bibnamefont {Cao}}, \bibinfo {author} {\bibfnamefont {Antoine}\ \bibnamefont {Tilloy}}, \ and\ \bibinfo {author} {\bibfnamefont {Andrea}\ \bibnamefont {De~Luca}},\ }\bibfield  {title} {\enquote {\bibinfo {title} {Entanglement in a fermion chain under continuous monitoring},}\ }\href@noop {} {\bibfield  {journal} {\bibinfo  {journal} {SciPost Physics}\ }\textbf {\bibinfo {volume} {7}},\ \bibinfo {pages} {024} (\bibinfo {year} {2019})}\BibitemShut {NoStop}%
\bibitem [{\citenamefont {Jian}\ \emph {et~al.}(2022)\citenamefont {Jian}, \citenamefont {Bauer}, \citenamefont {Keselman},\ and\ \citenamefont {Ludwig}}]{jian2022criticalityentanglementnonunitaryquantum}%
  \BibitemOpen
  \bibfield  {author} {\bibinfo {author} {\bibfnamefont {Chao-Ming}\ \bibnamefont {Jian}}, \bibinfo {author} {\bibfnamefont {Bela}\ \bibnamefont {Bauer}}, \bibinfo {author} {\bibfnamefont {Anna}\ \bibnamefont {Keselman}}, \ and\ \bibinfo {author} {\bibfnamefont {Andreas W.~W.}\ \bibnamefont {Ludwig}},\ }\href {https://arxiv.org/abs/2012.04666} {\enquote {\bibinfo {title} {Criticality and entanglement in non-unitary quantum circuits and tensor networks of non-interacting fermions},}\ } (\bibinfo {year} {2022}),\ \Eprint {http://arxiv.org/abs/2012.04666} {arXiv:2012.04666 [cond-mat.stat-mech]} \BibitemShut {NoStop}%
\bibitem [{\citenamefont {Zabalo}\ \emph {et~al.}(2022)\citenamefont {Zabalo}, \citenamefont {Gullans}, \citenamefont {Wilson}, \citenamefont {Vasseur}, \citenamefont {Ludwig}, \citenamefont {Gopalakrishnan}, \citenamefont {Huse},\ and\ \citenamefont {Pixley}}]{ZabaloGullansWilsonVasseurLudwigGopalakrishnanHusePixley}%
  \BibitemOpen
  \bibfield  {author} {\bibinfo {author} {\bibfnamefont {A.}~\bibnamefont {Zabalo}}, \bibinfo {author} {\bibfnamefont {M.~J.}\ \bibnamefont {Gullans}}, \bibinfo {author} {\bibfnamefont {J.~H.}\ \bibnamefont {Wilson}}, \bibinfo {author} {\bibfnamefont {R.}~\bibnamefont {Vasseur}}, \bibinfo {author} {\bibfnamefont {A.~W.~W.}\ \bibnamefont {Ludwig}}, \bibinfo {author} {\bibfnamefont {S.}~\bibnamefont {Gopalakrishnan}}, \bibinfo {author} {\bibfnamefont {David~A.}\ \bibnamefont {Huse}}, \ and\ \bibinfo {author} {\bibfnamefont {J.~H.}\ \bibnamefont {Pixley}},\ }\bibfield  {title} {\enquote {\bibinfo {title} {Operator scaling dimensions and multifractality at measurement-induced transitions},}\ }\href {\doibase 10.1103/PhysRevLett.128.050602} {\bibfield  {journal} {\bibinfo  {journal} {Phys. Rev. Lett.}\ }\textbf {\bibinfo {volume} {128}},\ \bibinfo {pages} {050602} (\bibinfo {year} {2022})}\BibitemShut {NoStop}%
\bibitem [{\citenamefont {Kumar}\ \emph {et~al.}(2024)\citenamefont {Kumar}, \citenamefont {Aziz}, \citenamefont {Chakraborty}, \citenamefont {Ludwig}, \citenamefont {Gopalakrishnan}, \citenamefont {Pixley},\ and\ \citenamefont {Vasseur}}]{KumarKemalChakrabortyLudwigGopalakrishnanPixleyVasseur}%
  \BibitemOpen
  \bibfield  {author} {\bibinfo {author} {\bibfnamefont {Abhishek}\ \bibnamefont {Kumar}}, \bibinfo {author} {\bibfnamefont {Kemal}\ \bibnamefont {Aziz}}, \bibinfo {author} {\bibfnamefont {Ahana}\ \bibnamefont {Chakraborty}}, \bibinfo {author} {\bibfnamefont {Andreas W.~W.}\ \bibnamefont {Ludwig}}, \bibinfo {author} {\bibfnamefont {Sarang}\ \bibnamefont {Gopalakrishnan}}, \bibinfo {author} {\bibfnamefont {J.~H.}\ \bibnamefont {Pixley}}, \ and\ \bibinfo {author} {\bibfnamefont {Romain}\ \bibnamefont {Vasseur}},\ }\bibfield  {title} {\enquote {\bibinfo {title} {Boundary transfer matrix spectrum of measurement-induced transitions},}\ }\href {\doibase 10.1103/PhysRevB.109.014303} {\bibfield  {journal} {\bibinfo  {journal} {Phys. Rev. B}\ }\textbf {\bibinfo {volume} {109}},\ \bibinfo {pages} {014303} (\bibinfo {year} {2024})}\BibitemShut {NoStop}%
\bibitem [{\citenamefont {Agrawal}\ \emph {et~al.}(2022)\citenamefont {Agrawal}, \citenamefont {Zabalo}, \citenamefont {Chen}, \citenamefont {Wilson}, \citenamefont {Potter}, \citenamefont {Pixley}, \citenamefont {Gopalakrishnan},\ and\ \citenamefont {Vasseur}}]{PhysRevX.12.041002}%
  \BibitemOpen
  \bibfield  {author} {\bibinfo {author} {\bibfnamefont {Utkarsh}\ \bibnamefont {Agrawal}}, \bibinfo {author} {\bibfnamefont {Aidan}\ \bibnamefont {Zabalo}}, \bibinfo {author} {\bibfnamefont {Kun}\ \bibnamefont {Chen}}, \bibinfo {author} {\bibfnamefont {Justin~H.}\ \bibnamefont {Wilson}}, \bibinfo {author} {\bibfnamefont {Andrew~C.}\ \bibnamefont {Potter}}, \bibinfo {author} {\bibfnamefont {J.~H.}\ \bibnamefont {Pixley}}, \bibinfo {author} {\bibfnamefont {Sarang}\ \bibnamefont {Gopalakrishnan}}, \ and\ \bibinfo {author} {\bibfnamefont {Romain}\ \bibnamefont {Vasseur}},\ }\bibfield  {title} {\enquote {\bibinfo {title} {Entanglement and charge-sharpening transitions in u(1) symmetric monitored quantum circuits},}\ }\href {\doibase 10.1103/PhysRevX.12.041002} {\bibfield  {journal} {\bibinfo  {journal} {Phys. Rev. X}\ }\textbf {\bibinfo {volume} {12}},\ \bibinfo {pages} {041002} (\bibinfo {year} {2022})}\BibitemShut {NoStop}%
\bibitem [{\citenamefont {Li}\ \emph {et~al.}(2023)\citenamefont {Li}, \citenamefont {Zou}, \citenamefont {Glorioso}, \citenamefont {Altman},\ and\ \citenamefont {Fisher}}]{li2023cross}%
  \BibitemOpen
  \bibfield  {author} {\bibinfo {author} {\bibfnamefont {Yaodong}\ \bibnamefont {Li}}, \bibinfo {author} {\bibfnamefont {Yijian}\ \bibnamefont {Zou}}, \bibinfo {author} {\bibfnamefont {Paolo}\ \bibnamefont {Glorioso}}, \bibinfo {author} {\bibfnamefont {Ehud}\ \bibnamefont {Altman}}, \ and\ \bibinfo {author} {\bibfnamefont {Matthew P~A}\ \bibnamefont {Fisher}},\ }\bibfield  {title} {\enquote {\bibinfo {title} {Cross entropy benchmark for measurement-induced phase transitions},}\ }\href@noop {} {\bibfield  {journal} {\bibinfo  {journal} {Physical Review Letters}\ }\textbf {\bibinfo {volume} {130}},\ \bibinfo {pages} {220404} (\bibinfo {year} {2023})}\BibitemShut {NoStop}%
\bibitem [{\citenamefont {{Jian}}\ \emph {et~al.}(2023)\citenamefont {{Jian}}, \citenamefont {{Shapourian}}, \citenamefont {{Bauer}},\ and\ \citenamefont {{Ludwig}}}]{JianShapourianBauerLudwig}%
  \BibitemOpen
  \bibfield  {author} {\bibinfo {author} {\bibfnamefont {Chao-Ming}\ \bibnamefont {{Jian}}}, \bibinfo {author} {\bibfnamefont {Hassan}\ \bibnamefont {{Shapourian}}}, \bibinfo {author} {\bibfnamefont {Bela}\ \bibnamefont {{Bauer}}}, \ and\ \bibinfo {author} {\bibfnamefont {Andreas W.~W.}\ \bibnamefont {{Ludwig}}},\ }\bibfield  {title} {\enquote {\bibinfo {title} {{Measurement-induced entanglement transitions in quantum circuits of non-interacting fermions: Born-rule versus forced measurements}},}\ }\href {\doibase 10.48550/arXiv.2302.09094} {\bibfield  {journal} {\bibinfo  {journal} {arXiv e-prints}\ ,\ \bibinfo {eid} {arXiv:2302.09094}} (\bibinfo {year} {2023})},\ \Eprint {http://arxiv.org/abs/2302.09094} {arXiv:2302.09094 [cond-mat.stat-mech]} \BibitemShut {NoStop}%
\bibitem [{\citenamefont {Fava}\ \emph {et~al.}(2023)\citenamefont {Fava}, \citenamefont {Piroli}, \citenamefont {Swann}, \citenamefont {Bernard},\ and\ \citenamefont {Nahum}}]{FavaPiroliSwannBernardNahum}%
  \BibitemOpen
  \bibfield  {author} {\bibinfo {author} {\bibfnamefont {Michele}\ \bibnamefont {Fava}}, \bibinfo {author} {\bibfnamefont {Lorenzo}\ \bibnamefont {Piroli}}, \bibinfo {author} {\bibfnamefont {Tobias}\ \bibnamefont {Swann}}, \bibinfo {author} {\bibfnamefont {Denis}\ \bibnamefont {Bernard}}, \ and\ \bibinfo {author} {\bibfnamefont {Adam}\ \bibnamefont {Nahum}},\ }\bibfield  {title} {\enquote {\bibinfo {title} {Nonlinear sigma models for monitored dynamics of free fermions},}\ }\href {\doibase 10.1103/PhysRevX.13.041045} {\bibfield  {journal} {\bibinfo  {journal} {Phys. Rev. X}\ }\textbf {\bibinfo {volume} {13}},\ \bibinfo {pages} {041045} (\bibinfo {year} {2023})}\BibitemShut {NoStop}%
\bibitem [{\citenamefont {Poboiko}\ \emph {et~al.}(2023)\citenamefont {Poboiko}, \citenamefont {P\"opperl}, \citenamefont {Gornyi},\ and\ \citenamefont {Mirlin}}]{MirlinFreeFermionsPRX2023}%
  \BibitemOpen
  \bibfield  {author} {\bibinfo {author} {\bibfnamefont {Igor}\ \bibnamefont {Poboiko}}, \bibinfo {author} {\bibfnamefont {Paul}\ \bibnamefont {P\"opperl}}, \bibinfo {author} {\bibfnamefont {Igor~V.}\ \bibnamefont {Gornyi}}, \ and\ \bibinfo {author} {\bibfnamefont {Alexander~D.}\ \bibnamefont {Mirlin}},\ }\bibfield  {title} {\enquote {\bibinfo {title} {Theory of free fermions under random projective measurements},}\ }\href {\doibase 10.1103/PhysRevX.13.041046} {\bibfield  {journal} {\bibinfo  {journal} {Phys. Rev. X}\ }\textbf {\bibinfo {volume} {13}},\ \bibinfo {pages} {041046} (\bibinfo {year} {2023})}\BibitemShut {NoStop}%
\bibitem [{\citenamefont {Nahum}\ and\ \citenamefont {Wiese}(2023)}]{NahumWiese}%
  \BibitemOpen
  \bibfield  {author} {\bibinfo {author} {\bibfnamefont {Adam}\ \bibnamefont {Nahum}}\ and\ \bibinfo {author} {\bibfnamefont {Kay~J\"org}\ \bibnamefont {Wiese}},\ }\bibfield  {title} {\enquote {\bibinfo {title} {Renormalization group for measurement and entanglement phase transitions},}\ }\href {\doibase 10.1103/PhysRevB.108.104203} {\bibfield  {journal} {\bibinfo  {journal} {Phys. Rev. B}\ }\textbf {\bibinfo {volume} {108}},\ \bibinfo {pages} {104203} (\bibinfo {year} {2023})}\BibitemShut {NoStop}%
\bibitem [{\citenamefont {Agrawal}\ \emph {et~al.}(2024)\citenamefont {Agrawal}, \citenamefont {Lopez-Piqueres}, \citenamefont {Vasseur}, \citenamefont {Gopalakrishnan},\ and\ \citenamefont {Potter}}]{AgrawalEtAlLearnabilityPRX2024}%
  \BibitemOpen
  \bibfield  {author} {\bibinfo {author} {\bibfnamefont {Utkarsh}\ \bibnamefont {Agrawal}}, \bibinfo {author} {\bibfnamefont {Javier}\ \bibnamefont {Lopez-Piqueres}}, \bibinfo {author} {\bibfnamefont {Romain}\ \bibnamefont {Vasseur}}, \bibinfo {author} {\bibfnamefont {Sarang}\ \bibnamefont {Gopalakrishnan}}, \ and\ \bibinfo {author} {\bibfnamefont {Andrew~C.}\ \bibnamefont {Potter}},\ }\bibfield  {title} {\enquote {\bibinfo {title} {Observing quantum measurement collapse as a learnability phase transition},}\ }\href {\doibase 10.1103/PhysRevX.14.041012} {\bibfield  {journal} {\bibinfo  {journal} {Phys. Rev. X}\ }\textbf {\bibinfo {volume} {14}},\ \bibinfo {pages} {041012} (\bibinfo {year} {2024})}\BibitemShut {NoStop}%
\bibitem [{\citenamefont {Garratt}\ and\ \citenamefont {Altman}(2024)}]{GarrattAltmanPRXQ2023}%
  \BibitemOpen
  \bibfield  {author} {\bibinfo {author} {\bibfnamefont {Samuel~J.}\ \bibnamefont {Garratt}}\ and\ \bibinfo {author} {\bibfnamefont {Ehud}\ \bibnamefont {Altman}},\ }\bibfield  {title} {\enquote {\bibinfo {title} {Probing postmeasurement entanglement without postselection},}\ }\href {\doibase 10.1103/PRXQuantum.5.030311} {\bibfield  {journal} {\bibinfo  {journal} {PRX Quantum}\ }\textbf {\bibinfo {volume} {5}},\ \bibinfo {pages} {030311} (\bibinfo {year} {2024})}\BibitemShut {NoStop}%
\bibitem [{\citenamefont {Ippoliti}\ and\ \citenamefont {Khemani}(2024)}]{IppolitiKhemani}%
  \BibitemOpen
  \bibfield  {author} {\bibinfo {author} {\bibfnamefont {Matteo}\ \bibnamefont {Ippoliti}}\ and\ \bibinfo {author} {\bibfnamefont {Vedika}\ \bibnamefont {Khemani}},\ }\bibfield  {title} {\enquote {\bibinfo {title} {Learnability transitions in monitored quantum dynamics via eavesdropper's classical shadows},}\ }\href {\doibase 10.1103/PRXQuantum.5.020304} {\bibfield  {journal} {\bibinfo  {journal} {PRX Quantum}\ }\textbf {\bibinfo {volume} {5}},\ \bibinfo {pages} {020304} (\bibinfo {year} {2024})}\BibitemShut {NoStop}%
\bibitem [{\citenamefont {Wang}\ \emph {et~al.}(2025)\citenamefont {Wang}, \citenamefont {Vasseur}, \citenamefont {Trebst}, \citenamefont {Ludwig},\ and\ \citenamefont {Zhu}}]{wang2025decoherenceselfdual}%
  \BibitemOpen
  \bibfield  {author} {\bibinfo {author} {\bibfnamefont {Qingyuan}\ \bibnamefont {Wang}}, \bibinfo {author} {\bibfnamefont {Romain}\ \bibnamefont {Vasseur}}, \bibinfo {author} {\bibfnamefont {Simon}\ \bibnamefont {Trebst}}, \bibinfo {author} {\bibfnamefont {Andreas W.~W.}\ \bibnamefont {Ludwig}}, \ and\ \bibinfo {author} {\bibfnamefont {Guo-Yi}\ \bibnamefont {Zhu}},\ }\href {https://arxiv.org/abs/2502.14034} {\enquote {\bibinfo {title} {Decoherence-induced self-dual criticality in topological states of matter},}\ } (\bibinfo {year} {2025}),\ \Eprint {http://arxiv.org/abs/2502.14034} {arXiv:2502.14034 [quant-ph]} \BibitemShut {NoStop}%
\bibitem [{\citenamefont {Pütz}\ \emph {et~al.}(2025)\citenamefont {Pütz}, \citenamefont {Vasseur}, \citenamefont {Ludwig}, \citenamefont {Trebst},\ and\ \citenamefont {Zhu}}]{putz2025flownishimori}%
  \BibitemOpen
  \bibfield  {author} {\bibinfo {author} {\bibfnamefont {Malte}\ \bibnamefont {Pütz}}, \bibinfo {author} {\bibfnamefont {Romain}\ \bibnamefont {Vasseur}}, \bibinfo {author} {\bibfnamefont {Andreas W.~W.}\ \bibnamefont {Ludwig}}, \bibinfo {author} {\bibfnamefont {Simon}\ \bibnamefont {Trebst}}, \ and\ \bibinfo {author} {\bibfnamefont {Guo-Yi}\ \bibnamefont {Zhu}},\ }\href {https://arxiv.org/abs/2505.22720} {\enquote {\bibinfo {title} {Flow to nishimori universality in weakly monitored quantum circuits with qubit loss},}\ } (\bibinfo {year} {2025}),\ \Eprint {http://arxiv.org/abs/2505.22720} {arXiv:2505.22720 [quant-ph]} \BibitemShut {NoStop}%
\bibitem [{\citenamefont {Ma}\ and\ \citenamefont {Vasseur}(2026)}]{MaVasseur2026}%
  \BibitemOpen
  \bibfield  {author} {\bibinfo {author} {\bibfnamefont {Ruochen}\ \bibnamefont {Ma}}\ and\ \bibinfo {author} {\bibfnamefont {Romain}\ \bibnamefont {Vasseur}},\ }\href {https://arxiv.org/abs/2608.19325} {\enquote {\bibinfo {title} {Statistical mechanics of non-abelian learnability transitions},}\ } (\bibinfo {year} {2026}),\ \Eprint {http://arxiv.org/abs/2608.19325} {arXiv:2608.19325 [quant-ph]} \BibitemShut {NoStop}%
\bibitem [{\citenamefont {Zhi}\ \emph {et~al.}(2026)\citenamefont {Zhi}, \citenamefont {Han}, \citenamefont {Vasseur}, \citenamefont {Ludwig}, \citenamefont {Trebst},\ and\ \citenamefont {Zhu}}]{ZhiHanVasseurLudwigTrebstZhu}%
  \BibitemOpen
  \bibfield  {author} {\bibinfo {author} {\bibfnamefont {Zhaohui}\ \bibnamefont {Zhi}}, \bibinfo {author} {\bibfnamefont {Bo}~\bibnamefont {Han}}, \bibinfo {author} {\bibfnamefont {Romain}\ \bibnamefont {Vasseur}}, \bibinfo {author} {\bibfnamefont {Andreas W.~W.}\ \bibnamefont {Ludwig}}, \bibinfo {author} {\bibfnamefont {Simon}\ \bibnamefont {Trebst}}, \ and\ \bibinfo {author} {\bibfnamefont {Guo-Yi}\ \bibnamefont {Zhu}},\ }\bibfield  {title} {\enquote {\bibinfo {title} {{Measurement-induced criticality for non-Abelian anyons: The monitored golden chain}},}\ }\href@noop {} {\  (\bibinfo {year} {2026})},\ \Eprint {http://arxiv.org/abs/2610.18965} {arXiv:2610.18965 [cond-mat.str-el]} \BibitemShut {NoStop}%
\bibitem [{Note2()}]{Note2}%
  \BibitemOpen
  \bibinfo {note} {{exponentially large in the system size}}\BibitemShut {NoStop}%
\bibitem [{Note3()}]{Note3}%
  \BibitemOpen
  \bibinfo {note} {{specified, e.g., by a Gaussian with some width}}\BibitemShut {NoStop}%
\bibitem [{\citenamefont {Sourlas}(1994)}]{Sourlas_1994}%
  \BibitemOpen
  \bibfield  {author} {\bibinfo {author} {\bibfnamefont {N.}~\bibnamefont {Sourlas}},\ }\bibfield  {title} {\enquote {\bibinfo {title} {Spin glasses, error-correcting codes and finite-temperature decoding},}\ }\href {\doibase 10.1209/0295-5075/25/3/001} {\bibfield  {journal} {\bibinfo  {journal} {Europhysics Letters}\ }\textbf {\bibinfo {volume} {25}},\ \bibinfo {pages} {159} (\bibinfo {year} {1994})}\BibitemShut {NoStop}%
\bibitem [{\citenamefont {Iba}(1999)}]{Iba_1999}%
  \BibitemOpen
  \bibfield  {author} {\bibinfo {author} {\bibfnamefont {Yukito}\ \bibnamefont {Iba}},\ }\bibfield  {title} {\enquote {\bibinfo {title} {The nishimori line and bayesian statistics},}\ }\href {\doibase 10.1088/0305-4470/32/21/302} {\bibfield  {journal} {\bibinfo  {journal} {Journal of Physics A: Mathematical and General}\ }\textbf {\bibinfo {volume} {32}},\ \bibinfo {pages} {3875} (\bibinfo {year} {1999})}\BibitemShut {NoStop}%
\bibitem [{\citenamefont {Nishimori}(2001)}]{NishimoriBook}%
  \BibitemOpen
  \bibfield  {author} {\bibinfo {author} {\bibfnamefont {Hidetoshi}\ \bibnamefont {Nishimori}},\ }\href {\doibase 10.1093/acprof:oso/9780198509417.001.0001} {\emph {\bibinfo {title} {Statistical Physics of Spin Glasses and Information Processing: An Introduction}}}\ (\bibinfo  {publisher} {Oxford University Press},\ \bibinfo {year} {2001})\BibitemShut {NoStop}%
\bibitem [{\citenamefont {P\"utz}\ \emph {et~al.}(2025)\citenamefont {P\"utz}, \citenamefont {Garratt}, \citenamefont {Nishimori}, \citenamefont {Trebst},\ and\ \citenamefont {Zhu}}]{PutzGarrattNishimoriTrebstZhu}%
  \BibitemOpen
  \bibfield  {author} {\bibinfo {author} {\bibfnamefont {Malte}\ \bibnamefont {P\"utz}}, \bibinfo {author} {\bibfnamefont {Samuel~J.}\ \bibnamefont {Garratt}}, \bibinfo {author} {\bibfnamefont {Hidetoshi}\ \bibnamefont {Nishimori}}, \bibinfo {author} {\bibfnamefont {Simon}\ \bibnamefont {Trebst}}, \ and\ \bibinfo {author} {\bibfnamefont {Guo-Yi}\ \bibnamefont {Zhu}},\ }\bibfield  {title} {\enquote {\bibinfo {title} {{Learning transitions in classical Ising models and deformed toric codes}},}\ }\href@noop {} {\  (\bibinfo {year} {2025})},\ \Eprint {http://arxiv.org/abs/2504.12385} {arXiv:2504.12385 [cond-mat.stat-mech]} \BibitemShut {NoStop}%
\bibitem [{\citenamefont {Nahum}\ and\ \citenamefont {Jacobsen}(2025)}]{NahumJacobsen}%
  \BibitemOpen
  \bibfield  {author} {\bibinfo {author} {\bibfnamefont {Adam}\ \bibnamefont {Nahum}}\ and\ \bibinfo {author} {\bibfnamefont {Jesper~Lykke}\ \bibnamefont {Jacobsen}},\ }\href {https://arxiv.org/abs/2504.01264} {\enquote {\bibinfo {title} {Bayesian critical points in classical lattice models},}\ } (\bibinfo {year} {2025}),\ \Eprint {http://arxiv.org/abs/2504.01264} {arXiv:2504.01264 [cond-mat.stat-mech]} \BibitemShut {NoStop}%
\bibitem [{\citenamefont {Kim}\ \emph {et~al.}(2025)\citenamefont {Kim}, \citenamefont {von Keyserlingk},\ and\ \citenamefont {Lamacraft}}]{KimKeyserlingkLamacraft}%
  \BibitemOpen
  \bibfield  {author} {\bibinfo {author} {\bibfnamefont {Sun Woo~P.}\ \bibnamefont {Kim}}, \bibinfo {author} {\bibfnamefont {Curt}\ \bibnamefont {von Keyserlingk}}, \ and\ \bibinfo {author} {\bibfnamefont {Austen}\ \bibnamefont {Lamacraft}},\ }\bibfield  {title} {\enquote {\bibinfo {title} {{Measurement-induced phase transitions in quantum inference problems and quantum hidden Markov models}},}\ }\href@noop {} {\  (\bibinfo {year} {2025})},\ \Eprint {http://arxiv.org/abs/2504.08888} {arXiv:2504.08888 [cond-mat.stat-mech]} \BibitemShut {NoStop}%
\bibitem [{\citenamefont {Gopalakrishnan}\ \emph {et~al.}(2025)\citenamefont {Gopalakrishnan}, \citenamefont {McCulloch},\ and\ \citenamefont {Vasseur}}]{gopalakrishnan2025monitoredfluctuatinghydrodynamics}%
  \BibitemOpen
  \bibfield  {author} {\bibinfo {author} {\bibfnamefont {Sarang}\ \bibnamefont {Gopalakrishnan}}, \bibinfo {author} {\bibfnamefont {Ewan}\ \bibnamefont {McCulloch}}, \ and\ \bibinfo {author} {\bibfnamefont {Romain}\ \bibnamefont {Vasseur}},\ }\href {https://arxiv.org/abs/2504.02734} {\enquote {\bibinfo {title} {Monitored fluctuating hydrodynamics},}\ } (\bibinfo {year} {2025}),\ \Eprint {http://arxiv.org/abs/2504.02734} {arXiv:2504.02734 [cond-mat.stat-mech]} \BibitemShut {NoStop}%
\bibitem [{\citenamefont {Patil}\ \emph {et~al.}(2026{\natexlab{a}})\citenamefont {Patil}, \citenamefont {Pütz}, \citenamefont {Trebst}, \citenamefont {Zhu},\ and\ \citenamefont {Ludwig}}]{PatilPutzTrebstZhuLudwig}%
  \BibitemOpen
  \bibfield  {author} {\bibinfo {author} {\bibfnamefont {Rushikesh~A.}\ \bibnamefont {Patil}}, \bibinfo {author} {\bibfnamefont {Malte}\ \bibnamefont {Pütz}}, \bibinfo {author} {\bibfnamefont {Simon}\ \bibnamefont {Trebst}}, \bibinfo {author} {\bibfnamefont {Guo-Yi}\ \bibnamefont {Zhu}}, \ and\ \bibinfo {author} {\bibfnamefont {Andreas W.~W.}\ \bibnamefont {Ludwig}},\ }\href {https://arxiv.org/abs/2604.06324} {\enquote {\bibinfo {title} {Higher nishimori criticality and exact results at the learning transition of deformed toric codes},}\ } (\bibinfo {year} {2026}{\natexlab{a}}),\ \Eprint {http://arxiv.org/abs/2604.06324} {arXiv:2604.06324 [cond-mat.stat-mech]} \BibitemShut {NoStop}%
\bibitem [{\citenamefont {Wiese}\ \emph {et~al.}(2026)\citenamefont {Wiese}, \citenamefont {Das},\ and\ \citenamefont {Nahum}}]{WieseDasNahum}%
  \BibitemOpen
  \bibfield  {author} {\bibinfo {author} {\bibfnamefont {Kay~Joerg}\ \bibnamefont {Wiese}}, \bibinfo {author} {\bibfnamefont {Alapan}\ \bibnamefont {Das}}, \ and\ \bibinfo {author} {\bibfnamefont {Adam}\ \bibnamefont {Nahum}},\ }\href {https://arxiv.org/abs/2604.23346} {\enquote {\bibinfo {title} {Bayesian phase transition for the critical ising model: Enlarged replica symmetry in the epsilon expansion and in 2d},}\ } (\bibinfo {year} {2026}),\ \Eprint {http://arxiv.org/abs/2604.23346} {arXiv:2604.23346 [cond-mat.stat-mech]} \BibitemShut {NoStop}%
\bibitem [{\citenamefont {Patil}\ \emph {et~al.}(2026{\natexlab{b}})\citenamefont {Patil}, \citenamefont {Pütz}, \citenamefont {Mukherjee}, \citenamefont {Zhu}, \citenamefont {Trebst},\ and\ \citenamefont {Ludwig}}]{PatilPutzMukherjeeZhuTrebstLudwig}%
  \BibitemOpen
  \bibfield  {author} {\bibinfo {author} {\bibfnamefont {Rushikesh~A.}\ \bibnamefont {Patil}}, \bibinfo {author} {\bibfnamefont {Malte}\ \bibnamefont {Pütz}}, \bibinfo {author} {\bibfnamefont {Rohit}\ \bibnamefont {Mukherjee}}, \bibinfo {author} {\bibfnamefont {Guo-Yi}\ \bibnamefont {Zhu}}, \bibinfo {author} {\bibfnamefont {Simon}\ \bibnamefont {Trebst}}, \ and\ \bibinfo {author} {\bibfnamefont {Andreas W.~W.}\ \bibnamefont {Ludwig}},\ }\href {https://arxiv.org/abs/2608.20268} {\enquote {\bibinfo {title} {Learning potts models and $z_3$ toric codes: Higher and ordinary nishimori criticality},}\ } (\bibinfo {year} {2026}{\natexlab{b}}),\ \Eprint {http://arxiv.org/abs/2608.20268} {arXiv:2608.20268 [cond-mat.stat-mech]} \BibitemShut {NoStop}%
\bibitem [{\citenamefont {Mukherjee}\ and\ \citenamefont {Trebst}(2026)}]{MukherjeeTrebst}%
  \BibitemOpen
  \bibfield  {author} {\bibinfo {author} {\bibfnamefont {Rohit}\ \bibnamefont {Mukherjee}}\ and\ \bibinfo {author} {\bibfnamefont {Simon}\ \bibnamefont {Trebst}},\ }\bibfield  {title} {\enquote {\bibinfo {title} {{Nishimori Threshold Estimation for Bayesian Inference and $\mathbb{Z}_q$ Surface Code Decoding}},}\ }\href@noop {} {\  (\bibinfo {year} {2026})},\ \Eprint {http://arxiv.org/abs/2607.18374} {arXiv:2607.18374 [quant-ph]} \BibitemShut {NoStop}%
\bibitem [{\citenamefont {Gerbino}\ \emph {et~al.}(2026)\citenamefont {Gerbino}, \citenamefont {Giachetti}, \citenamefont {Doussal},\ and\ \citenamefont {Luca}}]{gerbino2026bayesianmonitoringdiffusiveparticle}%
  \BibitemOpen
  \bibfield  {author} {\bibinfo {author} {\bibfnamefont {Federico}\ \bibnamefont {Gerbino}}, \bibinfo {author} {\bibfnamefont {Guido}\ \bibnamefont {Giachetti}}, \bibinfo {author} {\bibfnamefont {Pierre~Le}\ \bibnamefont {Doussal}}, \ and\ \bibinfo {author} {\bibfnamefont {Andrea~De}\ \bibnamefont {Luca}},\ }\href {https://arxiv.org/abs/2609.28655} {\enquote {\bibinfo {title} {Bayesian monitoring of a diffusive particle in one dimension},}\ } (\bibinfo {year} {2026}),\ \Eprint {http://arxiv.org/abs/2609.28655} {arXiv:2609.28655 [cond-mat.stat-mech]} \BibitemShut {NoStop}%
\bibitem [{\citenamefont {McCulloch}\ and\ \citenamefont {Nahum}(2026)}]{mcculloch2026bayesiantrackingdiffusingtarget}%
  \BibitemOpen
  \bibfield  {author} {\bibinfo {author} {\bibfnamefont {Ewan}\ \bibnamefont {McCulloch}}\ and\ \bibinfo {author} {\bibfnamefont {Adam}\ \bibnamefont {Nahum}},\ }\href {https://arxiv.org/abs/2609.00144} {\enquote {\bibinfo {title} {Bayesian tracking of a diffusing target in two and three dimensions},}\ } (\bibinfo {year} {2026}),\ \Eprint {http://arxiv.org/abs/2609.00144} {arXiv:2609.00144 [cond-mat.stat-mech]} \BibitemShut {NoStop}%
\bibitem [{\citenamefont {Sun}\ \emph {et~al.}(2026)\citenamefont {Sun}, \citenamefont {Wan}, \citenamefont {Jian},\ and\ \citenamefont {Yao}}]{sun2026phasetransitionsmismatchedbayesian}%
  \BibitemOpen
  \bibfield  {author} {\bibinfo {author} {\bibfnamefont {Xinyu}\ \bibnamefont {Sun}}, \bibinfo {author} {\bibfnamefont {Zhou-Quan}\ \bibnamefont {Wan}}, \bibinfo {author} {\bibfnamefont {Shao-Kai}\ \bibnamefont {Jian}}, \ and\ \bibinfo {author} {\bibfnamefont {Hong}\ \bibnamefont {Yao}},\ }\href {https://arxiv.org/abs/2610.36041} {\enquote {\bibinfo {title} {Phase transitions in mismatched bayesian inference for the ising model},}\ } (\bibinfo {year} {2026}),\ \Eprint {http://arxiv.org/abs/2610.36041} {arXiv:2610.36041 [cond-mat.stat-mech]} \BibitemShut {NoStop}%
\bibitem [{\citenamefont {Henley}(2004)}]{CLHenley_2004}%
  \BibitemOpen
  \bibfield  {author} {\bibinfo {author} {\bibfnamefont {C~L}\ \bibnamefont {Henley}},\ }\bibfield  {title} {\enquote {\bibinfo {title} {From classical to quantum dynamics at rokhsar–kivelson points},}\ }\href {\doibase 10.1088/0953-8984/16/11/045} {\bibfield  {journal} {\bibinfo  {journal} {Journal of Physics: Condensed Matter}\ }\textbf {\bibinfo {volume} {16}},\ \bibinfo {pages} {S891} (\bibinfo {year} {2004})}\BibitemShut {NoStop}%
\bibitem [{\citenamefont {Ardonne}\ \emph {et~al.}(2004)\citenamefont {Ardonne}, \citenamefont {Fendley},\ and\ \citenamefont {Fradkin}}]{ArdonneFedleyFradkin}%
  \BibitemOpen
  \bibfield  {author} {\bibinfo {author} {\bibfnamefont {Eddy}\ \bibnamefont {Ardonne}}, \bibinfo {author} {\bibfnamefont {Paul}\ \bibnamefont {Fendley}}, \ and\ \bibinfo {author} {\bibfnamefont {Eduardo}\ \bibnamefont {Fradkin}},\ }\bibfield  {title} {\enquote {\bibinfo {title} {Topological order and conformal quantum critical points},}\ }\href {\doibase https://doi.org/10.1016/j.aop.2004.01.004} {\bibfield  {journal} {\bibinfo  {journal} {Annals of Physics}\ }\textbf {\bibinfo {volume} {310}},\ \bibinfo {pages} {493--551} (\bibinfo {year} {2004})}\BibitemShut {NoStop}%
\bibitem [{\citenamefont {Isakov}\ \emph {et~al.}(2011)\citenamefont {Isakov}, \citenamefont {Fendley}, \citenamefont {Ludwig}, \citenamefont {Trebst},\ and\ \citenamefont {Troyer}}]{IsakovFendleyLudwigTrebstTroyer}%
  \BibitemOpen
  \bibfield  {author} {\bibinfo {author} {\bibfnamefont {S.~V.}\ \bibnamefont {Isakov}}, \bibinfo {author} {\bibfnamefont {P.}~\bibnamefont {Fendley}}, \bibinfo {author} {\bibfnamefont {A.~W.~W.}\ \bibnamefont {Ludwig}}, \bibinfo {author} {\bibfnamefont {S.}~\bibnamefont {Trebst}}, \ and\ \bibinfo {author} {\bibfnamefont {M.}~\bibnamefont {Troyer}},\ }\bibfield  {title} {\enquote {\bibinfo {title} {Dynamics at and near conformal quantum critical points},}\ }\href {\doibase 10.1103/PhysRevB.83.125114} {\bibfield  {journal} {\bibinfo  {journal} {Phys. Rev. B}\ }\textbf {\bibinfo {volume} {83}},\ \bibinfo {pages} {125114} (\bibinfo {year} {2011})}\BibitemShut {NoStop}%
\bibitem [{Note4()}]{Note4}%
  \BibitemOpen
  \bibinfo {note} {See Ref.~\cite {PutzGarrattNishimoriTrebstZhu} and App. C of Ref.~\cite {PatilLudwig20251}}\BibitemShut {NoStop}%
\bibitem [{Note5()}]{Note5}%
  \BibitemOpen
  \bibinfo {note} {{{It should be noted that these two setups are clearly {physically very} distinct,} because classical measurements only change our knowledge of the system, while quantum measurements also include a back-action on the system, i.e. the collapse of the wavefunction (see the discussion in Ref.~\cite {NahumJacobsen})}.}\BibitemShut {Stop}%
\bibitem [{Note6()}]{Note6}%
  \BibitemOpen
  \bibinfo {note} {{which was also a key tool in Giorgio Parisi's Nobel Prize work~\cite {ParisiNobelLectureRMP}}}\BibitemShut {NoStop}%
\bibitem [{\citenamefont {Patil}\ and\ \citenamefont {Ludwig}(2025)}]{PatilLudwig20251}%
  \BibitemOpen
  \bibfield  {author} {\bibinfo {author} {\bibfnamefont {Rushikesh~A.}\ \bibnamefont {Patil}}\ and\ \bibinfo {author} {\bibfnamefont {Andreas W.~W.}\ \bibnamefont {Ludwig}},\ }\href {https://arxiv.org/abs/2507.07959} {\enquote {\bibinfo {title} {Shannon entropy of the measurement record at measurement-dominated criticality and rg flow: A c-theorem for effective central charge and a g-theorem for effective boundary entropy},}\ } (\bibinfo {year} {2025}),\ \Eprint {http://arxiv.org/abs/2507.07959} {arXiv:2507.07959 [cond-mat.stat-mech]} \BibitemShut {NoStop}%
\bibitem [{\citenamefont {Patil}\ and\ \citenamefont {Ludwig}(2024)}]{PatilLudwig2024}%
  \BibitemOpen
  \bibfield  {author} {\bibinfo {author} {\bibfnamefont {Rushikesh~A.}\ \bibnamefont {Patil}}\ and\ \bibinfo {author} {\bibfnamefont {Andreas W.~W.}\ \bibnamefont {Ludwig}},\ }\bibfield  {title} {\enquote {\bibinfo {title} {{Highly complex novel critical behavior from the intrinsic randomness of quantum mechanical measurements on critical ground states -- a controlled renormalization group analysis}},}\ }\href@noop {} {\  (\bibinfo {year} {2024})},\ \Eprint {http://arxiv.org/abs/2409.02107} {arXiv:2409.02107 [cond-mat.stat-mech]} \BibitemShut {NoStop}%
\bibitem [{Note7()}]{Note7}%
  \BibitemOpen
  \bibinfo {note} {We will follow {the} proof of {a} closely related extension {in Ref.}~\cite {PatilPutzTrebstZhuLudwig} for the case of a RG flow {from a measurement-dominated to an unmeasured} critical point, {presented there} for the specific case of the flow from the higher Nishimori critical point to the {unmeasured} Ising critical point.}\BibitemShut {Stop}%
\bibitem [{Note8()}]{Note8}%
  \BibitemOpen
  \bibinfo {note} {{The scaling form in Eq.~\protect \eqref {EqShannonE2Dbulk} {is readily} derived by using Eq.~\protect \eqref {EqShannonEntropyExpression} in our App.~\ref {App2DDefectShannonEntropyScalingForm}, and the finite-size scaling form of the free energy of a {Conformal Field Theory (CFT)} on a cylinder~\cite {Affleck1986,BloteCardyNightingale}, where $c_{\protect \text {eff}}$ {is defined as} $\protect \frac {dc(R)}{dR}|_{R=1}$ with $c(R)$ being the central charge of the replica theory.}}\BibitemShut {Stop}%
\bibitem [{Note9()}]{Note9}%
  \BibitemOpen
  \bibinfo {note} {The Shannon entropy is trivial at zero measurement strength.}\BibitemShut {Stop}%
\bibitem [{Note10()}]{Note10}%
  \BibitemOpen
  \bibinfo {note} {{such as, e.g., the ground state of the critical one-dimensional quantum Ising or 3-state Potts Hamiltonian}}\BibitemShut {NoStop}%
\bibitem [{\citenamefont {Garratt}\ \emph {et~al.}(2023)\citenamefont {Garratt}, \citenamefont {Weinstein},\ and\ \citenamefont {Altman}}]{GarrattWeinsteinAltman2022}%
  \BibitemOpen
  \bibfield  {author} {\bibinfo {author} {\bibfnamefont {Samuel~J.}\ \bibnamefont {Garratt}}, \bibinfo {author} {\bibfnamefont {Zack}\ \bibnamefont {Weinstein}}, \ and\ \bibinfo {author} {\bibfnamefont {Ehud}\ \bibnamefont {Altman}},\ }\bibfield  {title} {\enquote {\bibinfo {title} {Measurements conspire nonlocally to restructure critical quantum states},}\ }\href {\doibase 10.1103/PhysRevX.13.021026} {\bibfield  {journal} {\bibinfo  {journal} {Phys. Rev. X}\ }\textbf {\bibinfo {volume} {13}},\ \bibinfo {pages} {021026} (\bibinfo {year} {2023})}\BibitemShut {NoStop}%
\bibitem [{\citenamefont {Lee}\ \emph {et~al.}(2023)\citenamefont {Lee}, \citenamefont {Jian},\ and\ \citenamefont {Xu}}]{LeeJianXu}%
  \BibitemOpen
  \bibfield  {author} {\bibinfo {author} {\bibfnamefont {Jong~Yeon}\ \bibnamefont {Lee}}, \bibinfo {author} {\bibfnamefont {Chao-Ming}\ \bibnamefont {Jian}}, \ and\ \bibinfo {author} {\bibfnamefont {Cenke}\ \bibnamefont {Xu}},\ }\bibfield  {title} {\enquote {\bibinfo {title} {Quantum criticality under decoherence or weak measurement},}\ }\href {\doibase 10.1103/PRXQuantum.4.030317} {\bibfield  {journal} {\bibinfo  {journal} {PRX Quantum}\ }\textbf {\bibinfo {volume} {4}},\ \bibinfo {pages} {030317} (\bibinfo {year} {2023})}\BibitemShut {NoStop}%
\bibitem [{\citenamefont {Weinstein}\ \emph {et~al.}(2023)\citenamefont {Weinstein}, \citenamefont {Sajith}, \citenamefont {Altman},\ and\ \citenamefont {Garratt}}]{WeinsteinSajithAltmanGaratt}%
  \BibitemOpen
  \bibfield  {author} {\bibinfo {author} {\bibfnamefont {Zack}\ \bibnamefont {Weinstein}}, \bibinfo {author} {\bibfnamefont {Rohith}\ \bibnamefont {Sajith}}, \bibinfo {author} {\bibfnamefont {Ehud}\ \bibnamefont {Altman}}, \ and\ \bibinfo {author} {\bibfnamefont {Samuel~J.}\ \bibnamefont {Garratt}},\ }\bibfield  {title} {\enquote {\bibinfo {title} {Nonlocality and entanglement in measured critical quantum ising chains},}\ }\href {\doibase 10.1103/PhysRevB.107.245132} {\bibfield  {journal} {\bibinfo  {journal} {Phys. Rev. B}\ }\textbf {\bibinfo {volume} {107}},\ \bibinfo {pages} {245132} (\bibinfo {year} {2023})}\BibitemShut {NoStop}%
\bibitem [{\citenamefont {Murciano}\ \emph {et~al.}(2023)\citenamefont {Murciano}, \citenamefont {Sala}, \citenamefont {Liu}, \citenamefont {Mong},\ and\ \citenamefont {Alicea}}]{MurcianoSalaYueMongAlicea}%
  \BibitemOpen
  \bibfield  {author} {\bibinfo {author} {\bibfnamefont {Sara}\ \bibnamefont {Murciano}}, \bibinfo {author} {\bibfnamefont {Pablo}\ \bibnamefont {Sala}}, \bibinfo {author} {\bibfnamefont {Yue}\ \bibnamefont {Liu}}, \bibinfo {author} {\bibfnamefont {Roger S.~K.}\ \bibnamefont {Mong}}, \ and\ \bibinfo {author} {\bibfnamefont {Jason}\ \bibnamefont {Alicea}},\ }\bibfield  {title} {\enquote {\bibinfo {title} {Measurement-altered ising quantum criticality},}\ }\href {\doibase 10.1103/PhysRevX.13.041042} {\bibfield  {journal} {\bibinfo  {journal} {Phys. Rev. X}\ }\textbf {\bibinfo {volume} {13}},\ \bibinfo {pages} {041042} (\bibinfo {year} {2023})}\BibitemShut {NoStop}%
\bibitem [{\citenamefont {Yang}\ \emph {et~al.}(2023)\citenamefont {Yang}, \citenamefont {Mao},\ and\ \citenamefont {Jian}}]{YangMaoJian}%
  \BibitemOpen
  \bibfield  {author} {\bibinfo {author} {\bibfnamefont {Zhou}\ \bibnamefont {Yang}}, \bibinfo {author} {\bibfnamefont {Dan}\ \bibnamefont {Mao}}, \ and\ \bibinfo {author} {\bibfnamefont {Chao-Ming}\ \bibnamefont {Jian}},\ }\bibfield  {title} {\enquote {\bibinfo {title} {Entanglement in a one-dimensional critical state after measurements},}\ }\href {\doibase 10.1103/PhysRevB.108.165120} {\bibfield  {journal} {\bibinfo  {journal} {Phys. Rev. B}\ }\textbf {\bibinfo {volume} {108}},\ \bibinfo {pages} {165120} (\bibinfo {year} {2023})}\BibitemShut {NoStop}%
\bibitem [{\citenamefont {Sun}\ \emph {et~al.}(2023)\citenamefont {Sun}, \citenamefont {Yao},\ and\ \citenamefont {Jian}}]{sun2023newcriticalstatesinduced}%
  \BibitemOpen
  \bibfield  {author} {\bibinfo {author} {\bibfnamefont {Xinyu}\ \bibnamefont {Sun}}, \bibinfo {author} {\bibfnamefont {Hong}\ \bibnamefont {Yao}}, \ and\ \bibinfo {author} {\bibfnamefont {Shao-Kai}\ \bibnamefont {Jian}},\ }\href {https://arxiv.org/abs/2301.11337} {\enquote {\bibinfo {title} {New critical states induced by measurement},}\ } (\bibinfo {year} {2023}),\ \Eprint {http://arxiv.org/abs/2301.11337} {arXiv:2301.11337 [quant-ph]} \BibitemShut {NoStop}%
\bibitem [{\citenamefont {Chen}\ and\ \citenamefont {Grover}(2025)}]{ChenGrover2025}%
  \BibitemOpen
  \bibfield  {author} {\bibinfo {author} {\bibfnamefont {Yu-Hsueh}\ \bibnamefont {Chen}}\ and\ \bibinfo {author} {\bibfnamefont {Tarun}\ \bibnamefont {Grover}},\ }\href {https://arxiv.org/abs/2502.18898} {\enquote {\bibinfo {title} {Zipping many-body quantum states: a scalable approach to diagonal entropy},}\ } (\bibinfo {year} {2025}),\ \Eprint {http://arxiv.org/abs/2502.18898} {arXiv:2502.18898 [quant-ph]} \BibitemShut {NoStop}%
\bibitem [{\citenamefont {Khanna}\ and\ \citenamefont {Vasseur}(2026)}]{KhannaVasseur2025}%
  \BibitemOpen
  \bibfield  {author} {\bibinfo {author} {\bibfnamefont {Kabir}\ \bibnamefont {Khanna}}\ and\ \bibinfo {author} {\bibfnamefont {Romain}\ \bibnamefont {Vasseur}},\ }\bibfield  {title} {\enquote {\bibinfo {title} {Measurement-induced entanglement in conformal field theory},}\ }\href {\doibase 10.1103/b7sb-nhjq} {\bibfield  {journal} {\bibinfo  {journal} {Phys. Rev. Lett.}\ }\textbf {\bibinfo {volume} {136}},\ \bibinfo {pages} {160402} (\bibinfo {year} {2026})}\BibitemShut {NoStop}%
\bibitem [{\citenamefont {Kumar}\ \emph {et~al.}(2026)\citenamefont {Kumar}, \citenamefont {Patil}, \citenamefont {Ludwig},\ and\ \citenamefont {Vasseur}}]{KumarPatilLudwigVasseur}%
  \BibitemOpen
  \bibfield  {author} {\bibinfo {author} {\bibfnamefont {Abhishek}\ \bibnamefont {Kumar}}, \bibinfo {author} {\bibfnamefont {Rushikesh~A.}\ \bibnamefont {Patil}}, \bibinfo {author} {\bibfnamefont {Andreas W.~W.}\ \bibnamefont {Ludwig}}, \ and\ \bibinfo {author} {\bibfnamefont {Romain}\ \bibnamefont {Vasseur}},\ }\href {https://arxiv.org/abs/2608.02716} {\enquote {\bibinfo {title} {Universal crossovers in weakly-monitored quantum critical states},}\ } (\bibinfo {year} {2026}),\ \Eprint {http://arxiv.org/abs/2608.02716} {arXiv:2608.02716 [cond-mat.stat-mech]} \BibitemShut {NoStop}%
\bibitem [{\citenamefont {Khanna}\ \emph {et~al.}(2026{\natexlab{a}})\citenamefont {Khanna}, \citenamefont {Murciano},\ and\ \citenamefont {Vasseur}}]{KhannaMurcianoVasseur20261}%
  \BibitemOpen
  \bibfield  {author} {\bibinfo {author} {\bibfnamefont {Kabir}\ \bibnamefont {Khanna}}, \bibinfo {author} {\bibfnamefont {Sara}\ \bibnamefont {Murciano}}, \ and\ \bibinfo {author} {\bibfnamefont {Romain}\ \bibnamefont {Vasseur}},\ }\href {https://arxiv.org/abs/2608.05289} {\enquote {\bibinfo {title} {Theory of measurement-altered criticality},}\ } (\bibinfo {year} {2026}{\natexlab{a}}),\ \Eprint {http://arxiv.org/abs/2608.05289} {arXiv:2608.05289 [cond-mat.stat-mech]} \BibitemShut {NoStop}%
\bibitem [{\citenamefont {Khanna}\ \emph {et~al.}(2026{\natexlab{b}})\citenamefont {Khanna}, \citenamefont {Murciano},\ and\ \citenamefont {Vasseur}}]{KhannaMurcianoVasseur20262}%
  \BibitemOpen
  \bibfield  {author} {\bibinfo {author} {\bibfnamefont {Kabir}\ \bibnamefont {Khanna}}, \bibinfo {author} {\bibfnamefont {Sara}\ \bibnamefont {Murciano}}, \ and\ \bibinfo {author} {\bibfnamefont {Romain}\ \bibnamefont {Vasseur}},\ }\href {https://arxiv.org/abs/2610.13802} {\enquote {\bibinfo {title} {Replica transition at measurement-altered ising criticality},}\ } (\bibinfo {year} {2026}{\natexlab{b}}),\ \Eprint {http://arxiv.org/abs/2610.13802} {arXiv:2610.13802 [cond-mat.stat-mech]} \BibitemShut {NoStop}%
\bibitem [{\citenamefont {Rajabpour}(2026)}]{Rajabpour2026}%
  \BibitemOpen
  \bibfield  {author} {\bibinfo {author} {\bibfnamefont {M.~A.}\ \bibnamefont {Rajabpour}},\ }\href {https://arxiv.org/abs/2610.08591} {\enquote {\bibinfo {title} {Analytical results for the shannon entropy of the critical transverse-field ising chain},}\ } (\bibinfo {year} {2026}),\ \Eprint {http://arxiv.org/abs/2610.08591} {arXiv:2610.08591 [cond-mat.stat-mech]} \BibitemShut {NoStop}%
\bibitem [{\citenamefont {Baweja}\ \emph {et~al.}(2024)\citenamefont {Baweja}, \citenamefont {Luitz},\ and\ \citenamefont {Garratt}}]{BawejaLuitzGarratt}%
  \BibitemOpen
  \bibfield  {author} {\bibinfo {author} {\bibfnamefont {Kriti}\ \bibnamefont {Baweja}}, \bibinfo {author} {\bibfnamefont {David~J.}\ \bibnamefont {Luitz}}, \ and\ \bibinfo {author} {\bibfnamefont {Samuel~J.}\ \bibnamefont {Garratt}},\ }\bibfield  {title} {\enquote {\bibinfo {title} {{Post-measurement Quantum Monte Carlo}},}\ }\href@noop {} {\  (\bibinfo {year} {2024})},\ \Eprint {http://arxiv.org/abs/2410.13844} {arXiv:2410.13844 [cond-mat.stat-mech]} \BibitemShut {NoStop}%
\bibitem [{Note11()}]{Note11}%
  \BibitemOpen
  \bibinfo {note} {{$H^{(a)}$ are identical replica copies of the Hamiltonian $H$}}\BibitemShut {NoStop}%
\bibitem [{Note12()}]{Note12}%
  \BibitemOpen
  \bibinfo {note} {{owing to irrelevance of higher cumulants}}\BibitemShut {NoStop}%
\bibitem [{Note13()}]{Note13}%
  \BibitemOpen
  \bibinfo {note} {{ {This follows from analyticity} in {the} replica index for the replica theory for a small interval {around} $R=1${, which is the first assumption in the list at the end of Sec.~\ref {SecIntro}}.}}\BibitemShut {Stop}%
\bibitem [{Note14()}]{Note14}%
  \BibitemOpen
  \bibinfo {note} {{The operator in Eq.~\protect \eqref {EqNaiveOperator} that triggers the RG flow in the phase diagram of the monitored system governed by the $R\to 1$ limit, {could possibly mix} with other operators in the replica theory away from $R=1$, {such as for example} the local {Hamiltonian} density of the classical Hamiltonian $H$ that could lead to mixing between $\Delta $ and $\beta $ away from $R=1$.}}\BibitemShut {Stop}%
\bibitem [{\citenamefont {Cardy}(2008)}]{CardyLesHouches2008}%
  \BibitemOpen
  \bibfield  {author} {\bibinfo {author} {\bibfnamefont {John}\ \bibnamefont {Cardy}},\ }\href {https://arxiv.org/abs/0807.3472} {\enquote {\bibinfo {title} {{Conformal Field Theory and Statistical Mechanics}},}\ } (\bibinfo {year} {2008}),\ \Eprint {http://arxiv.org/abs/0807.3472} {arXiv:0807.3472 [cond-mat.stat-mech]} \BibitemShut {NoStop}%
\bibitem [{\citenamefont {Lukyanov}\ and\ \citenamefont {Terras}(2003)}]{LUKYANOVTERRAS}%
  \BibitemOpen
  \bibfield  {author} {\bibinfo {author} {\bibfnamefont {Sergei}\ \bibnamefont {Lukyanov}}\ and\ \bibinfo {author} {\bibfnamefont {Véronique}\ \bibnamefont {Terras}},\ }\bibfield  {title} {\enquote {\bibinfo {title} {{Long-distance asymptotics of spin–spin correlation functions for the XXZ spin chain}},}\ }\href {\doibase https://doi.org/10.1016/S0550-3213(02)01141-0} {\bibfield  {journal} {\bibinfo  {journal} {Nuclear Physics B}\ }\textbf {\bibinfo {volume} {654}},\ \bibinfo {pages} {323--356} (\bibinfo {year} {2003})}\BibitemShut {NoStop}%
\bibitem [{Note15()}]{Note15}%
  \BibitemOpen
  \bibinfo {note} {{This is the second assumption in the list at the end of Sec.~\ref {SecIntro}.}}\BibitemShut {Stop}%
\bibitem [{Note16()}]{Note16}%
  \BibitemOpen
  \bibinfo {note} {Note that in the scaling {limit, Eq.~\protect \eqref {EqScalingLimit},} all the irrelevant scaling fields $(\protect \tilde {O}_\protect \mathfrak {p})_{R}(\protect \vec {x})$ ($\protect \mathfrak {p}\protect \neq 0$) in Eq.~\protect \eqref {EqContinuumFieldExpansionofO} drop out of Eq.~\protect \eqref {EqPerturbedFieldTheory}.}\BibitemShut {Stop}%
\bibitem [{\citenamefont {Cardy}(1988{\natexlab{b}})}]{Cardy1988}%
  \BibitemOpen
  \bibfield  {author} {\bibinfo {author} {\bibfnamefont {John~L.}\ \bibnamefont {Cardy}},\ }\bibfield  {title} {\enquote {\bibinfo {title} {Central charge and universal combinations of amplitudes in two-dimensional theories away from criticality},}\ }\href {\doibase 10.1103/PhysRevLett.60.2709} {\bibfield  {journal} {\bibinfo  {journal} {Phys. Rev. Lett.}\ }\textbf {\bibinfo {volume} {60}},\ \bibinfo {pages} {2709--2711} (\bibinfo {year} {1988}{\natexlab{b}})}\BibitemShut {NoStop}%
\bibitem [{Note17()}]{Note17}%
  \BibitemOpen
  \bibinfo {note} {Zamolodchikov's differential equation has been {previously} applied to replica field theories in the literature, see e.g. \cite {cardy2001stresstensorquenchedrandom}, \cite {CabraHoneckerMussardoPujol}.}\BibitemShut {Stop}%
\bibitem [{Note18()}]{Note18}%
  \BibitemOpen
  \bibinfo {note} {Here we are using the following relation for the trace of the energy-momentum tensor $\Theta _R(x)$ for the renormalized field theory~\cite {ZamolodchikovIntegrable,CardyLesHouche,PatilLudwig20251} in Eq.~\protect \eqref {EqPerturbedFieldTheory} $$\Theta _R(\protect \vec {x})=-2\pi (2-X(R)) A_0(R)g\protect \tilde {O}_R(\protect \vec {x}).$$}\BibitemShut {NoStop}%
\bibitem [{Note19()}]{Note19}%
  \BibitemOpen
  \bibinfo {note} {{ owing to irrelevance of higher cumulants.}}\BibitemShut {Stop}%
\bibitem [{\citenamefont {LeClair}\ and\ \citenamefont {Ludwig}(1999)}]{LeclairLudwig}%
  \BibitemOpen
  \bibfield  {author} {\bibinfo {author} {\bibfnamefont {André}\ \bibnamefont {LeClair}}\ and\ \bibinfo {author} {\bibfnamefont {Andreas~W.W.}\ \bibnamefont {Ludwig}},\ }\bibfield  {title} {\enquote {\bibinfo {title} {Minimal models with integrable local defects},}\ }\href {\doibase https://doi.org/10.1016/S0550-3213(99)00111-X} {\bibfield  {journal} {\bibinfo  {journal} {Nuclear Physics B}\ }\textbf {\bibinfo {volume} {549}},\ \bibinfo {pages} {546--562} (\bibinfo {year} {1999})}\BibitemShut {NoStop}%
\bibitem [{\citenamefont {Friedan}\ and\ \citenamefont {Konechny}(2006)}]{FriedanKonechny2006}%
  \BibitemOpen
  \bibfield  {author} {\bibinfo {author} {\bibfnamefont {Daniel}\ \bibnamefont {Friedan}}\ and\ \bibinfo {author} {\bibfnamefont {Anatoly}\ \bibnamefont {Konechny}},\ }\bibfield  {title} {\enquote {\bibinfo {title} {Infrared properties of boundaries in one-dimensional quantum systems},}\ }\href {\doibase 10.1088/1742-5468/2006/03/P03014} {\bibfield  {journal} {\bibinfo  {journal} {Journal of Statistical Mechanics: Theory and Experiment}\ }\textbf {\bibinfo {volume} {2006}},\ \bibinfo {pages} {P03014} (\bibinfo {year} {2006})}\BibitemShut {NoStop}%
\bibitem [{Note20()}]{Note20}%
  \BibitemOpen
  \bibinfo {note} {Here we are using the following relation for the trace of the boundary energy-momentum tensor $\theta _R(x)$~\cite {FriedanKonechny,GhoshalZamolodchikov,PatilLudwig20251} for the renormalized {boundary/defect} field theory in Eq.~\protect \eqref {EqPerturbedDefectFieldTheory} $$\theta _R({x})=-2\pi (1-X(R)) A_0(R)g\protect \tilde {O}_R(\protect \vec {x}, \tau =0).$$}\BibitemShut {NoStop}%
\bibitem [{Note21()}]{Note21}%
  \BibitemOpen
  \bibinfo {note} {$S_{Shannon}(L)=-\protect \frac {d\ln z_R(L)}{dR}\protect \Big |_{R=1}$, where $\ln z_R(L)$ is the defect free energy of the defect replica theory [Eq.~\protect \eqref {EqReplicaTheoryDefect}].}\BibitemShut {Stop}%
\bibitem [{Note22()}]{Note22}%
  \BibitemOpen
  \bibinfo {note} {{I.e., the vector ${\protect \vec x}$ labels positions in 2D position space of (2+1)D Euclidean space-time.}}\BibitemShut {Stop}%
\bibitem [{Note23()}]{Note23}%
  \BibitemOpen
  \bibinfo {note} {In Euclidean flat space}\BibitemShut {NoStop}%
\bibitem [{\citenamefont {Jensen}\ and\ \citenamefont {O'Bannon}(2016)}]{OBannonJensen}%
  \BibitemOpen
  \bibfield  {author} {\bibinfo {author} {\bibfnamefont {Kristan}\ \bibnamefont {Jensen}}\ and\ \bibinfo {author} {\bibfnamefont {Andy}\ \bibnamefont {O'Bannon}},\ }\bibfield  {title} {\enquote {\bibinfo {title} {Constraint on defect and boundary renormalization group flows},}\ }\href {\doibase 10.1103/PhysRevLett.116.091601} {\bibfield  {journal} {\bibinfo  {journal} {Phys. Rev. Lett.}\ }\textbf {\bibinfo {volume} {116}},\ \bibinfo {pages} {091601} (\bibinfo {year} {2016})}\BibitemShut {NoStop}%
\bibitem [{Note24()}]{Note24}%
  \BibitemOpen
  \bibinfo {note} {Note that, {in exact analogy with the unitary situations~\cite {OBannonJensen},} the statement of the $b$-effective theorem is weaker than the $c$-effective or the $g$-effective theorem in the sense that, unlike the latter theorems, we have \protect \textit {not} identified a universal scaling function that \protect \textit {monotonically} decreases {\protect \textit {all along}} the RG flow, and {the} theorem is only an inequality between the UV and the IR value of the effective $b$-anomaly. {(This, of course, is the quantity of key physical interest.)} In contrast, both the $c$-effective and the $g$-effective theorem identify a monotonically decreasing function [Eqs.~\protect \eqref {EqCeffTheoremLastStep} and~\protect \eqref {EqseffTheoremLastStep}] {\protect \textit {all along}} the RG flow, but even then the statement about the monotonic decrease translates into a statement about the Shannon entropy, the physical quantity of interest, only for the case of the $g$-effective theorem
  [Eq.~\protect \eqref {EqInequalityOnShannon}].}\BibitemShut {Stop}%
\bibitem [{\citenamefont {Castelnovo}\ and\ \citenamefont {Chamon}(2008)}]{CastelnovoChamon}%
  \BibitemOpen
  \bibfield  {author} {\bibinfo {author} {\bibfnamefont {Claudio}\ \bibnamefont {Castelnovo}}\ and\ \bibinfo {author} {\bibfnamefont {Claudio}\ \bibnamefont {Chamon}},\ }\bibfield  {title} {\enquote {\bibinfo {title} {{Quantum topological phase transition at the microscopic level}},}\ }\href {\doibase 10.1103/PhysRevB.77.054433} {\bibfield  {journal} {\bibinfo  {journal} {Phys. Rev. B}\ }\textbf {\bibinfo {volume} {77}},\ \bibinfo {pages} {054433} (\bibinfo {year} {2008})}\BibitemShut {NoStop}%
\bibitem [{\citenamefont {Papanikolaou}\ \emph {et~al.}(2007)\citenamefont {Papanikolaou}, \citenamefont {Raman},\ and\ \citenamefont {Fradkin}}]{PapanikolaouRamanFradkin}%
  \BibitemOpen
  \bibfield  {author} {\bibinfo {author} {\bibfnamefont {Stefanos}\ \bibnamefont {Papanikolaou}}, \bibinfo {author} {\bibfnamefont {Kumar~S.}\ \bibnamefont {Raman}}, \ and\ \bibinfo {author} {\bibfnamefont {Eduardo}\ \bibnamefont {Fradkin}},\ }\bibfield  {title} {\enquote {\bibinfo {title} {{Topological phases and topological entropy of two-dimensional systems with finite correlation length}},}\ }\href {\doibase 10.1103/PhysRevB.76.224421} {\bibfield  {journal} {\bibinfo  {journal} {Phys. Rev. B}\ }\textbf {\bibinfo {volume} {76}},\ \bibinfo {pages} {224421} (\bibinfo {year} {2007})}\BibitemShut {NoStop}%
\bibitem [{\citenamefont {Picco}\ \emph {et~al.}(2006)\citenamefont {Picco}, \citenamefont {Honecker},\ and\ \citenamefont {Pujol}}]{PiccoPujolHonecher2006}%
  \BibitemOpen
  \bibfield  {author} {\bibinfo {author} {\bibfnamefont {M}~\bibnamefont {Picco}}, \bibinfo {author} {\bibfnamefont {A}~\bibnamefont {Honecker}}, \ and\ \bibinfo {author} {\bibfnamefont {P}~\bibnamefont {Pujol}},\ }\bibfield  {title} {\enquote {\bibinfo {title} {{Strong disorder fixed points in the two-dimensional random-bond Ising model}},}\ }\href {\doibase 10.1088/1742-5468/2006/09/P09006} {\bibfield  {journal} {\bibinfo  {journal} {Journal of Statistical Mechanics: Theory and Experiment}\ }\textbf {\bibinfo {volume} {2006}},\ \bibinfo {pages} {P09006} (\bibinfo {year} {2006})}\BibitemShut {NoStop}%
\bibitem [{\citenamefont {Honecker}\ \emph {et~al.}(2001)\citenamefont {Honecker}, \citenamefont {Picco},\ and\ \citenamefont {Pujol}}]{HoneckerPiccoPujol2001}%
  \BibitemOpen
  \bibfield  {author} {\bibinfo {author} {\bibfnamefont {A.}~\bibnamefont {Honecker}}, \bibinfo {author} {\bibfnamefont {M.}~\bibnamefont {Picco}}, \ and\ \bibinfo {author} {\bibfnamefont {P.}~\bibnamefont {Pujol}},\ }\bibfield  {title} {\enquote {\bibinfo {title} {{Universality Class of the Nishimori Point in the 2D $\ifmmode\pm\else\textpm\fi{}\mathit{J}$ Random-Bond Ising Model}},}\ }\href {\doibase 10.1103/PhysRevLett.87.047201} {\bibfield  {journal} {\bibinfo  {journal} {Phys. Rev. Lett.}\ }\textbf {\bibinfo {volume} {87}},\ \bibinfo {pages} {047201} (\bibinfo {year} {2001})}\BibitemShut {NoStop}%
\bibitem [{\citenamefont {Nishimori}(1980)}]{Nishimori_1980}%
  \BibitemOpen
  \bibfield  {author} {\bibinfo {author} {\bibfnamefont {H}~\bibnamefont {Nishimori}},\ }\bibfield  {title} {\enquote {\bibinfo {title} {Exact results and critical properties of the ising model with competing interactions},}\ }\href {\doibase 10.1088/0022-3719/13/21/012} {\bibfield  {journal} {\bibinfo  {journal} {Journal of Physics C: Solid State Physics}\ }\textbf {\bibinfo {volume} {13}},\ \bibinfo {pages} {4071} (\bibinfo {year} {1980})}\BibitemShut {NoStop}%
\bibitem [{\citenamefont {Dennis}\ \emph {et~al.}(2002)\citenamefont {Dennis}, \citenamefont {Kitaev}, \citenamefont {Landahl},\ and\ \citenamefont {Preskill}}]{DennisKitaevLandahlPreskill}%
  \BibitemOpen
  \bibfield  {author} {\bibinfo {author} {\bibfnamefont {Eric}\ \bibnamefont {Dennis}}, \bibinfo {author} {\bibfnamefont {Alexei}\ \bibnamefont {Kitaev}}, \bibinfo {author} {\bibfnamefont {Andrew}\ \bibnamefont {Landahl}}, \ and\ \bibinfo {author} {\bibfnamefont {John}\ \bibnamefont {Preskill}},\ }\bibfield  {title} {\enquote {\bibinfo {title} {Topological quantum memory},}\ }\href {\doibase 10.1063/1.1499754} {\bibfield  {journal} {\bibinfo  {journal} {Journal of Mathematical Physics}\ }\textbf {\bibinfo {volume} {43}},\ \bibinfo {pages} {4452--4505} (\bibinfo {year} {2002})},\ \Eprint {http://arxiv.org/abs/https://pubs.aip.org/aip/jmp/article-pdf/43/9/4452/19183135/4452\_1\_online.pdf} {https://pubs.aip.org/aip/jmp/article-pdf/43/9/4452/19183135/4452\_1\_online.pdf} \BibitemShut {NoStop}%
\bibitem [{\citenamefont {Lessa}\ \emph {et~al.}(2025)\citenamefont {Lessa}, \citenamefont {Ma}, \citenamefont {Zhang}, \citenamefont {Bi}, \citenamefont {Cheng},\ and\ \citenamefont {Wang}}]{LessaStrongToWeak}%
  \BibitemOpen
  \bibfield  {author} {\bibinfo {author} {\bibfnamefont {Leonardo~A.}\ \bibnamefont {Lessa}}, \bibinfo {author} {\bibfnamefont {Ruochen}\ \bibnamefont {Ma}}, \bibinfo {author} {\bibfnamefont {Jian-Hao}\ \bibnamefont {Zhang}}, \bibinfo {author} {\bibfnamefont {Zhen}\ \bibnamefont {Bi}}, \bibinfo {author} {\bibfnamefont {Meng}\ \bibnamefont {Cheng}}, \ and\ \bibinfo {author} {\bibfnamefont {Chong}\ \bibnamefont {Wang}},\ }\bibfield  {title} {\enquote {\bibinfo {title} {{Strong-to-Weak Spontaneous Symmetry Breaking in Mixed Quantum States}},}\ }\href {\doibase 10.1103/PRXQuantum.6.010344} {\bibfield  {journal} {\bibinfo  {journal} {PRX Quantum}\ }\textbf {\bibinfo {volume} {6}},\ \bibinfo {pages} {010344} (\bibinfo {year} {2025})}\BibitemShut {NoStop}%
\bibitem [{\citenamefont {Jeng}\ and\ \citenamefont {Ludwig}(2001)}]{JengLudwig}%
  \BibitemOpen
  \bibfield  {author} {\bibinfo {author} {\bibfnamefont {M.}~\bibnamefont {Jeng}}\ and\ \bibinfo {author} {\bibfnamefont {A.W.W.}\ \bibnamefont {Ludwig}},\ }\bibfield  {title} {\enquote {\bibinfo {title} {Random defect lines in conformal minimal models},}\ }\href {\doibase https://doi.org/10.1016/S0550-3213(00)00639-8} {\bibfield  {journal} {\bibinfo  {journal} {Nuclear Physics B}\ }\textbf {\bibinfo {volume} {594}},\ \bibinfo {pages} {685--712} (\bibinfo {year} {2001})}\BibitemShut {NoStop}%
\bibitem [{\citenamefont {St{\'e}phan}\ \emph {et~al.}(2010)\citenamefont {St{\'e}phan}, \citenamefont {Misguich},\ and\ \citenamefont {Pasquier}}]{Pasquier}%
  \BibitemOpen
  \bibfield  {author} {\bibinfo {author} {\bibfnamefont {J.-M.}\ \bibnamefont {St{\'e}phan}}, \bibinfo {author} {\bibfnamefont {G.}~\bibnamefont {Misguich}}, \ and\ \bibinfo {author} {\bibfnamefont {V.}~\bibnamefont {Pasquier}},\ }\bibfield  {title} {\enquote {\bibinfo {title} {R\'enyi entropy of a line in two-dimensional ising models},}\ }\href {\doibase 10.1103/PhysRevB.82.125455} {\bibfield  {journal} {\bibinfo  {journal} {Phys. Rev. B}\ }\textbf {\bibinfo {volume} {82}},\ \bibinfo {pages} {125455} (\bibinfo {year} {2010})}\BibitemShut {NoStop}%
\bibitem [{\citenamefont {Fradkin}\ and\ \citenamefont {Shenker}(1979)}]{FradkinShenker}%
  \BibitemOpen
  \bibfield  {author} {\bibinfo {author} {\bibfnamefont {Eduardo}\ \bibnamefont {Fradkin}}\ and\ \bibinfo {author} {\bibfnamefont {Stephen~H.}\ \bibnamefont {Shenker}},\ }\bibfield  {title} {\enquote {\bibinfo {title} {{Phase diagrams of lattice gauge theories with Higgs fields}},}\ }\href {\doibase 10.1103/PhysRevD.19.3682} {\bibfield  {journal} {\bibinfo  {journal} {Phys. Rev. D}\ }\textbf {\bibinfo {volume} {19}},\ \bibinfo {pages} {3682--3697} (\bibinfo {year} {1979})}\BibitemShut {NoStop}%
\bibitem [{\citenamefont {Tupitsyn}\ \emph {et~al.}(2010)\citenamefont {Tupitsyn}, \citenamefont {Kitaev}, \citenamefont {Prokof'ev},\ and\ \citenamefont {Stamp}}]{TupitsynKitaevProkofevStamp}%
  \BibitemOpen
  \bibfield  {author} {\bibinfo {author} {\bibfnamefont {I.~S.}\ \bibnamefont {Tupitsyn}}, \bibinfo {author} {\bibfnamefont {A.}~\bibnamefont {Kitaev}}, \bibinfo {author} {\bibfnamefont {N.~V.}\ \bibnamefont {Prokof'ev}}, \ and\ \bibinfo {author} {\bibfnamefont {P.~C.~E.}\ \bibnamefont {Stamp}},\ }\bibfield  {title} {\enquote {\bibinfo {title} {{Topological multicritical point in the phase diagram of the toric code model and three-dimensional lattice gauge Higgs model}},}\ }\href {\doibase 10.1103/PhysRevB.82.085114} {\bibfield  {journal} {\bibinfo  {journal} {Phys. Rev. B}\ }\textbf {\bibinfo {volume} {82}},\ \bibinfo {pages} {085114} (\bibinfo {year} {2010})}\BibitemShut {NoStop}%
\bibitem [{\citenamefont {Weinstein}\ and\ \citenamefont {Garratt}(2026)}]{WeinsteinGarratt}%
  \BibitemOpen
  \bibfield  {author} {\bibinfo {author} {\bibfnamefont {Zack}\ \bibnamefont {Weinstein}}\ and\ \bibinfo {author} {\bibfnamefont {Samuel~J.}\ \bibnamefont {Garratt}},\ }\href {https://arxiv.org/abs/2603.14098} {\enquote {\bibinfo {title} {Intrinsic error thresholds in nearly critical toric codes},}\ } (\bibinfo {year} {2026}),\ \Eprint {http://arxiv.org/abs/2603.14098} {arXiv:2603.14098 [cond-mat.stat-mech]} \BibitemShut {NoStop}%
\bibitem [{Note25()}]{Note25}%
  \BibitemOpen
  \bibinfo {note} {{Since the scaling dimension of the energy field is $X_\protect \mathcal {E}=1.41262528(29)$~\cite {Chang2025,PhysRevD.86.025022} in the $3D$ Ising CFT, measurements are RG irrelevant with the RG eigenvalue $y_\Delta =2-2X_{\protect \mathcal {E}}{<0}$ at the unmeasured critical ground state governed by the $3D$ Ising CFT.}}\BibitemShut {Stop}%
\bibitem [{Note26()}]{Note26}%
  \BibitemOpen
  \bibinfo {note} {{Also, {without another intermediate fixed point,} increasing the measurement strength at the finite-measurement-strength critical point {should} drive a RG flow to the projective limit critical fixed point, {and} the value of $b_{\protect \text {eff}}$ at the projective limit should be less than that at the finite-measurement-strength fixed point.}}\BibitemShut {Stop}%
\bibitem [{Note27()}]{Note27}%
  \BibitemOpen
  \bibinfo {note} {This is because there are no replicas at $R=0$, and at $R=1$ there is only one replica copy but no other replica to interact with it.}\BibitemShut {Stop}%
\bibitem [{Note28()}]{Note28}%
  \BibitemOpen
  \bibinfo {note} {{It is expected that as we tune the replica limit of a $R$-replica theory from $R\to 1$ to $R\to 0$, the critical points and RG flows on the line given by the critical point of the unmeasured system in the monitored phase diagram should typically deform into critical points and RG flows on a curve in the phase diagram for the corresponding uncorrelated quenched disorder problem.} {The replica $R\to 0$ `cousins' of the critical points for a replica theory in the $R\to 1$ limit can {then} be straightforwardly inferred by comparing the phase diagrams of the uncorrelated quenched disorder problem with that of the corresponding monitored problem. [See, e.g., the discussion in Ref.~\cite {PatilPutzTrebstZhuLudwig,PatilPutzMukherjeeZhuTrebstLudwig}.]}}\BibitemShut {NoStop}%
\bibitem [{Note29()}]{Note29}%
  \BibitemOpen
  \bibinfo {note} {{This, of course, assumes analytic dependence of the universal quantity on the number of replicas $R$ in the entire interval $R\in [0,1]$.}}\BibitemShut {Stop}%
\bibitem [{\citenamefont {Jacobsen}\ and\ \citenamefont {Picco}(2002)}]{JacobsenPicco}%
  \BibitemOpen
  \bibfield  {author} {\bibinfo {author} {\bibfnamefont {Jesper~Lykke}\ \bibnamefont {Jacobsen}}\ and\ \bibinfo {author} {\bibfnamefont {Marco}\ \bibnamefont {Picco}},\ }\bibfield  {title} {\enquote {\bibinfo {title} {{Phase diagram and critical exponents of a Potts gauge glass}},}\ }\href {\doibase 10.1103/PhysRevE.65.026113} {\bibfield  {journal} {\bibinfo  {journal} {Phys. Rev. E}\ }\textbf {\bibinfo {volume} {65}},\ \bibinfo {pages} {026113} (\bibinfo {year} {2002})}\BibitemShut {NoStop}%
\bibitem [{\citenamefont {Ludwig}(1987)}]{Ludwig-Potts-OPE-RG-NPB285-1987-97}%
  \BibitemOpen
  \bibfield  {author} {\bibinfo {author} {\bibfnamefont {Andreas W.~W.}\ \bibnamefont {Ludwig}},\ }\bibfield  {title} {\enquote {\bibinfo {title} {Critical behavior of the two-dimensional random q-state potts model by expansion in (q - 2)},}\ }\href {\doibase https://doi.org/10.1016/0550-3213(87)90330-0} {\bibfield  {journal} {\bibinfo  {journal} {Nuclear Physics B}\ }\textbf {\bibinfo {volume} {285}},\ \bibinfo {pages} {97 -- 142} (\bibinfo {year} {1987})}\BibitemShut {NoStop}%
\bibitem [{\citenamefont {Ludwig}\ and\ \citenamefont {Cardy}(1987)}]{LUDWIGCardy}%
  \BibitemOpen
  \bibfield  {author} {\bibinfo {author} {\bibfnamefont {Andreas~W.W.}\ \bibnamefont {Ludwig}}\ and\ \bibinfo {author} {\bibfnamefont {John~L.}\ \bibnamefont {Cardy}},\ }\bibfield  {title} {\enquote {\bibinfo {title} {Perturbative evaluation of the conformal anomaly at new critical points with applications to random systems},}\ }\href {\doibase https://doi.org/10.1016/0550-3213(87)90362-2} {\bibfield  {journal} {\bibinfo  {journal} {Nuclear Physics B}\ }\textbf {\bibinfo {volume} {285}},\ \bibinfo {pages} {687--718} (\bibinfo {year} {1987})}\BibitemShut {NoStop}%
\bibitem [{\citenamefont {Shimada}\ \emph {et~al.}(2014)\citenamefont {Shimada}, \citenamefont {Jacobsen},\ and\ \citenamefont {Kamiya}}]{ShimadaJacobsenKamiya}%
  \BibitemOpen
  \bibfield  {author} {\bibinfo {author} {\bibfnamefont {H}~\bibnamefont {Shimada}}, \bibinfo {author} {\bibfnamefont {J~L}\ \bibnamefont {Jacobsen}}, \ and\ \bibinfo {author} {\bibfnamefont {Y}~\bibnamefont {Kamiya}},\ }\bibfield  {title} {\enquote {\bibinfo {title} {Phase diagram and strong-coupling fixed point in the disordered o(n) loop model},}\ }\href {\doibase 10.1088/1751-8113/47/12/122001} {\bibfield  {journal} {\bibinfo  {journal} {Journal of Physics A: Mathematical and Theoretical}\ }\textbf {\bibinfo {volume} {47}},\ \bibinfo {pages} {122001} (\bibinfo {year} {2014})}\BibitemShut {NoStop}%
\bibitem [{\citenamefont {Shimada}(2009)}]{SHIMADA2009707}%
  \BibitemOpen
  \bibfield  {author} {\bibinfo {author} {\bibfnamefont {Hirohiko}\ \bibnamefont {Shimada}},\ }\bibfield  {title} {\enquote {\bibinfo {title} {Disordered o(n) loop model and coupled conformal field theories},}\ }\href {\doibase https://doi.org/10.1016/j.nuclphysb.2009.05.013} {\bibfield  {journal} {\bibinfo  {journal} {Nuclear Physics B}\ }\textbf {\bibinfo {volume} {820}},\ \bibinfo {pages} {707--752} (\bibinfo {year} {2009})}\BibitemShut {NoStop}%
\bibitem [{\citenamefont {Henningson}\ and\ \citenamefont {Skenderis}(1999)}]{HenningsonSkenderis}%
  \BibitemOpen
  \bibfield  {author} {\bibinfo {author} {\bibfnamefont {Måns}\ \bibnamefont {Henningson}}\ and\ \bibinfo {author} {\bibfnamefont {Kostas}\ \bibnamefont {Skenderis}},\ }\bibfield  {title} {\enquote {\bibinfo {title} {Weyl anomaly for wilson surfaces},}\ }\href {\doibase 10.1088/1126-6708/1999/06/012} {\bibfield  {journal} {\bibinfo  {journal} {Journal of High Energy Physics}\ }\textbf {\bibinfo {volume} {1999}},\ \bibinfo {pages} {012} (\bibinfo {year} {1999})}\BibitemShut {NoStop}%
\bibitem [{\citenamefont {Schwimmer}\ and\ \citenamefont {Theisen}(2008)}]{SchwimmerTheisen}%
  \BibitemOpen
  \bibfield  {author} {\bibinfo {author} {\bibfnamefont {A.}~\bibnamefont {Schwimmer}}\ and\ \bibinfo {author} {\bibfnamefont {S.}~\bibnamefont {Theisen}},\ }\bibfield  {title} {\enquote {\bibinfo {title} {Entanglement entropy, trace anomalies and holography},}\ }\href {\doibase https://doi.org/10.1016/j.nuclphysb.2008.04.015} {\bibfield  {journal} {\bibinfo  {journal} {Nuclear Physics B}\ }\textbf {\bibinfo {volume} {801}},\ \bibinfo {pages} {1--24} (\bibinfo {year} {2008})}\BibitemShut {NoStop}%
\bibitem [{\citenamefont {{Robin Graham}}\ and\ \citenamefont {Witten}(1999)}]{GrahamWitten}%
  \BibitemOpen
  \bibfield  {author} {\bibinfo {author} {\bibfnamefont {C.}~\bibnamefont {{Robin Graham}}}\ and\ \bibinfo {author} {\bibfnamefont {Edward}\ \bibnamefont {Witten}},\ }\bibfield  {title} {\enquote {\bibinfo {title} {Conformal anomaly of submanifold observables in ads/cft correspondence},}\ }\href {\doibase https://doi.org/10.1016/S0550-3213(99)00055-3} {\bibfield  {journal} {\bibinfo  {journal} {Nuclear Physics B}\ }\textbf {\bibinfo {volume} {546}},\ \bibinfo {pages} {52--64} (\bibinfo {year} {1999})}\BibitemShut {NoStop}%
\bibitem [{Note30()}]{Note30}%
  \BibitemOpen
  \bibinfo {note} {{This is simply because the defect surface is a constant imaginary-time slice in the ($2D$ space)$\times $(imaginary-time) geometry.}}\BibitemShut {Stop}%
\bibitem [{Note31()}]{Note31}%
  \BibitemOpen
  \bibinfo {note} {This is the first assumption in the list at the end of Sec.~\ref {SecIntro}.}\BibitemShut {Stop}%
\bibitem [{\citenamefont {Chen}\ and\ \citenamefont {Grover}(2026)}]{ChenGrover2026}%
  \BibitemOpen
  \bibfield  {author} {\bibinfo {author} {\bibfnamefont {Yu-Hsueh}\ \bibnamefont {Chen}}\ and\ \bibinfo {author} {\bibfnamefont {Tarun}\ \bibnamefont {Grover}},\ }\href {https://arxiv.org/abs/2602.04961} {\enquote {\bibinfo {title} {Non-perturbative constraints on stability and renormalization group flows in nonequilibrium matter},}\ } (\bibinfo {year} {2026}),\ \Eprint {http://arxiv.org/abs/2602.04961} {arXiv:2602.04961 [cond-mat.stat-mech]} \BibitemShut {NoStop}%
\bibitem [{\citenamefont {Parisi}(2023)}]{ParisiNobelLectureRMP}%
  \BibitemOpen
  \bibfield  {author} {\bibinfo {author} {\bibfnamefont {Giorgio}\ \bibnamefont {Parisi}},\ }\bibfield  {title} {\enquote {\bibinfo {title} {Nobel lecture: Multiple equilibria},}\ }\href {\doibase 10.1103/RevModPhys.95.030501} {\bibfield  {journal} {\bibinfo  {journal} {Rev. Mod. Phys.}\ }\textbf {\bibinfo {volume} {95}},\ \bibinfo {pages} {030501} (\bibinfo {year} {2023})}\BibitemShut {NoStop}%
\bibitem [{\citenamefont {Affleck}(1986)}]{Affleck1986}%
  \BibitemOpen
  \bibfield  {author} {\bibinfo {author} {\bibfnamefont {Ian}\ \bibnamefont {Affleck}},\ }\bibfield  {title} {\enquote {\bibinfo {title} {Universal term in the free energy at a critical point and the conformal anomaly},}\ }\href {\doibase 10.1103/PhysRevLett.56.746} {\bibfield  {journal} {\bibinfo  {journal} {Phys. Rev. Lett.}\ }\textbf {\bibinfo {volume} {56}},\ \bibinfo {pages} {746--748} (\bibinfo {year} {1986})}\BibitemShut {NoStop}%
\bibitem [{\citenamefont {Bl\"ote}\ \emph {et~al.}(1986)\citenamefont {Bl\"ote}, \citenamefont {Cardy},\ and\ \citenamefont {Nightingale}}]{BloteCardyNightingale}%
  \BibitemOpen
  \bibfield  {author} {\bibinfo {author} {\bibfnamefont {H.~W.~J.}\ \bibnamefont {Bl\"ote}}, \bibinfo {author} {\bibfnamefont {John~L.}\ \bibnamefont {Cardy}}, \ and\ \bibinfo {author} {\bibfnamefont {M.~P.}\ \bibnamefont {Nightingale}},\ }\bibfield  {title} {\enquote {\bibinfo {title} {Conformal invariance, the central charge, and universal finite-size amplitudes at criticality},}\ }\href {\doibase 10.1103/PhysRevLett.56.742} {\bibfield  {journal} {\bibinfo  {journal} {Phys. Rev. Lett.}\ }\textbf {\bibinfo {volume} {56}},\ \bibinfo {pages} {742--745} (\bibinfo {year} {1986})}\BibitemShut {NoStop}%
\bibitem [{\citenamefont {Cardy}(2001)}]{cardy2001stresstensorquenchedrandom}%
  \BibitemOpen
  \bibfield  {author} {\bibinfo {author} {\bibfnamefont {John}\ \bibnamefont {Cardy}},\ }\href {https://arxiv.org/abs/cond-mat/0111031} {\enquote {\bibinfo {title} {The stress tensor in quenched random systems},}\ } (\bibinfo {year} {2001}),\ \Eprint {http://arxiv.org/abs/cond-mat/0111031} {arXiv:cond-mat/0111031 [cond-mat.stat-mech]} \BibitemShut {NoStop}%
\bibitem [{\citenamefont {Cabra}\ \emph {et~al.}(1997)\citenamefont {Cabra}, \citenamefont {Honecker}, \citenamefont {Mussardo},\ and\ \citenamefont {Pujol}}]{CabraHoneckerMussardoPujol}%
  \BibitemOpen
  \bibfield  {author} {\bibinfo {author} {\bibfnamefont {D~C}\ \bibnamefont {Cabra}}, \bibinfo {author} {\bibfnamefont {A}~\bibnamefont {Honecker}}, \bibinfo {author} {\bibfnamefont {G}~\bibnamefont {Mussardo}}, \ and\ \bibinfo {author} {\bibfnamefont {P}~\bibnamefont {Pujol}},\ }\bibfield  {title} {\enquote {\bibinfo {title} {A non-perturbative approach to the random-bond ising model},}\ }\href {\doibase 10.1088/0305-4470/30/24/008} {\bibfield  {journal} {\bibinfo  {journal} {Journal of Physics A: Mathematical and General}\ }\textbf {\bibinfo {volume} {30}},\ \bibinfo {pages} {8415} (\bibinfo {year} {1997})}\BibitemShut {NoStop}%
\bibitem [{\citenamefont {Zamolodchikov}(1989)}]{ZamolodchikovIntegrable}%
  \BibitemOpen
  \bibfield  {author} {\bibinfo {author} {\bibfnamefont {A.~B.}\ \bibnamefont {Zamolodchikov}},\ }\bibfield  {title} {\enquote {\bibinfo {title} {{Integrable field theory from conformal field theory}},}\ }\href@noop {} {\bibfield  {journal} {\bibinfo  {journal} {Adv. Stud. Pure Math.}\ }\textbf {\bibinfo {volume} {19}},\ \bibinfo {pages} {641--674} (\bibinfo {year} {1989})}\BibitemShut {NoStop}%
\bibitem [{\citenamefont {Cardy}(1989)}]{CardyLesHouche}%
  \BibitemOpen
  \bibfield  {author} {\bibinfo {author} {\bibfnamefont {John~L.}\ \bibnamefont {Cardy}},\ }\bibfield  {title} {\enquote {\bibinfo {title} {{CONFORMAL INVARIANCE AND STATISTICAL MECHANICS}},}\ }in\ \href@noop {} {\emph {\bibinfo {booktitle} {{Les Houches Summer School in Theoretical Physics: Fields, Strings, Critical Phenomena}}}}\ (\bibinfo {year} {1989})\BibitemShut {NoStop}%
\bibitem [{\citenamefont {GHOSHAL}\ and\ \citenamefont {ZAMOLODCHIKOV}(1994)}]{GhoshalZamolodchikov}%
  \BibitemOpen
  \bibfield  {author} {\bibinfo {author} {\bibfnamefont {SUBIR}\ \bibnamefont {GHOSHAL}}\ and\ \bibinfo {author} {\bibfnamefont {ALEXANDER}\ \bibnamefont {ZAMOLODCHIKOV}},\ }\bibfield  {title} {\enquote {\bibinfo {title} {Boundary s matrix and boundary state in two-dimensional integrable quantum field theory},}\ }\href {\doibase 10.1142/S0217751X94001552} {\bibfield  {journal} {\bibinfo  {journal} {International Journal of Modern Physics A}\ }\textbf {\bibinfo {volume} {09}},\ \bibinfo {pages} {3841--3885} (\bibinfo {year} {1994})}\BibitemShut {NoStop}%
\bibitem [{\citenamefont {Chang}\ \emph {et~al.}(2025)\citenamefont {Chang}, \citenamefont {Dommes}, \citenamefont {Erramilli}, \citenamefont {Homrich}, \citenamefont {Kravchuk}, \citenamefont {Liu}, \citenamefont {Mitchell}, \citenamefont {Poland},\ and\ \citenamefont {Simmons-Duffin}}]{Chang2025}%
  \BibitemOpen
  \bibfield  {author} {\bibinfo {author} {\bibfnamefont {Cyuan-Han}\ \bibnamefont {Chang}}, \bibinfo {author} {\bibfnamefont {Vasiliy}\ \bibnamefont {Dommes}}, \bibinfo {author} {\bibfnamefont {Rajeev~S.}\ \bibnamefont {Erramilli}}, \bibinfo {author} {\bibfnamefont {Alexandre}\ \bibnamefont {Homrich}}, \bibinfo {author} {\bibfnamefont {Petr}\ \bibnamefont {Kravchuk}}, \bibinfo {author} {\bibfnamefont {Aike}\ \bibnamefont {Liu}}, \bibinfo {author} {\bibfnamefont {Matthew~S.}\ \bibnamefont {Mitchell}}, \bibinfo {author} {\bibfnamefont {David}\ \bibnamefont {Poland}}, \ and\ \bibinfo {author} {\bibfnamefont {David}\ \bibnamefont {Simmons-Duffin}},\ }\bibfield  {title} {\enquote {\bibinfo {title} {{Bootstrapping the 3d Ising stress tensor}},}\ }\href {\doibase 10.1007/JHEP03(2025)136} {\bibfield  {journal} {\bibinfo  {journal} {Journal of High Energy Physics}\ }\textbf {\bibinfo {volume} {2025}},\ \bibinfo {pages} {136} (\bibinfo {year} {2025})}\BibitemShut {NoStop}%
\bibitem [{\citenamefont {El-Showk}\ \emph {et~al.}(2012)\citenamefont {El-Showk}, \citenamefont {Paulos}, \citenamefont {Poland}, \citenamefont {Rychkov}, \citenamefont {Simmons-Duffin},\ and\ \citenamefont {Vichi}}]{PhysRevD.86.025022}%
  \BibitemOpen
  \bibfield  {author} {\bibinfo {author} {\bibfnamefont {Sheer}\ \bibnamefont {El-Showk}}, \bibinfo {author} {\bibfnamefont {Miguel~F.}\ \bibnamefont {Paulos}}, \bibinfo {author} {\bibfnamefont {David}\ \bibnamefont {Poland}}, \bibinfo {author} {\bibfnamefont {Slava}\ \bibnamefont {Rychkov}}, \bibinfo {author} {\bibfnamefont {David}\ \bibnamefont {Simmons-Duffin}}, \ and\ \bibinfo {author} {\bibfnamefont {Alessandro}\ \bibnamefont {Vichi}},\ }\bibfield  {title} {\enquote {\bibinfo {title} {{Solving the 3D Ising model with the conformal bootstrap}},}\ }\href {\doibase 10.1103/PhysRevD.86.025022} {\bibfield  {journal} {\bibinfo  {journal} {Phys. Rev. D}\ }\textbf {\bibinfo {volume} {86}},\ \bibinfo {pages} {025022} (\bibinfo {year} {2012})}\BibitemShut {NoStop}%
\end{thebibliography}%
\end{document}